\documentclass[11pt,letterpaper]{article}
\usepackage[T1]{fontenc}
\usepackage{lmodern}
\usepackage[letterpaper,hmargin=1.1in,top=1in,bottom=1.08in,footskip=30pt]{geometry}
\usepackage{amsmath,amssymb,amsthm,mathtools}
\usepackage{microtype,graphicx,booktabs}
\usepackage{natbib}
\setcitestyle{authoryear,round,citesep={;},aysep={,},yysep={;}}
\usepackage[font=small,labelfont=bf]{caption}
\usepackage{tikz}
\usetikzlibrary{arrows.meta,calc}
\definecolor{figInk}{HTML}{182F47}
\definecolor{figTeal}{HTML}{006E71}
\definecolor{figRust}{HTML}{B34C15}
\definecolor{figSteel}{HTML}{456E91}
\definecolor{figGray}{HTML}{455463}
\definecolor{figAxis}{HTML}{637383}
\definecolor{figGrid}{HTML}{D6DEE4}
\definecolor{figPale}{HTML}{EFF5F6}
\tikzset{
 paper plot/.style={x=1pt,y=1pt,inner sep=0pt,outer sep=0pt,
   every node/.style={font=\small,text=figInk},line join=round,line cap=round},
 panel heading/.style={font=\bfseries\small,text=black},
 tick label/.style={font=\footnotesize,text=figGray},
 small label/.style={font=\footnotesize},
 plot axis/.style={line width=.5pt,draw=figAxis},
 plot grid/.style={line width=.30pt,draw=figGrid},
 threshold/.style={line width=.5pt,draw=figAxis,dash pattern=on 2pt off 2pt},
 chart leader/.style={line width=.48pt,draw=figGray},
 line arrow/.style={-{Stealth[length=4.2pt,width=3.5pt]}},
 span arrow/.style={{Stealth[length=3.0pt,width=2.8pt]}-{Stealth[length=3.0pt,width=2.8pt]}},
}
\def\exampleDimension{4096}
\def\leftX{36.66910}

\def\oneX{84.35766}

\def\polynomialX{106.29456}
\def\polynomialY{58.16722}
\def\exponentialX{170.49179}
\def\exponentialY{104.75009}
\def\rightX{227.42336}

\def\tickA{40.00000}
\def\tickB{58.75000}
\def\tickC{77.50000}
\def\tickD{96.25000}
\def\tickE{115.00000}
\def\scaleCurve{(35.0000,40.0690)--%
(35.8167,40.0747)--%
(36.6333,40.0807)--%
(37.4500,40.0873)--%
(38.2667,40.0945)--%
(39.0833,40.1022)--%
(39.9000,40.1105)--%
(40.7167,40.1195)--%
(41.5333,40.1292)--%
(42.3500,40.1397)--%
(43.1667,40.1511)--%
(43.9833,40.1634)--%
(44.8000,40.1766)--%
(45.6167,40.1910)--%
(46.4333,40.2064)--%
(47.2500,40.2231)--%
(48.0667,40.2412)--%
(48.8833,40.2607)--%
(49.7000,40.2817)--%
(50.5167,40.3044)--%
(51.3333,40.3288)--%
(52.1500,40.3552)--%
(52.9667,40.3837)--%
(53.7833,40.4144)--%
(54.6000,40.4475)--%
(55.4167,40.4832)--%
(56.2333,40.5216)--%
(57.0500,40.5629)--%
(57.8667,40.6074)--%
(58.6833,40.6553)--%
(59.5000,40.7068)--%
(60.3167,40.7622)--%
(61.1333,40.8216)--%
(61.9500,40.8855)--%
(62.7667,40.9541)--%
(63.5833,41.0276)--%
(64.4000,41.1065)--%
(65.2167,41.1909)--%
(66.0333,41.2813)--%
(66.8500,41.3780)--%
(67.6667,41.4814)--%
(68.4833,41.5918)--%
(69.3000,41.7096)--%
(70.1167,41.8351)--%
(70.9333,41.9688)--%
(71.7500,42.1111)--%
(72.5667,42.2623)--%
(73.3833,42.4228)--%
(74.2000,42.5929)--%
(75.0167,42.7731)--%
(75.8333,42.9637)--%
(76.6500,43.1650)--%
(77.4667,43.3774)--%
(78.2833,43.6012)--%
(79.1000,43.8365)--%
(79.9167,44.0838)--%
(80.7333,44.3431)--%
(81.5500,44.6147)--%
(82.3667,44.8987)--%
(83.1833,45.1953)--%
(84.0000,45.5044)--%
(84.8167,45.8262)--%
(85.6333,46.1607)--%
(86.4500,46.5078)--%
(87.2667,46.8674)--%
(88.0833,47.2394)--%
(88.9000,47.6236)--%
(89.7167,48.0199)--%
(90.5333,48.4280)--%
(91.3500,48.8478)--%
(92.1667,49.2788)--%
(92.9833,49.7208)--%
(93.8000,50.1735)--%
(94.6167,50.6366)--%
(95.4333,51.1096)--%
(96.2500,51.5923)--%
(97.0667,52.0842)--%
(97.8833,52.5849)--%
(98.7000,53.0941)--%
(99.5167,53.6114)--%
(100.3333,54.1364)--%
(101.1500,54.6687)--%
(101.9667,55.2080)--%
(102.7833,55.7538)--%
(103.6000,56.3059)--%
(104.4167,56.8638)--%
(105.2333,57.4273)--%
(106.0500,57.9960)--%
(106.2946,58.1672)--%
(106.8667,58.5695)--%
(107.6833,59.1477)--%
(108.5000,59.7301)--%
(109.3167,60.3166)--%
(110.1333,60.9069)--%
(110.9500,61.5006)--%
(111.7667,62.0977)--%
(112.5833,62.6977)--%
(113.4000,63.3006)--%
(114.2167,63.9062)--%
(115.0333,64.5141)--%
(115.8500,65.1243)--%
(116.6667,65.7366)--%
(117.4833,66.3508)--%
(118.3000,66.9668)--%
(119.1167,67.5843)--%
(119.9333,68.2034)--%
(120.7500,68.8237)--%
(121.5667,69.4453)--%
(122.3833,70.0680)--%
(123.2000,70.6917)--%
(124.0167,71.3163)--%
(124.8333,71.9416)--%
(125.6500,72.5676)--%
(126.4667,73.1942)--%
(127.2833,73.8213)--%
(128.1000,74.4488)--%
(128.9167,75.0765)--%
(129.7333,75.7045)--%
(130.5500,76.3327)--%
(131.3667,76.9609)--%
(132.1833,77.5891)--%
(133.0000,78.2171)--%
(133.8167,78.8450)--%
(134.6333,79.4726)--%
(135.4500,80.0998)--%
(136.2667,80.7265)--%
(137.0833,81.3528)--%
(137.9000,81.9784)--%
(138.7167,82.6032)--%
(139.5333,83.2272)--%
(140.3500,83.8503)--%
(141.1667,84.4724)--%
(141.9833,85.0933)--%
(142.8000,85.7130)--%
(143.6167,86.3312)--%
(144.4333,86.9480)--%
(145.2500,87.5631)--%
(146.0667,88.1764)--%
(146.8833,88.7878)--%
(147.7000,89.3971)--%
(148.5167,90.0041)--%
(149.3333,90.6088)--%
(150.1500,91.2109)--%
(150.9667,91.8102)--%
(151.7833,92.4065)--%
(152.6000,92.9997)--%
(153.4167,93.5895)--%
(154.2333,94.1758)--%
(155.0500,94.7582)--%
(155.8667,95.3367)--%
(156.6833,95.9109)--%
(157.5000,96.4806)--%
(158.3167,97.0456)--%
(159.1333,97.6057)--%
(159.9500,98.1605)--%
(160.7667,98.7099)--%
(161.5833,99.2536)--%
(162.4000,99.7913)--%
(163.2167,100.3229)--%
(164.0333,100.8480)--%
(164.8500,101.3665)--%
(165.6667,101.8781)--%
(166.4833,102.3827)--%
(167.3000,102.8799)--%
(168.1167,103.3697)--%
(168.9333,103.8518)--%
(169.7500,104.3262)--%
(170.4918,104.7501)--%
(170.5667,104.7925)--%
(171.3833,105.2508)--%
(172.2000,105.7009)--%
(173.0167,106.1427)--%
(173.8333,106.5761)--%
(174.6500,107.0012)--%
(175.4667,107.4177)--%
(176.2833,107.8259)--%
(177.1000,108.2256)--%
(177.9167,108.6169)--%
(178.7333,108.9997)--%
(179.5500,109.3743)--%
(180.3667,109.7406)--%
(181.1833,110.0988)--%
(182.0000,110.4488)--%
(182.8167,110.7910)--%
(183.6333,111.1253)--%
(184.4500,111.4519)--%
(185.2667,111.7710)--%
(186.0833,112.0826)--%
(186.9000,112.3871)--%
(187.7167,112.6844)--%
(188.5333,112.9749)--%
(189.3500,113.2586)--%
(190.1667,113.5357)--%
(190.9833,113.8064)--%
(191.8000,114.0709)--%
(192.6167,114.3293)--%
(193.4333,114.5819)--%
(194.2500,114.8287)--%
(195.0667,115.0700)--%
(195.8833,115.3059)--%
(196.7000,115.5365)--%
(197.5167,115.7622)--%
(198.3333,115.9828)--%
(199.1500,116.1988)--%
(199.9667,116.4101)--%
(200.7833,116.6170)--%
(201.6000,116.8195)--%
(202.4167,117.0179)--%
(203.2333,117.2122)--%
(204.0500,117.4026)--%
(204.8667,117.5892)--%
(205.6833,117.7720)--%
(206.5000,117.9514)--%
(207.3167,118.1272)--%
(208.1333,118.2998)--%
(208.9500,118.4691)--%
(209.7667,118.6352)--%
(210.5833,118.7983)--%
(211.4000,118.9585)--%
(212.2167,119.1158)--%
(213.0333,119.2703)--%
(213.8500,119.4222)--%
(214.6667,119.5714)--%
(215.4833,119.7181)--%
(216.3000,119.8624)--%
(217.1167,120.0043)--%
(217.9333,120.1438)--%
(218.7500,120.2812)--%
(219.5667,120.4163)--%
(220.3833,120.5494)--%
(221.2000,120.6803)--%
(222.0167,120.8093)--%
(222.8333,120.9363)--%
(223.6500,121.0615)--%
(224.4667,121.1848)--%
(225.2833,121.3063)--%
(226.1000,121.4261)--%
(226.9167,121.5442)--%
(227.7333,121.6606)--%
(228.5500,121.7755)--%
(229.3667,121.8887)--%
(230.1833,122.0005)--%
(231.0000,122.1107)}
\def\firstUnit{(7.0000,54.0000)--%
(55.0000,54.0000)--%
(87.0000,65.5000)--%
(215.0000,111.5000)}
\def\secondUnit{(7.0000,54.0000)--%
(55.0000,54.0000)--%
(87.0000,54.0000)--%
(215.0000,8.0000)}
\def\networkSum{(7.0000,54.0000)--%
(55.0000,54.0000)--%
(87.0000,65.5000)--%
(215.0000,65.5000)}
\def\surfacePoints{%
\coordinate (baseF0) at (9.0000,19.0000);
\coordinate (faceF0) at (9.0000,75.0000);
\coordinate (baseF1) at (42.3300,17.8450);
\coordinate (faceF1) at (42.3300,88.6950);
\coordinate (baseF2) at (69.6000,16.9000);
\coordinate (faceF2) at (69.6000,66.9600);
\coordinate (baseF3) at (92.8300,16.0950);
\coordinate (faceF3) at (92.8300,95.5950);
\coordinate (baseF4) at (113.0300,15.3950);
\coordinate (faceF4) at (113.0300,74.0950);
\coordinate (baseF5) at (130.2000,14.8000);
\coordinate (faceF5) at (130.2000,81.8300);
\coordinate (baseB0) at (26.0500,53.3200);
\coordinate (faceB0) at (26.0500,107.6700);
\coordinate (baseB1) at (58.3700,52.2000);
\coordinate (faceB1) at (58.3700,120.9500);
\coordinate (baseB2) at (77.5600,51.5350);
\coordinate (faceB2) at (77.5600,105.6550);
\coordinate (baseB3) at (103.8200,50.6250);
\coordinate (faceB3) at (103.8200,138.0250);
\coordinate (baseB4) at (133.1100,49.6100);
\coordinate (faceB4) at (133.1100,106.8500);
\coordinate (baseB5) at (147.2500,49.1200);
\coordinate (faceB5) at (147.2500,113.2200);
\coordinate (trace0) at (11.6350,80.0490);
\coordinate (floor0) at (11.6350,24.3040);
\coordinate (trace1) at (47.4300,98.9507);
\coordinate (floor1) at (47.4300,28.7684);
\coordinate (trace2) at (73.0624,83.7912);
\coordinate (floor2) at (73.0624,31.9652);
\coordinate (trace3) at (98.9070,119.0570);
\coordinate (floor3) at (98.9070,35.1886);
\coordinate (trace4) at (126.6792,96.3599);
\coordinate (floor4) at (126.6792,38.6524);
\coordinate (trace5) at (143.0650,105.5152);
\coordinate (floor5) at (143.0650,40.6960);
}
\def\planPoints{%
\coordinate (low0) at (33.0000,0.0000);
\coordinate (high0) at (32.0000,110.0000);
\coordinate (low1) at (60.0000,0.0000);
\coordinate (high1) at (51.0000,110.0000);
\coordinate (low2) at (83.0000,0.0000);
\coordinate (high2) at (77.0000,110.0000);
\coordinate (low3) at (103.0000,0.0000);
\coordinate (high3) at (106.0000,110.0000);
\coordinate (end0) at (120.0000,83.0000);
\coordinate (shift0) at (3.0000,18.6500);
\coordinate (left0) at (56.0853,47.8469);
\coordinate (right0) at (79.6823,60.8252);
\coordinate (end1) at (120.0000,68.7000);
\coordinate (shift1) at (29.0000,18.6500);
\coordinate (left1) at (57.2049,34.1627);
\coordinate (right1) at (80.4395,46.9417);
\coordinate (end2) at (120.0000,109.0000);
\coordinate (shift2) at (3.0000,44.6500);
\coordinate (left2) at (54.0496,72.7273);
\coordinate (right2) at (78.3054,86.0680);
}
\def\sectionPoints{%
\coordinate (knot0) at (10.0000,110.2495);
\coordinate (tick0) at (10.0000,73.0000);
\coordinate (knot1) at (52.0472,84.0000);
\coordinate (tick1) at (52.0472,73.0000);
\coordinate (knot2) at (94.4426,129.8206);
\coordinate (tick2) at (94.4426,73.0000);
\coordinate (knot3) at (140.0000,92.4107);
\coordinate (tick3) at (140.0000,73.0000);
}

\usepackage[unicode,hidelinks,allbordercolors=black]{hyperref}
\usepackage{bookmark}
\hypersetup{
  pdftitle={Depth Separation and Sharp Approximation Bounds under Distributional Constraints},
  pdfauthor={Zetong Zhu, Jiankang Ren},
  pdfkeywords={depth separation, approximation theory, product distributions, minimax regression, ridge functions}
}
\providecommand{\doi}[1]{\href{https://doi.org/#1}{doi:\,\nolinkurl{#1}}}
\theoremstyle{plain}
\newtheorem{theorem}{Theorem}[section]
\newtheorem{lemma}[theorem]{Lemma}
\newtheorem{proposition}[theorem]{Proposition}
\newcommand{\R}{\mathbb R}
\newcommand{\Z}{\mathbb Z}
\newcommand{\E}{\mathbb E}
\newcommand{\Prob}{\mathbb P}
\newcommand{\eps}{\varepsilon}
\newcommand{\one}{\mathbf 1}
\newcommand{\dd}{\,\mathrm d}
\newcommand{\risk}{\mathcal E}
\newcommand{\cF}{\mathcal F}
\newcommand{\cS}{\mathcal S}
\newcommand{\W}{W^\star}
\newcommand{\N}{N^\star}
\DeclareMathOperator{\Var}{Var}
\DeclareMathOperator{\Lip}{Lip}
\DeclareMathOperator{\sgn}{sgn}
\DeclareMathOperator{\supp}{supp}
\DeclareMathOperator{\poly}{poly}
\newcommand{\op}{\mathrm{op}}
\newcommand{\bx}{\bar x}
\newcommand{\by}{\bar y}
\newcommand{\sinc}{\operatorname{sinc}}
\newcommand{\Fpar}{F^{\mathrm{par}}}
\newcommand{\Fcube}{F^{\mathrm{cube}}}
\newcommand{\cR}{\mathcal R}
\newcommand{\tr}{\operatorname{tr}}

\newcommand{\plotsize}{\fontfamily{ptm}\fontsize{9pt}{10pt}\selectfont}
\newcommand{\paperplot}[2]{%
  \begingroup
  \let\small\plotsize
  \let\footnotesize\plotsize
  \resizebox{#1}{!}{#2}%
  \endgroup
}

\title{Depth Separation and Sharp Approximation Bounds\\under Distributional Constraints}
\author{\begin{tabular}{@{}c@{\qquad\qquad}c@{}}
    \large Zetong Zhu & \large Jiankang Ren \\[2pt]
    \small\makebox[14em][c]{\href{mailto:930937337@mail.dlut.edu.cn}{\texttt{930937337@mail.dlut.edu.cn}}} &
    \small\makebox[14em][c]{\href{mailto:rjk@dlut.edu.cn}{\texttt{rjk@dlut.edu.cn}}} \\[6pt]
    \multicolumn{2}{c}{\normalsize Dalian University of Technology}
  \end{tabular}}
\date{}
\makeatletter
\renewcommand{\@maketitle}{\begin{center}
    {\LARGE\bfseries \@title\par}
    \vspace{1.2em}
    \@author\par
  \end{center}
}
\makeatother

\begin{document}
\maketitle

\begin{abstract}
We study how the input distribution affects the support radius needed for a second hidden layer to reduce ReLU width from exponential to polynomial in the dimension $d$. For bounded $1$-Lipschitz targets at sufficiently small fixed error, the optimal radius is $\Theta(d)$ under uniform sampling on a cube, where the separation holds even against arbitrary square-integrable ridge sums. For shallow ReLU networks with unrestricted weights, allowing arbitrary independent marginals lowers the optimal radius to $\Theta(\sqrt d)$. At radius $d^{o(1)}$, introducing dependence into a product distribution can yield exponential separation while preserving the target, all one-dimensional marginals, and the distribution of the input norm. For product distributions, we characterize the worst-case shallow approximation width across dimensions, support radii, Lipschitz constants, and small error tolerances, up to constant factors in the exponent. The same characterization holds for the rescaled minimax sample complexity, even when the independent coordinate system is unknown. We formalize all our theoretical results in Lean~4.
\end{abstract}

\section{Introduction}\label{sec:intro}

Understanding why deeper neural networks outperform shallow ones is a central question in deep learning theory. Although one-hidden-layer networks are universal approximators on compact domains, universality alone does not guarantee compact representations. Beginning with \citet{eldan} and early studies of natural targets \citep{ss17}, a line of work has shown that certain functions can be approximated by two-hidden-layer networks of width polynomial in the input dimension $d$, yet require exponential width for any one-hidden-layer network, a gap known as \emph{depth separation}. Determining when depth is necessary for efficient approximation helps clarify the expressive power of different neural architectures.

\begin{table}[t]
\caption{Comparison of exponential depth separation results. Each row reports a lower bound on the mean squared error (MSE) for shallow approximations of width at most $e^{cd}$ with $d$ sufficiently large, where $c>0$ may vary across results and $d$ follows each source's notation. Here $R$ denotes the support radius of the input distribution, so $\|X\|_2\le R$ almost surely, $L$ bounds the target's Lipschitz constant, and the parameter vector $\theta$ includes weights and biases. For ridge sums $\sum_j h_j(w_j^\top x)$, $h_j$ denotes the $j$-th univariate function.}
\label{tab:related}
\centering
\small
\setlength{\tabcolsep}{3.5pt}
\renewcommand{\arraystretch}{1.17}
\resizebox{\linewidth}{!}{%
\begin{tabular}{@{}llllll@{}}
\toprule
Reference & Input distribution & $R$ & $L$ & Shallow model & MSE lower bound \\
\midrule
\citet{eldan} & Heavy-tailed radial & $\infty$ & $\poly(d)$ & ReLU (unrestricted) & $\Omega(1)$ \\
\citet{daniely} & Uniform on $S^{d-1}\!\times S^{d-1}$ & $\sqrt 2$ & $O(d^3)$ & ReLU ($\|\theta\|_\infty\le 2^d$) & $(50e^2\pi^2)^{-2}$ \\
\citet{venturi}$^{\dagger}$ & Product with $\mathrm{sinc}^4$ marginals & $\infty$ & $O(d^{5/2})$ & ReLU (unrestricted) & $1-e^{-\Omega(d)}$ \\
\citet{srv} & Uniform on boxes in $\R^{4d}$ & $1$ & $O(1)$ & ReLU ($\|\theta\|_\infty\le B$) & $1/400$ \\
\citet{bgo} & Gaussian (even $d$) & $\infty$ & $\infty$ & Ridge sums ($\|h_j\|_{L^2}\le e^{o(d)}$) & $\Omega(1)$ \\
\citet{safran} & Uniform on disjoint cubes & $2^{\Theta(d^3)}$ & $1$ & ReLU (unrestricted) & $1/24$ \\
\citet{sota} & Uniform on a ball & $Cd^3$ & $1$ & Arbitrary $L^2$ ridge sums & $1/24$ \\
\midrule
This work$^{\ddagger}$ & Uniform on a cube & $\boldsymbol{C_\gamma d}$ & $1$ & Arbitrary $L^2$ ridge sums & $\boldsymbol{1/4-\gamma-e^{-cd}}$ \\
This work & Product of two-interval uniforms & $\boldsymbol{18\sqrt d}$ & $1$ & ReLU (unrestricted) & $\boldsymbol{1/4-e^{-cd}}$ \\
This work & Boxes around codeword pairs & $\boldsymbol{d^{o(1)}}$ & $1$ & ReLU (unrestricted) & $\boldsymbol{1/4-e^{-cd}}$ \\
\bottomrule
\end{tabular}}\par
\vspace{4pt}
\begin{minipage}{\textwidth}
\raggedright\footnotesize
$^{\dagger}$~\citet{venturi} measure error using the squared complex modulus.\par
$^{\ddagger}$~The bound holds for every fixed $0<\gamma<1/8$.
\end{minipage}
\end{table}

Prior work has established exponential depth separations under diverse target, distributional, and weight assumptions (Table~\ref{tab:related}), yet the conditions under which they hold differ substantially. Early unrestricted-weight separations used heavy-tailed inputs and a Lipschitz constant $L$ growing polynomially in $d$ \citep{eldan,venturi}. On a bounded domain, \citet{daniely} still used polynomial $L$ while imposing an exponential cap on the shallow weights. A larger $L$ allows the target to vary sharply over short distances. Dilating the input domain can reduce $L$ to $1$ at the cost of increasing the support radius $R$, whereas shrinking the output amplitude can likewise lower $L$ but may allow a constant predictor to achieve the target accuracy. To isolate the effect of dimension, \citet{ses} asked whether a superpolynomial depth separation still holds when regularity, support radius, and approximation accuracy are all independent of $d$.

\citet{srv} answered this question affirmatively under bounded shallow weights. Their construction exploits coordinate dependence to place regions encoding distinct binary strings inside the unit ball so that even strings differing in a single bit remain a constant distance apart. Requiring independent coordinates restricts how probability mass can be arranged in space. Indeed, under uniform sampling on a cube of constant side length, polynomial-width shallow ReLU networks already suffice to approximate all targets with a fixed Lipschitz bound to any fixed accuracy \citep{hsu}.

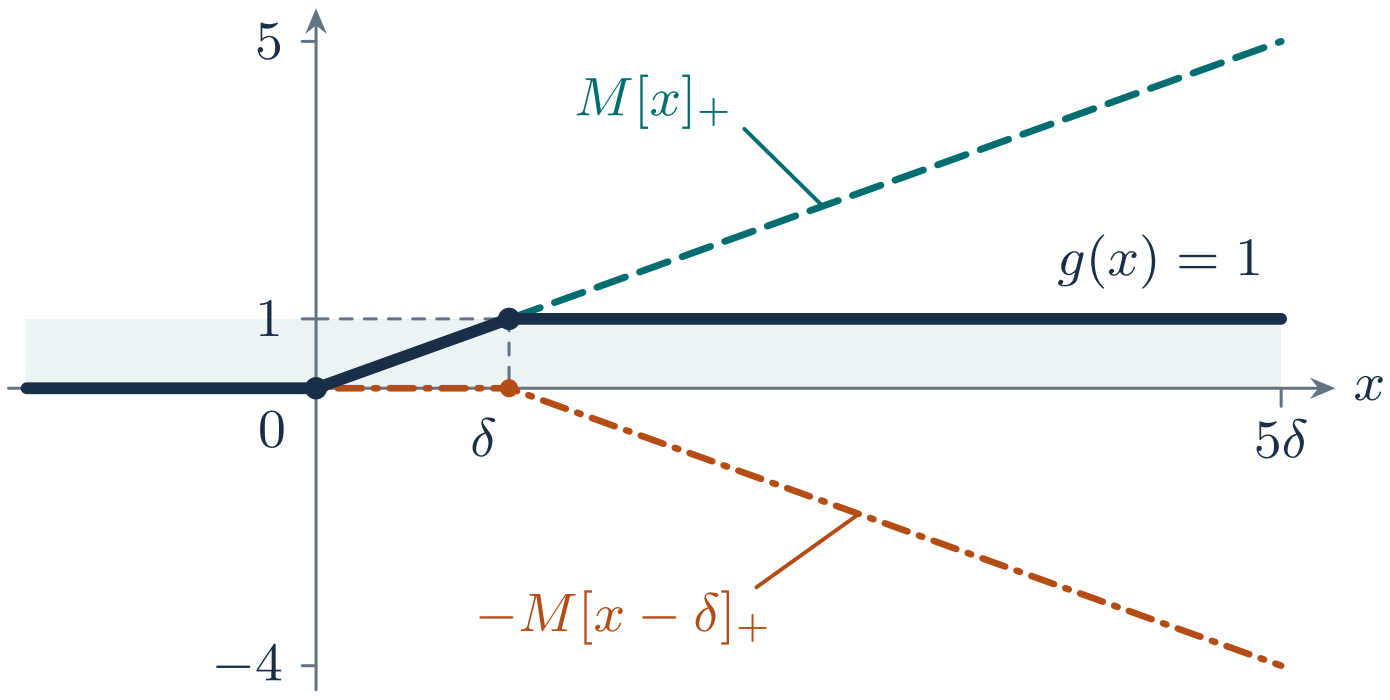
\begin{figure}[htbp]
\centering
\paperplot{.59\linewidth}{%
\begin{tikzpicture}[paper plot]
 \path[use as bounding box] (0,0) rectangle (233,118);
 \fill[figTeal!8] (7,54) rectangle (215,65.5);
 \draw[plot axis,line arrow] (4,54)--(224,54) node[right=3pt] {$x$};
 \draw[plot axis,line arrow] (55,4)--(55,117);
 \foreach \h/\val in {8/-4,65.5/1,111.5/5}{
   \draw[plot axis] (52.7,\h)--(55,\h);
   \node[anchor=east] at (49.5,\h) {$\val$};
 }
 \draw[threshold] (55,65.5)--(87,65.5)--(87,54);
 \draw[plot axis] (215,54)--(215,51);
 \node[anchor=north] at (215,48.8) {$5\delta$};
 \node[anchor=north east] at (50,50) {$0$};
 \node[anchor=north east] at (85,49) {$\delta$};
 \draw[figTeal,line width=1.15pt,dash pattern=on 5pt off 2.5pt] \firstUnit;
 \draw[figRust,line width=1.1pt,dash pattern=on 4pt off 2pt on .6pt off 2pt] \secondUnit;
 \draw[figInk,line width=1.95pt] \networkSum;
 \foreach \p in {(55,54),(87,65.5)} \fill[figInk] \p circle (1.85pt);
 \fill[figRust] (87,54) circle (1.5pt);
 \node[text=figTeal] at (111,101.5) {$M[x]_+$};
 \draw[figTeal,line width=.65pt] (126,97)--(139,84.1875);
 \node[text=figRust] at (106,16) {$-M[x-\delta]_+$};
 \draw[figRust,line width=.65pt] (128,21)--(145,33.15625);
 \node[anchor=east] at (212,75) {$g(x)=1$};
\end{tikzpicture}%
}
\caption{The solid curve is the sum of two weighted ReLUs. Their slopes cancel for $x>\delta$.}
\label{fig:cancellation}
\end{figure}

With unrestricted shallow weights, the norm of the network need not control the contributions of individual units. For example, Figure~\ref{fig:cancellation} shows the sum
\[
 g(x)=M[x]_+-M[x-\delta]_+,\qquad \delta=1/M.
\]
For every $M>0$, $g$ takes values in $[0,1]$, even as the sum of the absolute output coefficients, $2M$, tends to infinity.

Under Gaussian inputs, \citet{bgo} bounded the $L^2$ norm of each ridge function, a restriction later removed for radial targets \citep{sotagauss}. For compactly supported distributions and $1$-Lipschitz targets, recent unrestricted-weight constructions still use large support radii, namely $2^{\Theta(d^3)}$ on disjoint cubes \citep{safran} and $Cd^3$ on a uniform ball against sums of arbitrary $L^2$ ridge functions \citep{sota}.

For product distributions, we obtain a dimension-independent width bound with unrestricted shallow weights at fixed regularity, support radius, and accuracy, ruling out even superpolynomial separation. We determine the optimal radius for exponential separation under independence and show that dependence can lower it below every positive power of $d$. We also study the statistical counterpart in nonparametric regression, where classical rates \citep{stone} leave the joint dependence on dimension and radius implicit.

We make three main contributions.
\begin{itemize}
\item We prove that the optimal radius for exponential depth separation on a uniform cube is $\Theta(d)$, even against arbitrary square-integrable ridge sums. For unrestricted shallow ReLU networks, the optimal radius over all product distributions is $\Theta(\sqrt d)$ (Theorem~\ref{th:sep}). We construct an absolutely continuous distribution with dependent coordinates that admits exponential separation against unrestricted shallow ReLU networks at radius $d^{o(1)}$ (Theorem~\ref{th:dependent}). Passing to the product of its marginals removes the exponential separation for the same target while preserving the distribution of the input norm.

\item We characterize the worst-case shallow approximation width $\W$ and minimax regression sample complexity $\N$ of bounded $L$-Lipschitz functions under product distributions. For all $d\ge1$, $L,R\ge0$, and $0<\eps\le1/8$,
\[
 \log(2+\W)\asymp\log(2+\eps^2\N)
 \asymp 1+d\log\!\left(1+\frac{(LR/\eps)^2}{d}\right),
\]
where $\asymp$ denotes equivalence up to absolute constant factors. The regression bound holds even when the marginals and the independent coordinate system are unknown (Theorem~\ref{th:curve}).

\item We develop two techniques for lower bounds without weight restrictions. Translated lines control cancellation among ReLU units for both product and dependent inputs. A rank-one matrix test handles sums of arbitrary square-integrable ridge functions. For dependent inputs, we use multiplicity codes to construct a polynomial-width depth-three ReLU network while controlling its global Lipschitz constant.
\end{itemize}

\section{Setup and Notation}\label{sec:setup}

\paragraph{Network models.}
We count affine layers, including the scalar readout, and define the width of a network as the maximum number of neurons in any hidden layer. Writing $[z]_+=\max\{z,0\}$, the class $\cS_s$ of depth-two, or shallow, ReLU networks of width $s$ consists of functions
\begin{equation}\label{eq:net}
  g(x)=a^\top x+b+\sum_{j=1}^s c_j[u_j^\top x+t_j]_+,
\end{equation}
where $a,u_j\in\R^d$ and $b,c_j,t_j\in\R$. We allow a free affine term and impose no restrictions on the parameters. A depth-three network has two hidden layers.

\paragraph{Ridge functions.}
On the uniform cube we also consider the larger class $\cR_s$ of ridge sums
\[
  g(x)=a^\top x+b+\sum_{j=1}^s h_j(w_j^\top x),
\]
with $a,w_j\in\R^d$ and $b\in\R$. The univariate functions $h_j$ may differ across units and have no norm cap, subject only to each $h_j(w_j^\top X)$ being square-integrable under the input distribution. Thus $\cR_s$ contains $\cS_s$ for compactly supported inputs, as well as shallow networks with GELU, SiLU, or Softplus activations.

\paragraph{Input distributions.}
An input distribution $\mu$ has support radius at most $R$ if $\|X\|_2\le R$ almost surely for $X\sim\mu$, and it is a product distribution if the coordinates of $X$ are mutually independent. We study two families of product distributions. For $a>0$, let $\mu_{d,a}$ be the distribution of $a(\sigma+V)$, where $\sigma_1,\ldots,\sigma_d$ are independent signs equally likely to be $+1$ or $-1$ and $V_1,\ldots,V_d$ are independent and uniform on $[-1/8,1/8]$, independent of $\sigma$. In particular,
\[
  \mu_{d,16}=\mathrm{Unif}([-18,-14]\cup[14,18])^{\otimes d}
\]
is uniform over $2^d$ disjoint boxes near the corners of $[-18,18]^d$, occupying a fraction $(2/9)^d$ of the cube, and the sign parity $\chi(x)=\prod_{i=1}^d\sgn(x_i)$ is constant on each box. For $R>0$, let $\nu_{d,R}=\mathrm{Unif}([-R/\sqrt d,R/\sqrt d]^d)$ be the uniform distribution on the cube of support radius $R$. Both $\mu_{d,16}$ and $\nu_{d,18\sqrt d}$ have support radius $18\sqrt d$.

\paragraph{Notation.}
We use the Euclidean norm $\|\cdot\|_2$, often written $\|\cdot\|$, and measure Lipschitz continuity with respect to it. The mean squared error (MSE) between $g$ and $f$ under $\mu$ is
\[
  \risk_\mu(g,f)=\|g-f\|_{L^2(\mu)}^2=\E_{X\sim\mu}|g(X)-f(X)|^2,
\]
and $\eps>0$ denotes the root mean squared error (RMSE) tolerance. All logarithms are natural, and $c,C>0$ denote absolute constants whose values may change between occurrences.

\section{Depth Separation}\label{sec:depth}

\begin{theorem}[Optimal radii for exponential depth separation]\label{th:sep}
The following depth-three ReLU networks are globally $1$-Lipschitz and $[0,1]$-valued. There exists an absolute constant $c>0$ such that both lower bounds below hold for all sufficiently large $d$ and all $s\le e^{cd}$.

\textup{\textbf{(i) General product distributions.}}
Under the product distribution $\mu_{d,16}$ of support radius $18\sqrt d$, there exists a network $\Fpar_d$ with hidden widths $2d$ and $O(d^2)$ that equals $(1+\chi)/2$ throughout the support, such that every $g\in\cS_s$ satisfies
\begin{equation}\label{eq:sep}
 \risk_{\mu_{d,16}}(g,\Fpar_d)\ge\tfrac14-e^{-cd}.
\end{equation}

\textup{\textbf{(ii) Uniform cube distributions.}}
For every fixed $0<\gamma<1/8$, there exists a constant $C_\gamma>0$ such that under the uniform cube distribution $\nu=\nu_{d,C_\gamma d}$ of support radius $C_\gamma d$, there exists a network $\Fcube_d$ with both hidden widths $O_\gamma(d)$ such that every $g\in\cR_s$ satisfies
\begin{equation}\label{eq:sepcube}
\begin{aligned}
 \risk_\nu(g,\Fcube_d)&\ge \Var_\nu(\Fcube_d)-e^{-cd}\\
 &\ge \tfrac14-\gamma-e^{-cd},
\end{aligned}
\end{equation}
where the threshold for $d$ may depend on $\gamma$.

\textup{\textbf{(iii) Matching approximation upper bounds.}}
Fix $L,\eps>0$. For every globally $L$-Lipschitz target taking values in $[-1,1]$, the width of a shallow ReLU network required to achieve RMSE $\eps$ is:
\begin{itemize}
\item at most $e^{o(d)}$ under every product distribution of support radius $R=o(\sqrt d)$;
\item at most $e^{o(d)}$ under the uniform cube distribution $\nu_{d,R}$ when $R=o(d)$, and at most polynomial in $d$ when $R=O(\sqrt d)$ \citep[Theorem~6 and Fact~3]{hsu}.
\end{itemize}
\end{theorem}

Theorem~\ref{th:sep} establishes the optimal separation radius as $\Theta(\sqrt d)$ for general product distributions and $\Theta(d)$ under uniform sampling on a cube. The optimality of the first threshold follows from Theorem~\ref{th:curve}. For the uniform cube, our lower bound against arbitrary square-integrable ridge sums matches the known ReLU approximation upper bound, and we provide a self-contained proof of the latter in Appendix~\ref{app:cosine}. In both constructions, for width $s\le e^{cd}$, shallow models improve upon the best constant predictor by at most an exponentially small amount in MSE. Moreover, at the same support radius $18\sqrt d$ and any fixed RMSE $0<\eps<1/2$, uniform sampling on the cube admits polynomial-width shallow approximations for every bounded $1$-Lipschitz target in the class, whereas independent two-interval sampling admits an exponential depth separation.

How essential is coordinate independence to the $\Theta(\sqrt d)$ threshold?

\begin{theorem}[Exponential depth separation at subpolynomial radius]\label{th:dependent}
There are absolute constants $c,C,A>0$ such that for every sufficiently large $d$ there exist an absolutely continuous distribution $\mu_d$ on $\R^d$ with dependent coordinates and support radius at most
\[
 R_d=\exp\!\left(C\sqrt{\log d\,\log\log d}\right)=d^{o(1)}
\]
and a depth-three ReLU network $F_d:\R^d\to[0,1]$ of width at most $d^A$. The network is globally $1$-Lipschitz and satisfies
\[
 \risk_{\mu_d}(g,F_d)\ge\tfrac14-e^{-cd}
 \qquad\text{for every }g\in\cS_s,\quad s\le e^{cd}.
\]
Moreover, $F_d(X)$ is uniform on $\{0,1\}$ for $X\sim\mu_d$, and $F_d$ is constant on the ball of radius $c$ about each point of $\supp\mu_d$.
\end{theorem}

The network is locally constant on a neighborhood of the support. Since its two labels are equally likely, the best constant predictor has MSE $1/4$, within $e^{-cd}$ of the lower bound.

Let $\widetilde\mu_d=\bigotimes_{j=1}^d(\mu_d)_j$ be the product of the one-dimensional marginals of $\mu_d$. In our construction, each coordinate has the same absolute value at every box center. The noise coordinates are independent and symmetric, so the magnitudes $|X_1|,\ldots,|X_d|$ are already independent under $\mu_d$ (Appendix~\ref{app:dep-finish}). Thus $\widetilde\mu_d$ preserves their joint distribution and hence the distribution of $\|X\|_2$.

For any fixed RMSE tolerance $0<\eps\le1/8$, Theorem~\ref{th:curve} bounds the shallow width needed to approximate $F_d$ under every product distribution of support radius at most $R_d$ by
\[
 \exp\!\left(O(1+R_d^2/\eps^2)\right)=\exp(d^{o(1)}).
\]
For the same $F_d$ and tolerance $\eps$, changing only the dependence from $\widetilde\mu_d$ to $\mu_d$ raises the required width from at most $\exp(d^{o(1)})$ to at least $\exp(\Omega(d))$.

\begin{figure}[htbp]
\centering
\paperplot{\linewidth}{%
\begin{tikzpicture}[paper plot,y=.94pt,
 wall/.style={draw=figAxis,line width=.72pt},
 fold/.style={draw=figRust,line width=1.02pt},
 base line/.style={draw=figInk,line width=1.12pt},
 translate/.style={draw=figTeal,line width=.95pt,dash pattern=on 4pt off 2.35pt},
 hinge/.style={draw=figRust,fill=white,line width=1.1pt},
 mesh/.style={draw=figInk!33,line width=.24pt},
 projection/.style={draw=figAxis!85,line width=.5pt,densely dotted}]
 \colorlet{facet}{orange!25!white}
 \path[use as bounding box] (0,0) rectangle (486,160);
 \draw[plot grid,line width=.52pt] (161,3)--(161,157) (322,3)--(322,157);
 \node[panel heading] at (79,153) {(a) ReLUs create folds};
 \node[panel heading] at (243,153) {(b) Translated lines};
 \node[panel heading] at (404,153) {(c) Cancellation between adjacent jumps};

 \surfacePoints
 \filldraw[draw=figAxis,fill=figPale,line width=.55pt]
    (baseF0)--(baseF5)--(baseB5)--(baseB0)--cycle;
 \fill[facet] (baseF2)--(baseF3)--(baseB3)--(baseB2)--cycle;
 \foreach \i in {1,4} \draw[wall] (baseF\i)--(baseB\i);
 \foreach \i in {2,3} \draw[fold] (baseF\i)--(baseB\i);
 \foreach \i in {0,...,5} \draw[projection] (baseF\i)--(faceF\i);
 \draw[plot axis,line arrow] (baseF0)--(9,118) node[above right=2pt] {$g(x)$};
 \draw[plot axis,line arrow] (baseF5)--(141,14.43) node[right=3pt] {$x_1$};
 \draw[plot axis,line arrow] (baseB5)--(152,58.68) node[above=2pt] {$x_2$};
 \draw[base line] (floor0)--(floor5) node[right=5pt] {$\ell_0$};
 \draw[hinge] (floor2) circle (2.05pt);
 \fill[figRust] (floor3) circle (2.05pt);
 \node[text=figRust,anchor=north east] at (65,12) {$\Pi_j$};
 \node[text=figRust,anchor=north west] at (89,11.5) {$\Pi_{j+1}$};
 \foreach \i/\j/\tone in {0/1/figTeal!14,1/2/figSteel!37,2/3/facet,
                             3/4/figSteel!37,4/5/figTeal!14}{
    \fill[\tone] (faceF\i)--(faceB\i)--(faceB\j)--(faceF\j)--cycle;
    \foreach \t in {.25,.5,.75}
      \draw[mesh] ($(faceF\i)!\t!(faceB\i)$)--($(faceF\j)!\t!(faceB\j)$);
    \foreach \t in {.3333,.6667}
      \draw[mesh] ($(faceF\i)!\t!(faceF\j)$)--($(faceB\i)!\t!(faceB\j)$);
    \draw[draw=figInk!90,line width=.68pt]
      (faceF\i)--(faceB\i)--(faceB\j)--(faceF\j)--cycle;
 }
 \foreach \i in {2,3} \draw[fold] (faceF\i)--(faceB\i);
 \draw[base line] (trace0)--(trace1)--(trace2)--(trace3)--(trace4)--(trace5);
 \draw[hinge] (trace2) circle (2.05pt);
 \fill[figRust] (trace3) circle (2.05pt);

 \begin{scope}[shift={(187,23)},x=.94pt]
   \planPoints
   \filldraw[fill=figPale!70,draw=figGrid,line width=.55pt] (0,0) rectangle (120,110);
   \fill[facet] (low1)--(high1)--(high2)--(low2)--cycle;
   \foreach \i in {0,3} \draw[wall] (low\i)--(high\i);
   \foreach \i in {1,2} \draw[fold] (low\i)--(high\i);
   \node[text=figRust,anchor=south east] at (51,113) {$\Pi_j$};
   \node[text=figRust,anchor=south west] at (77,113) {$\Pi_{j+1}$};
   \foreach \k in {1,2}{
     \draw[translate,line arrow] (shift\k)--(end\k) node[right=4pt,text=figTeal] {$\ell_{\k}$};
     \draw[draw=figTeal,line width=1.32pt] (left\k)--(right\k);
   }
   \draw[base line,line arrow] (shift0)--(end0) node[right=4pt] {$\ell_0$};
   \node at (113,86) {$v$};
   \foreach \k in {0,1,2}{
     \draw[hinge] (left\k) circle (2.2pt);
     \fill[figRust] (right\k) circle (2.2pt);
   }
   \foreach \k in {0,2}
     \node[anchor=east] at ($(left\k)+(-4,4.5)$) {$z_j^{(\k)}$};
   \node[anchor=east] at ($(left1)+(-4,-16)$) {$z_j^{(1)}$};
   \foreach \k in {1,2} \draw[figInk,line width=.8pt,line arrow] (shift0)--(shift\k);
   \fill[figInk] (shift0) circle (1.6pt);
   \node at (16,10) {$\sigma_0 e_1$};
   \node[rotate=90] at (-4,32) {$\sigma_0 e_2$};
   \node[text=figRust] at (70,14) {$A_j$};
 \end{scope}
 \node at (243,8) {$z_j^{(k)}-z_j^{(0)}=\sigma_0 e_k-\sigma_0(q_j)_k v$};

 \begin{scope}[shift={(331,0)}]
   \sectionPoints
   \fill[facet] (tick1) rectangle ($(tick2)+(0,62)$);
   \draw[plot axis,line arrow] (4,73)--(146,73) node[right=3pt] {$t$};
   \draw[threshold] (tick1)--(knot1) (tick2)--(knot2);
   \draw[base line,line width=1.32pt] (knot0)--(knot1)--(knot2)--(knot3);
   \draw[fold,line width=1.65pt] (knot1)--(knot2);
   \draw[hinge] (knot1) circle (2.35pt);
   \fill[figRust] (knot2) circle (2.3pt);
   \node at (26,132) {$g(\ell_0(t))$};
   \node at (31,111) {$A_{j-1}$};
   \node[text=figRust] at (63,116) {$A_j$};
   \node at (130,119) {$A_{j+1}$};
   \node[below=4pt] at (tick1) {$r_j$};
   \node[below=4pt] at (tick2) {$r_{j+1}$};
   \draw[figAxis,span arrow,line width=.54pt] ($(tick1)+(1,6)$)--($(tick2)+(-1,6)$)
     node[midway,fill=facet,inner xsep=1pt,inner ysep=0pt] {$\delta_j$};
   \node at (47,45) {$+{\color{figRust}A_j}\cdot G_j$};
   \node at (101,45) {$-{\color{figRust}A_j}\cdot G_{j+1}$};
   \draw[chart leader,line arrow] (47,36)--(61,19);
   \draw[chart leader,line arrow] (101,36)--(89,19);
   \node at (75,8) {$ {\color{figRust}A_j}\cdot(G_j-G_{j+1})$};
 \end{scope}
\end{tikzpicture}%
}
\caption{One affine piece $A_j\cdot\bar x$ in three views ($d=2$). (a) The highlighted folds project onto $\Pi_j$ and $\Pi_{j+1}$. (b) The open circles move along $\Pi_j$ as the line shifts. (c) The two jumps along $\ell_0$ contain $A_j$ with opposite signs.}
\label{fig:lines}
\end{figure}
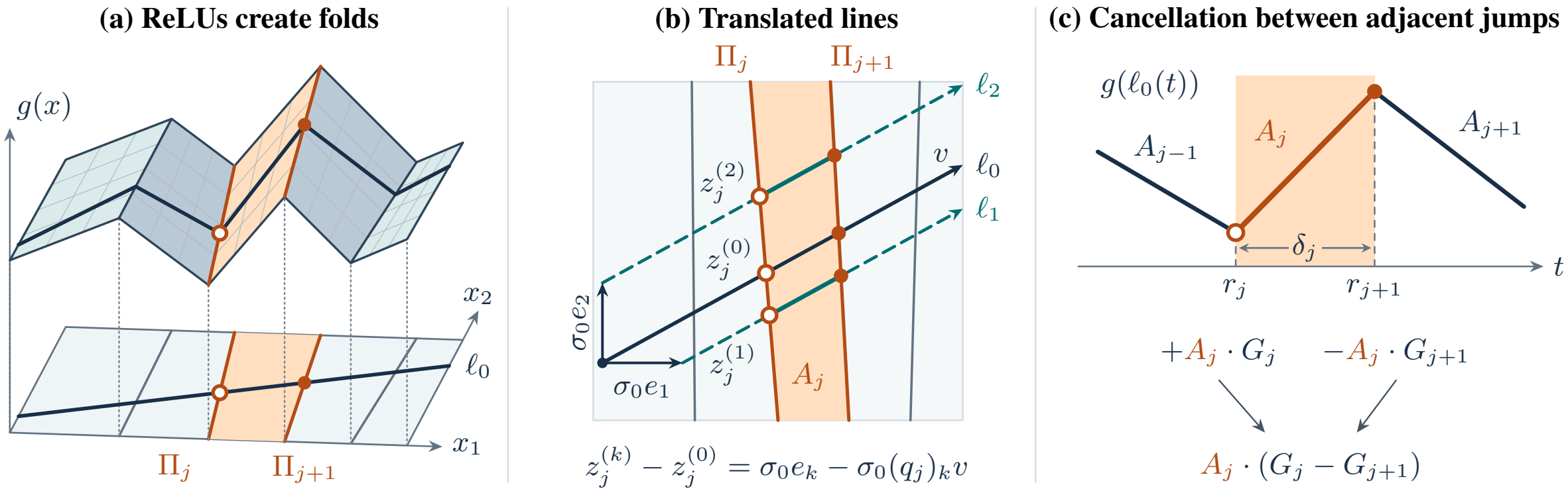

\subsection{Translated Lines}\label{sec:translated}

\paragraph{Shallow network lower bound.}
Geometrically, a shallow ReLU network forms a continuous piecewise affine surface folded along hyperplanes tilted in arbitrary directions (Figure~\ref{fig:lines}a). Restricting $g$ to a single line $\ell_0$ reveals only the slope along $\ell_0$, so we recover the remaining affine coefficients from $d$ parallel translates (Figure~\ref{fig:lines}b) and pair adjacent slope jumps along $\ell_0$ to preserve cancellation (Figure~\ref{fig:lines}c).

Rescale to $\mu=\mu_{d,1}$ and smooth the noise distribution inside each sign box, leaving a margin $\zeta>0$ from its boundary to accommodate the translations below, giving $Z=\sigma+V\sim\omega$ (Appendix~\ref{app:parity}). Because the signs are independent and equally likely to be $+1$ or $-1$, the signed measure $\dd\rho=\chi\dd\omega$ integrates every affine function to zero for $d\ge2$. Writing $\bx=(x,1)$, $p_j=(u_j,t_j)$, and $H(p)=\int[p\cdot\bx]_+\dd\rho$, the parity correlation becomes $\int g\dd\rho=\sum_j c_jH(p_j)$. Bounding this sum term by term discards cancellation and introduces the uncontrolled factor $\sum_j|c_j|$ (Figure~\ref{fig:cancellation}).

Normalize $\|u_j\|=1$ for nonconstant units and merge coincident hyperplanes; since $[z]_+-[-z]_+=z$, the function $H$ is even. To study the network near each hyperplane separately, we choose smooth even cutoffs forming a partition of unity on the parameter centers $\pm p_i$ with $H(p_i)\ne0$, yielding localized functions $H_i$ that remain even and positively homogeneous of degree one with $\sum_i H_i(p_j)=H(p_j)$ even when their neighborhoods overlap (Appendix~\ref{app:lines}). Below we fix one such $H_i$ and consider lines passing near the corresponding hyperplane $\Pi_i=\{x:p_i\cdot\bx=0\}$.

Choose a line $\ell_0(t)=y+tv$ transverse to all hyperplanes $\Pi_j=\{x:p_j\cdot\bx=0\}$, so that with $q_j=p_j/(u_j\cdot v)$ the crossings occur at $r_j=-q_j\cdot(y,1)$. A small random perturbation of $y$ ensures that all consecutive crossings satisfy the relative spacing bound
\begin{equation}\label{eq:prop}
 \delta_j:=r_{j+1}-r_j\ge P^{-C}\|q_{j+1}-q_j\|,
\end{equation}
where $P$ is polynomial in $d$, $s$, and the inverse localization scales. Shifting to $\ell_k(t)=\ell_0(t)+\sigma_0 e_k$ moves crossing $r_j$ by $-\sigma_0(q_j)_k$, so nearly parallel hyperplanes shift almost identically and their gap $\delta_j$ changes by at most $\sigma_0\|q_{j+1}-q_j\|$. A single inverse-polynomial shift $\sigma_0$ therefore preserves the crossing order and keeps every gap comparable to its original length, even when $\delta_j\ll\sigma_0$.

Corresponding intervals across the translated lines share the same active units, so $g(x)=A_j\cdot\bx$ on each. On a short segment of length $\delta_j$ where $\|g\|_{L^2}\le N_i$, affine estimates bound endpoint values by $O(N_i\delta_j^{-1/2})$, whereas the slope $\lambda=A_j\cdot(v,0)$ along $v$ can reach $O(N_i\delta_j^{-3/2})$. As $\delta_j\to0$, the slope can thus diverge by an extra factor of $1/\delta_j$ relative to the endpoint values. To handle this component separately, we decompose the affine vector as
\[
 A_j=D_j+\lambda q_j,
\]
where $D_j$ defines an affine function with zero slope along $v$. Because $q_j\cdot(z_j^{(k)},1)=0$ at each left endpoint $z_j^{(k)}$ on $\Pi_j$ and $D_j\cdot(v,0)=0$, the displacement along $v$ drops out and
\[
 g(z_j^{(k)})-g(z_j^{(0)})=\sigma_0(D_j)_k .
\]
These $d$ differences recover the spatial entries of $D_j$ and one endpoint value gives its intercept, yielding $\|D_j\|\lesssim_P N_i\delta_j^{-1/2}$ alongside $|\lambda|\lesssim_P N_i\delta_j^{-3/2}$ up to polynomial factors in $P$.

At each crossing, the affine vector jumps by $A_j-A_{j-1}=\lambda_j q_j$ with slope jump $\lambda_j=c_j|u_j\cdot v|$, and evenness with homogeneity gives $c_jH_i(p_j)=\lambda_jH_i(q_j)$. Writing $G_j=\nabla H_i(q_j)$ with zero outer gradients, Euler's identity $H_i(q_j)=q_j\cdot G_j$ and summation by parts yield
\begin{equation}\label{eq:parts}
 \sum_j \lambda_j H_i(q_j)=\sum_j A_j\cdot(G_j-G_{j+1}).
\end{equation}
On interior intervals, \eqref{eq:prop} places neighboring parameters within $O(\delta_j)$ up to polynomial factors, so the local $C^2$ bound gives $\|G_j-G_{j+1}\|=O(\delta_j)$. Moreover, by Euler's identity $q_j\cdot G_{j+1}$ is the first-order Taylor expansion of $H_i(q_j)$ around $q_{j+1}$, so the remainder $q_j\cdot(G_j-G_{j+1})$ is $O(\delta_j^2)$. Both parts of $A_j$ in \eqref{eq:parts} thus yield the same gap factor,
\[
 \underbrace{\delta_j^{-1/2}\delta_j}_{D_j}
 =\underbrace{\delta_j^{-3/2}\delta_j^2}_{\lambda q_j}=\sqrt{\delta_j},
\]
eliminating any dependence on the minimum gap.

Finally, conditioning on lines near $\Pi_i$ incurs a factor $m_i^{-1/2}$ in $N_i$, where the $\omega$-mass $m_i$ of a thin slab around $\Pi_i$ is positive because $H(p_i)\ne0$ (Appendix~\ref{app:lines}). The geometry of the translated lines requires no independence. We use the distribution to bound the density ratio of each small translate of $\omega$ relative to $\mu$ and to derive two estimates for $H$ and its first two derivatives. For the two-interval product distribution, Fourier analysis using parity and smoothed noise gives exponential decay (Lemma~\ref{le:signed}), while the unsigned projection density near $\Pi_i$ gives a factor $m_i^{2/3}$ (Lemma~\ref{le:unsigned}). Multiplying their $1/4$ and $3/4$ powers gives $(m_i^{2/3})^{3/4}=m_i^{1/2}$, cancelling the line-selection cost $m_i^{-1/2}$ while preserving exponential decay.

Choosing $\zeta=e^{-\eta d}$ for a small constant $\eta>0$, Lemma~\ref{le:lines} gives $|\E_\omega\chi g|\le e^{-cd}\|g\|_{L^2(\mu)}$ for $s\le e^{cd}$. Since the target has correlation $1/2$ with $\chi$ and the density ratio between $\omega$ and $\mu$ is at most $1+e^{-\Omega(d)}$, applying Cauchy--Schwarz and rescaling to $\mu_{d,16}$ proves \eqref{eq:sep} (Appendix~\ref{app:parity}).

\paragraph{Deep network construction.}
Let $\psi$ be the piecewise linear ramp extracting coordinate signs, so $\sum_i\psi(x_i/16)$ counts positive signs on the support. Feeding this count directly into a triangular wave $p$ interpolating $p(k)=(-1)^k$ can incur $\Theta(\sqrt d)$ gradients in the gaps. Since flipping signs of terms in an integer sum preserves its parity, we average equivalent parity representations generated by the first $d$ columns $D_0$ of a Walsh--Hadamard matrix of order $n=2^{\lceil\log_2 d\rceil}$:
\[
 \Fpar_d(x)=\tfrac12+\tfrac{(-1)^d}{2n}\sum_{j=1}^n p((D_0\psi(x/16))_j).
\]
The average thus equals $(1+\chi)/2$ throughout the support, while orthogonality, $D_0^\top D_0=nI$, bounds its global Lipschitz constant by $1/8$; here $a=16$ is chosen for convenience, since the same ramp gives Lipschitz bound $2/a$ while the shallow lower bound is scale-invariant (Appendices~\ref{app:parity} and~\ref{app:deep}).

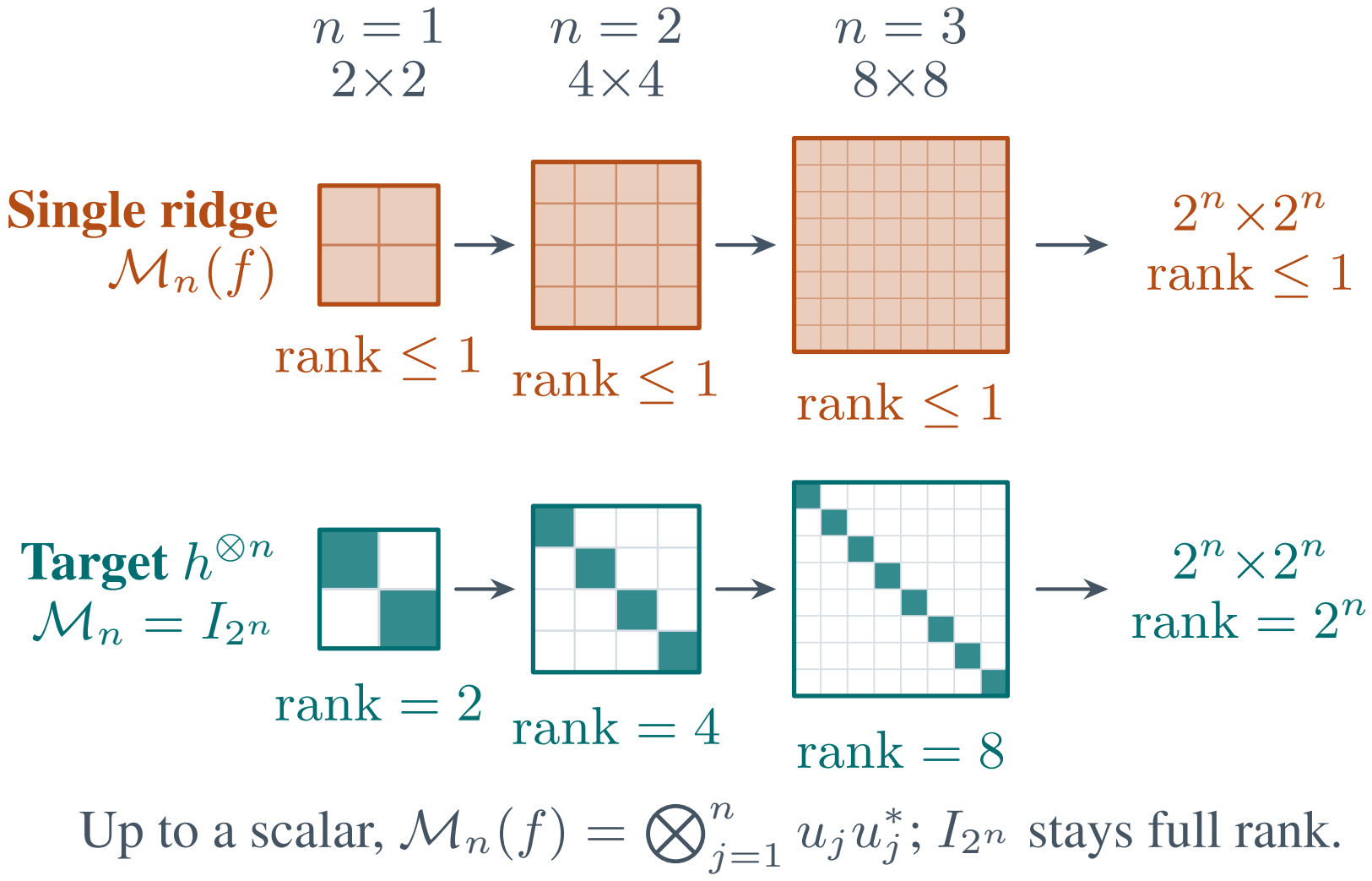
\begin{figure}[htbp]
\centering
\paperplot{.69\linewidth}{%
\begin{tikzpicture}[paper plot]
\path[use as bounding box] (0,0) rectangle (234,148);

 \node[small label,align=right,text=figRust,anchor=east] at (44,106) {\textbf{Single ridge}\\$\mathcal M_n(f)$};
 \node[small label,align=right,text=figTeal,anchor=east] at (44,48) {\textbf{Target $h^{\otimes n}$}\\$\mathcal M_n=I_{2^n}$};

 \node[tick label,align=center] at (61,138) {$n=1$\\[-1pt]$2{\times}2$};
 \begin{scope}[shift={(51,96)}]
   \fill[figRust!28] (0,0) rectangle (20,20);
   \draw[draw=figRust!70,line width=.45pt] (0,10)--(20,10) (10,0)--(10,20);
   \draw[draw=figRust,line width=.75pt] (0,0) rectangle (20,20);
 \end{scope}
 \node[tick label,text=figRust] at (61,87) {$\mathrm{rank}\le 1$};
 \begin{scope}[shift={(51,38)}]
   \fill[white] (0,0) rectangle (20,20);
   \fill[figTeal!80] (0,10) rectangle (10,20);
   \fill[figTeal!80] (10,0) rectangle (20,10);
   \draw[draw=figGrid,line width=.45pt] (0,10)--(20,10) (10,0)--(10,20);
   \draw[draw=figTeal,line width=.75pt] (0,0) rectangle (20,20);
 \end{scope}
 \node[tick label,text=figTeal] at (61,29) {$\mathrm{rank}=2$};

 \draw[line arrow,figGray,line width=.6pt] (74,106)--(84,106);
 \draw[line arrow,figGray,line width=.6pt] (74,48)--(84,48);

 \node[tick label,align=center] at (101,138) {$n=2$\\[-1pt]$4{\times}4$};
 \begin{scope}[shift={(87,92)}]
   \fill[figRust!28] (0,0) rectangle (28,28);
   \foreach \k in {1,2,3}{
     \draw[draw=figRust!65,line width=.35pt] (0,\k*7)--(28,\k*7) (\k*7,0)--(\k*7,28);
   }
   \draw[draw=figRust,line width=.75pt] (0,0) rectangle (28,28);
 \end{scope}
 \node[tick label,text=figRust] at (101,83) {$\mathrm{rank}\le 1$};
 \begin{scope}[shift={(87,34)}]
   \fill[white] (0,0) rectangle (28,28);
   \foreach \i in {0,...,3}{
     \fill[figTeal!80] (\i*7,21-\i*7) rectangle (\i*7+7,28-\i*7);
   }
   \foreach \k in {1,2,3}{
     \draw[draw=figGrid,line width=.35pt] (0,\k*7)--(28,\k*7) (\k*7,0)--(\k*7,28);
   }
   \draw[draw=figTeal,line width=.75pt] (0,0) rectangle (28,28);
 \end{scope}
 \node[tick label,text=figTeal] at (101,25) {$\mathrm{rank}=4$};

 \draw[line arrow,figGray,line width=.6pt] (118,106)--(128,106);
 \draw[line arrow,figGray,line width=.6pt] (118,48)--(128,48);

 \node[tick label,align=center] at (149,138) {$n=3$\\[-1pt]$8{\times}8$};
 \begin{scope}[shift={(131,88)}]
   \fill[figRust!28] (0,0) rectangle (36,36);
   \foreach \k in {1,...,7}{
     \draw[draw=figRust!55,line width=.25pt] (0,\k*4.5)--(36,\k*4.5) (\k*4.5,0)--(\k*4.5,36);
   }
   \draw[draw=figRust,line width=.75pt] (0,0) rectangle (36,36);
 \end{scope}
 \node[tick label,text=figRust] at (149,79) {$\mathrm{rank}\le 1$};
 \begin{scope}[shift={(131,30)}]
   \fill[white] (0,0) rectangle (36,36);
   \foreach \i in {0,...,7}{
     \fill[figTeal!80] (\i*4.5,31.5-\i*4.5) rectangle (\i*4.5+4.5,36-\i*4.5);
   }
   \foreach \k in {1,...,7}{
     \draw[draw=figGrid,line width=.25pt] (0,\k*4.5)--(36,\k*4.5) (\k*4.5,0)--(\k*4.5,36);
   }
   \draw[draw=figTeal,line width=.75pt] (0,0) rectangle (36,36);
 \end{scope}
 \node[tick label,text=figTeal] at (149,21) {$\mathrm{rank}=8$};

 \draw[line arrow,figGray,line width=.6pt] (172,106)--(184,106);
 \node[small label,align=center,text=figRust] at (208,106) {$2^n{\times}2^n$\\$\mathrm{rank}\le 1$};
 \draw[line arrow,figGray,line width=.6pt] (172,48)--(184,48);
 \node[small label,align=center,text=figTeal] at (208,48) {$2^n{\times}2^n$\\$\mathrm{rank}=2^n$};

 \node[small label,text=figGray] at (117,6) {Up to a scalar, $\mathcal M_n(f)=\bigotimes_{j=1}^n u_j u_j^*$; $I_{2^n}$ stays full rank.};
\end{tikzpicture}%
}
\caption{The rank-one matrix test. Each coordinate pair doubles the matrix dimension. A single ridge function contributes rank at most one (shown for equal entries, up to a scalar), while the ideal target $h^{\otimes n}$ maps to the full-rank identity matrix $I_{2^n}$.}
\label{fig:rankone}
\end{figure}

\subsection{Rank-One Matrix Test}

\paragraph{Shallow network lower bound.}
A general ridge function need not be differentiable, yet it still depends on the input through a single linear projection. For a smooth ridge function $f(x)=\sigma(w^\top x+t)$, this structure appears as a Hessian of rank at most one,
\[
 \nabla^2 f(x)=\sigma''(w^\top x+t)\,ww^\top.
\]
Transferring derivatives onto a smooth test function via integration by parts and taking tensor products across coordinate pairs lets the test matrix grow exponentially in dimension while each ridge term keeps rank at most one.

Working first on $[0,1]^d$, group the first $2n$ coordinates into $n=\lfloor d/2\rfloor$ pairs $x_1,\ldots,x_n$. Choose a smooth real function $\phi$ compactly supported in $(0,1)^2$, symmetric under swapping coordinates and reflecting either about $1/2$, and normalize $h=\Delta\phi$, where $\Delta=\partial_1^2+\partial_2^2$ is the Laplacian, so that $\|h\|_2=1$. With $b=(\partial_1+\mathrm i\partial_2)^2\phi$, define the complex $2\times2$ kernel and the $2^n\times2^n$ test matrix
\[
 \mathcal K=\begin{pmatrix}h&b\\\overline b&h\end{pmatrix},\qquad
 \mathcal M_n(f)=\int_{[0,1]^d} f(x)\bigotimes_{j=1}^n\mathcal K(x_j)\dd x .
\]
The diagonal and off-diagonal entries of $\mathcal K$ play distinct roles: the identical diagonal entries $h$ allow the trace to extract the target correlation, while the complex off-diagonal entries $b$ and $\overline b$ are chosen so that every ridge function maps to a matrix of rank at most one after integration by parts. In particular, $\tr(\mathcal M_n(f))=2^n\langle f,h^{\otimes n}\rangle$, and symmetry together with integration by parts yields $\mathcal M_n(h^{\otimes n})=I_{2^n}$ as well as the complementary norm bound $\|\mathcal M_n(f)\|_{\mathrm F}\le2^{n/2}\|f\|_2$ (Appendix~\ref{app:cube}).

Indeed, for a smooth ridge $f(x)=\sigma(w^\top x+t)$, integrating all $2n$ derivatives by parts onto $\sigma$ pulls out a single scalar integral common to all entries, leaving a tensor product of $2\times2$ factors. For a coordinate pair with weights $(u,v)$ in $w$, writing $z=u+\mathrm i v$ shows that the corresponding factor is
\[
 \begin{pmatrix}|z|^2&z^2\\\bar z^2&|z|^2\end{pmatrix}
 =\begin{pmatrix}z\\\bar z\end{pmatrix}
  \begin{pmatrix}\bar z&z\end{pmatrix},
\]
which has rank at most one, and hence so does their tensor product. At a fixed direction, polynomial approximation in $L^2$ of the projection distribution extends the rank-one bound to every square-integrable univariate function by continuity. Counting the affine term as one ridge, $\mathcal M_n(g)$ has rank at most $s+1$ for every $g\in\cR_s$, so Cauchy--Schwarz on its nonzero singular values yields
\[
\begin{aligned}
 |\langle g,h^{\otimes n}\rangle|
 &=2^{-n}|\tr(\mathcal M_n(g))|\\
 &\le 2^{-n}\sqrt{s+1}\,\|\mathcal M_n(g)\|_{\mathrm F}\\
 &\le 2^{-n/2}\sqrt{s+1}\,\|g\|_2.
\end{aligned}
\]
Each additional pair of coordinates doubles the dimension of the test matrix while a single ridge function still contributes rank at most one (Figure~\ref{fig:rankone}).

\paragraph{Deep network construction.}
Approximating $h^{\otimes n}$ directly could accumulate errors across blocks, so we first show that the matrix test tolerates a constant-size perturbation in every block. Writing a unit-norm block function as $v=\alpha h+w$ with $w\perp h$ and expanding $v^{\otimes n}$, we apply the rank estimate to the $h$ blocks and Cauchy--Schwarz to the rest; by the binomial theorem, $2^{-n/2}$ becomes $(|\alpha|/\sqrt2+\|w\|_2)^n$, which still decays exponentially whenever $\|w\|_2$ is a sufficiently small constant independent of $d$.

Guided by this stability, we choose a piecewise linear spline $B$, symmetric about $1/2$, that alternates between zero and one over $N$ periods with short linear transitions, where $N$ is a sufficiently large fixed integer independent of $d$. Outside the transitions, $B(x)=(1-\sgn(\cos(2\pi Nx)))/2$. We apply $B$ to each of the $2n$ coordinates, sum the outputs, and feed the sum into a period-two wave with flat peaks and troughs. Shifting the wave by one reverses its sign, so its Fourier expansion contains only odd harmonics, each factoring into two-dimensional block functions
\[
 v_a(x,y)=\exp\big(\mathrm i\pi a(B(x)+B(y))\big)
\]
for odd integers $a$. On the plateau regions, all odd harmonics agree pointwise with the same oscillating sign product $\sgn(\cos(2\pi Nx))\sgn(\cos(2\pi Ny))$. Approximating this sign pattern by a mean-zero trigonometric polynomial, solving a periodic Poisson equation, and applying a smooth cutoff yields an admissible $h=\Delta\phi$ within $L^2$ distance $1/20$ of every $v_a$ simultaneously, with the cutoff derivative errors controlled by taking $N$ large (Appendix~\ref{app:cube}). By the perturbation bound above, a single matrix test controls the correlation between the full signed wave and every shallow ridge sum, while the flat portions keep the rescaled $[0,1]$-valued target variance close to $1/4$.

Both hidden layers have linear width $O_\gamma(d)$. Before dilation the gradient norm is $O_\gamma(\sqrt d)$, so scaling the cube side length to $2C_\gamma\sqrt d$ makes the network globally $1$-Lipschitz and yields the support radius $C_\gamma d$ in Theorem~\ref{th:sep}.

\paragraph{Matching upper bound on the uniform cube.}
Rescaling the uniform cube of support radius $R$ to $[0,1]^d$ gives a target $f$ with Lipschitz constant at most $A=2LR/\sqrt d$. In the orthonormal product cosine basis, its coefficients satisfy the gradient-energy identity
\[
 \sum_{\alpha\in\Z_{\ge0}^d}\pi^2\|\alpha\|^2|c_\alpha|^2
 =\int_{[0,1]^d}\|\nabla f\|^2\le A^2.
\]
Retaining only frequencies with $\|\alpha\|^2\le M=O(A^2/\eps^2)$ therefore controls the truncation error and leaves at most $\binom{d+M}{M}$ index tuples. Expanding each product of cosines and interpolating by piecewise linear splines yields a shallow ReLU network of width $e^{o(d)}$ when $R=o(d)$ and polynomial in $d$ when $R=O(\sqrt d)$ for fixed $L,\eps$ (Appendix~\ref{app:cube}).

\subsection{Beyond Product Distributions}\label{sec:dependent}

In Section~\ref{sec:translated}, every sign pattern occurs and flipping one sign changes the label, so a globally $1$-Lipschitz realization needs a constant gap on each axis. We instead encode two independent uniform messages $a,b\in\{0,1\}^k$ separately as words in $\{\pm1/\sqrt n\}^n$, with $k,n=\Theta(d)$. Changing one bit can move many coordinates while the centers stay within radius $O(1)$. The inner-product sign $M_{ab}=(-1)^{\sum_i a_i b_i}$ gives a shallow width lower bound of $e^{\Omega(k)}=e^{\Omega(d)}$. The radius depends on how we recover the bits. If a random parity query recovers each requested bit exactly and includes any given position with probability at most $Q/n$, we can realize the labels with a globally $O(\sqrt Q)$-Lipschitz network. Dilating by $\Theta(\sqrt Q)$ then gives a globally $1$-Lipschitz network at radius $O(\sqrt Q)$, which is subpolynomial for our choice $Q=d^{o(1)}$.

\paragraph{Shallow network lower bound.}
To apply Lemma~\ref{le:lines}, we bound the Fourier transforms of signed projections. At the encoded centers the phase $e^{\mathrm i\xi\cdot x}$ factors as $f(a)h(b)$ because each block depends on only one message, regardless of dependence within a block. By the Walsh--Hadamard identity $MM^\top=2^k I$, for $|f|,|h|\le1$ we have
\[
 \left|2^{-2k}\sum_{a,b}f(a)M_{ab}h(b)\right|\le 2^{-k/2}.
\]
We append a sufficiently large constant number of independent uniform signs $\pm1$, multiply $M_{ab}$ by their product and thicken the centers into boxes with independent noise. Conditioning on the noise and auxiliary signs preserves the factorization. With at least two auxiliary signs, we can flip the label while leaving any given coordinate fixed. Thus the signed measure integrates every affine function to zero. For each projection we can also choose an auxiliary coordinate with coefficient small relative to the projected noise scale. Flipping that sign leaves both codewords fixed and gives the local slab estimate in Lemma~\ref{le:lines} (Appendix~\ref{app:dep-projections}).

\paragraph{Deep network construction.}
To recover $a_i$, we draw a random set $S_i$ of positions independently of the message. For every realization, the parity of the queried bits equals $a_i$. Put
\[
 h_j(x)=\cos\!\left(\frac{\pi}{2}(1+\sqrt n\,x_j)\right),\qquad
 f_S(x)=\prod_{j\in S}h_j(x),\qquad P_i(x)=\E f_{S_i}(x).
\]
Since $h_j$ maps $\pm1/\sqrt n$ to $\mp1$, the continuous readout $P_i$ equals $(-1)^{a_i}$ at the encoded center. Differentiating the product gives
\[
 \|\nabla f_S\|^2
 =\frac{\pi^2 n}{4}
 \underbrace{\sum_{j\in S}(1-h_j^2)\prod_{\ell\in S\setminus\{j\}}h_\ell^2}_{\le 1}
 \le\frac{\pi^2 n}{4}.
\]
The sum is the probability of exactly one failure in independent trials with success probabilities $h_j^2$. Since $\partial_j f_{S_i}=0$ for $j\notin S_i$, we have $\partial_j P_i=\E[\one_{\{j\in S_i\}}\partial_j f_{S_i}]$. Applying Cauchy--Schwarz, using $\Prob(j\in S_i)\le Q/n$ and summing over $j$ gives
\[
 \|\nabla P_i\|^2\le \frac Qn\,\E\|\nabla f_{S_i}\|^2\le\frac{\pi^2 Q}{4}.
\]

Summing over $k$ bits could undo this gain. We estimate each bit from its readout $p$ using a polynomial $U$ with $U(1)=0$, $U(-1)=1$ and $U'(p)=-c_t(1-p^2)^t$ for $t=\lceil\log d\rceil$ and $c_t=O(\sqrt t)$ (Appendix~\ref{app:continuous}). Let $u$ be the inner product of the estimates and $v$ the sum of $[2(1-p^2)]^t$ over both blocks. At the centers, $u$ is the exact integer inner product and the uncertainty $v$ vanishes. Differentiating gives
\[
 \|\nabla u\|\lesssim \sqrt{tQ}\,2^{-t}v,\qquad
 \|\nabla v\|\lesssim t\sqrt Q\,v^{1-1/t}.
\]
The factors $(1-p^2)^t$ sum to $2^{-t}v$, so $2^{-t}$ offsets $\sqrt t$ and $\|\nabla u\|=O(\sqrt Q)$ for $v\le1$. In the second bound, H\"older's inequality limits the cost of summing over the two blocks to $(2k)^{1/t}=O(1)$.

To make the output constant for $v\ge1$, choose a piecewise linear wave $\phi$ with bounded slopes, $|\phi|\le1$, $\phi=(-1)^j$ near each relevant integer $j$ and $\phi=0$ outside $[-2d,2d]$. For $d^2\le\tau\le d^3$, $\phi(u+\tau v)$ gives the inner-product sign at the centers and vanishes for $v\ge1$ since $0\le u\le k\le d$.

A single shift can amplify $\nabla v$ by $d^3$. In the average $\Phi(u,v)$ with density $1/(\tau\log d)$, the factor $\tau$ from the chain rule cancels $1/\tau$. Thus the coefficient of $\nabla v$ is
\[
 \partial_v\Phi(u,v)
 =\frac{1}{\log d}\int_{d^2}^{d^3}\phi'(u+\tau v)\dd\tau
 =\frac{\phi(u+d^3v)-\phi(u+d^2v)}{v\log d},\qquad v\ne0.
\]
For $v>0$, the two formulas give $|\partial_v\Phi|\lesssim\min\{d^3,1/v\}/\log d$, while the bounded slopes give $|\partial_u\Phi|=O(1)$. Thus $1/\log d$ offsets the $t$ in $\|\nabla v\|$. Since $\min\{d^3,1/v\}v^{1-1/t}\le d^{3/t}=O(1)$, the averaged gradient is $O(\sqrt Q)$.

Each $f_S$ has absolute Fourier coefficient sum at most one. The degree-$O(\log d)$ transformations increase it only polynomially. We sample polynomially many frequencies and interpolate each cosine by a ReLU spline. The first layer then approximates $u,v$ uniformly and their gradients almost everywhere on a cube of polynomial side length. Ramps add the count of negative auxiliary signs to the estimate of $u$. A ReLU penalty with small Lipschitz constant vanishes near the support and raises the estimate of $v$ to at least one outside the cube, where all waves vanish. The second layer implements a finite average with global Lipschitz bound $O(\sqrt Q)$ (Appendix~\ref{app:realization}).

We use multiplicity codes \citep{ksy,kmrs} to keep $Q$ small. Storing a polynomial and its low-order derivatives on a grid of $q^m$ points over a field of size $q$ lets us recover them by interpolation along random lines. The field size contributes $\log q\asymp(\log d)/m$ to $\log Q$, and the numbers of derivatives and directions contribute $O(m\log m)$. Taking $m\asymp\sqrt{\log d/\log\log d}$ balances these terms at $O(\sqrt{\log d\,\log\log d})$. Dilating by $\Theta(\sqrt Q)$ makes the network globally $1$-Lipschitz and gives the radius $R_d$ in Theorem~\ref{th:dependent} (Appendix~\ref{app:dependent}).

\section{Approximation and Regression}\label{sec:approx}

We now return to independent inputs. On the uniform cube, gradient energy controls the high-frequency tail of the cosine expansion. Under a general product distribution, however, probability mass can concentrate on disjoint regions where the gradient vanishes but the target values differ. We characterize the worst-case shallow approximation width over all product distributions and its statistical counterpart in nonparametric regression.

Let $\cF_L$ denote the class of globally $L$-Lipschitz functions $\R^d\to[-1,1]$. Over all product distributions $\mu$ of support radius at most $R$, define the worst-case shallow approximation width
\[
 \W=\sup_{\mu}\sup_{f\in\cF_L}\min\{s:\exists g\in\cS_s,\ \risk_\mu(g,f)\le\eps^2\}.
\]
In the regression problem, the learner observes i.i.d.\ samples $(X_i,Y_i)_{i=1}^n$ with $|Y|\le1$ and $\E[Y\mid X]=f(X)$ for an unknown $f\in\cF_L$, where $UX\sim\mu$ for an unknown orthogonal matrix $U\in O(d)$ and unknown product distribution $\mu$ supported in $B_2^d(R)$. Let $\N$ be the smallest sample size $n$ for which some measurable learner, outputting any measurable predictor $\widehat f$, attains $\E\risk_{\mathcal L(X)}(\widehat f,f)\le\eps^2$ uniformly over all such models, where the expectation is over both the training data and any internal randomness.

\begin{samepage}
\begin{theorem}[Common exponent]\label{th:curve}
Uniformly over all $d\ge1$, $L,R\ge0$, and $0<\eps\le1/8$,
\begin{equation}\label{eq:law}
 \boxed{\log(2+\W)\asymp\log(2+\eps^2\N)\asymp T,}
\end{equation}
where $T=1+d\log\big(1+(LR/\eps)^2/d\big)$ and $\asymp$ denotes equivalence up to absolute constant factors. For $R>0$, both lower bounds hold even for absolutely continuous product distributions with known independent axes.
\end{theorem}
\end{samepage}

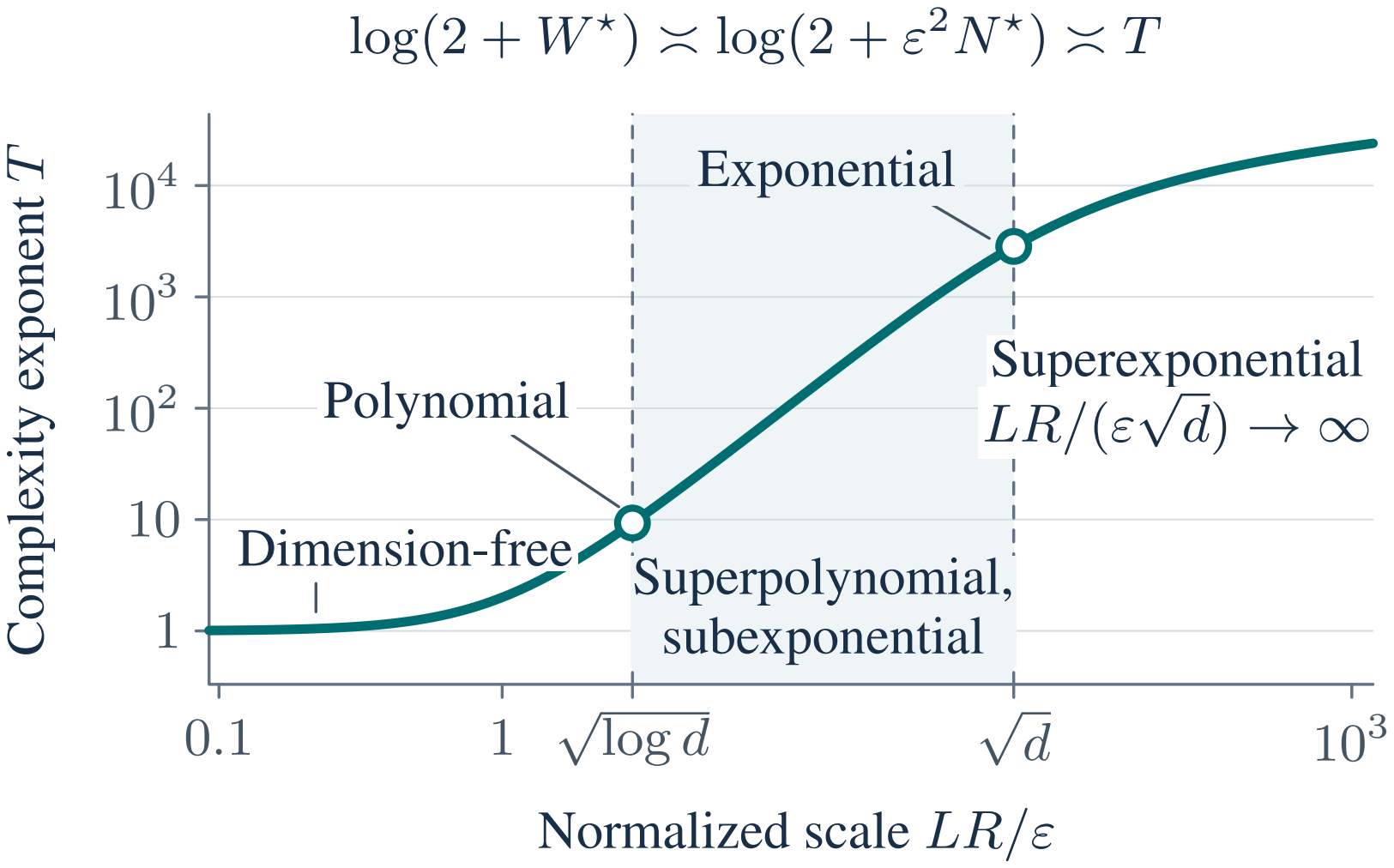
\begin{figure}[htbp]
\centering
\paperplot{.68\linewidth}{%
\begin{tikzpicture}[paper plot]
\path[use as bounding box] (0,0) rectangle (234,150);
 \node at (127,140) {$\log(2+W^\star)\asymp\log(2+\varepsilon^2 N^\star)\asymp T$};
 \fill[figPale] (\polynomialX,31) rectangle (\exponentialX,127);
 \foreach \h/\lab in {\tickA/1,\tickB/10,\tickC/10^2,\tickD/10^3,\tickE/10^4}{
   \draw[plot grid] (35,\h)--(231,\h);
   \draw[plot axis] (32.8,\h)--(35,\h);
   \node[tick label,anchor=east] at (30.3,\h) {$\lab$};
 }
 \draw[plot axis] (35,127)--(35,31)--(231,31);
 \foreach \xx/\lab in {\leftX/0.1,\oneX/1,\polynomialX/\sqrt{\log d},\exponentialX/\sqrt d,\rightX/10^3}{
   \draw[plot axis] (\xx,31)--(\xx,28.8);
   \node[tick label] at (\xx,22) {$\lab$};
 }
 \foreach \xx in {\polynomialX,\exponentialX}{
    \draw[threshold] (\xx,31)--(\xx,127);
 }
 \node[rotate=90] at (5,79) {Complexity exponent $T$};
 \node at (134,5.7) {Normalized scale $LR/\varepsilon$};
 \draw[figTeal,line width=1.6pt] \scaleCurve;
 \draw[chart leader] (53,43.2)--(53,48);
 \node[small label,anchor=west,fill=white,inner sep=.8pt] at (39,54) {Dimension-free};
 \draw[chart leader] (86,73)--(104,60.9);
 \node[small label,fill=white,inner sep=1pt] at (75,78) {Polynomial};
 \draw[chart leader] (153,114)--(166.4,106.1);
 \node[small label,fill=figPale,inner sep=1.3pt] at (139,117) {Exponential};
 \node[small label,align=center,text=figInk,fill=figPale,inner sep=.35pt] at (138.4,43.3) {Superpolynomial,\\subexponential};
 \node[small label,align=center,fill=white,inner sep=.7pt] at (198,85) {Superexponential};
 \node[small label,fill=white,inner sep=.7pt] at (198,75) {$LR/(\varepsilon\sqrt d)\to\infty$};
 \foreach \px/\py in {\polynomialX/\polynomialY,\exponentialX/\exponentialY}
   \draw[draw=figTeal,fill=white,line width=1.2pt] (\px,\py) circle[radius=2.5pt];
\end{tikzpicture}%
}
\caption{The common exponent $T=1+d\log(1+(LR/\eps)^2/d)$ in Theorem~\ref{th:curve}, plotted on logarithmic axes at $d=\exampleDimension$. The labels indicate the growth of $\W$ and $\eps^2\N$ as $d$ varies, and the vertical guides mark the polynomial and exponential scales of $LR/\eps$.}
\label{fig:scale}
\end{figure}

In particular, for fixed $L$ and $\eps$, any support radius $R=o(\sqrt d)$ gives $\log(2+\W)=o(d)$. Together with Theorem~\ref{th:sep}(i), this establishes $\Theta(\sqrt d)$ as the optimal separation radius for general product distributions. Moreover, a bounded normalized scale $LR/\eps$ yields dimension-free bounds, while larger scales transition continuously across the regimes in Figure~\ref{fig:scale}.

\subsection{Approximation Upper Bound}

Assume $LR>0$ and let $r_i=\operatorname{ess\,sup}|X_i|$. Because the coordinates are independent, all of them can approach their extrema simultaneously with positive probability, yielding the geometric constraint
\[
 \sum_{i=1}^d r_i^2\le R^2.
\]
Even under this constraint, many coordinates with small $r_i$ can combine in numerous ways, so approximating coordinate by coordinate reintroduces explicit dependence on $d$.

To control all coordinates jointly, rescale the input to $Z=LX/\eps$ and the centered target by $1/\eps$, leaving a $1$-Lipschitz function $f_0$ with normalized coordinate bounds $a_i=Lr_i/\eps$ satisfying $\sum_i a_i^2\le D:=(LR/\eps)^2$. Let $Z_{-i}$ denote all coordinates of $Z$ except the $i$-th, let $Z^{(i)}$ replace $Z_i$ by an independent copy, and define $V_i(h)=\E\Var(h(Z)\mid Z_{-i})$. Applying the Lipschitz bound separately on each axis yields only an $O(d)$ bound on $\sum_{i:a_i>0}V_i(f_0)/a_i^2$. We instead approximate $f_0$ by its Moreau envelope
\[
 h(z)=\min_y\left\{f_0(y)+\frac{\|z-y\|^2}{2t}\right\}
\]
for a small constant $t>0$. Fixing a minimizer $y$ at $z$ and setting $v=(z-y)/t$, the same vector $v$ bounds $h(z+w)$ for every displacement $w$:
\[
 h(z+w)-h(z)\le v^\top w+\frac{\|w\|^2}{2t},\qquad \|v\|\le2.
\]
By exchangeability of $Z$ and $Z^{(i)}$, we have $V_i(h)=\E[h(Z^{(i)})-h(Z)]_+^2$. Applying this one-sided quadratic bound across all coordinates and summing before taking expectations yields
\[
 \sum_{i:a_i>0}\frac{V_i(h)}{a_i^2}\lesssim 1+D.
\]
Hence a fixed normalized scale $D$ controls total coordinatewise variation uniformly in $d$, replacing the gradient-energy bound unavailable for general product distributions.

For arbitrary marginals, directly orthogonalizing trigonometric functions can cause coefficient blow-up when a marginal is nearly atomic. Letting $\Psi_j$ map a coefficient vector to the corresponding linear combination of the first $j$ centered sine and cosine pairs on a rescaled coordinate, we define $B_0=0$ and, for $j\ge1$, positive operators $B_j=I-(I+j^4\Psi_j\Psi_j^*)^{-1}$. For any mean-zero function $r$, these operators satisfy the ridge-regression identity
\[
 \langle r,(I-B_j)r\rangle=\min_b\big\{\|r-\Psi_j b\|_2^2+j^{-4}\|b\|_2^2\big\}.
\]
The penalty $j^{-4}\|b\|_2^2$ prevents coefficient blow-up while weakening as more frequencies become available. Decomposing the positive increments $B_j-B_{j-1}$ on mean-zero functions and adjoining the constant function $1$ at level zero yields a one-dimensional Parseval frame of $L^2$ with stable coefficients and exact energy preservation; independence then allows taking tensor products across axes.

Let $c_\alpha$ denote the tensor-product frame coefficients of $h$ and let $j_i(\alpha)$ be the level of coordinate $i$ in term $\alpha$. On any mean-zero $a_i$-Lipschitz slice $r$ along coordinate $i$, for $j\ge1$ Jackson approximation supplies a degree-$j$ trigonometric polynomial with uniform error $O(a_i/j)$ and coefficient $\ell_2$ norm $O(a_i)$, so the ridge-regression identity yields $\langle r,(I-B_j)r\rangle\lesssim a_i^2/(j+1)^2$ for all $j\ge0$ (Lemma~\ref{le:residual}). Applying Parseval in the remaining coordinates gives two complementary bounds:
\[
\begin{aligned}
 \sum_{\alpha:j_i(\alpha)>0}|c_\alpha|^2 &= V_i(h),\\
 \sum_{\alpha:j_i(\alpha)>j}|c_\alpha|^2 &\lesssim \frac{a_i^2}{(j+1)^2}.
\end{aligned}
\]
The first bound controls which coordinates participate, while the second controls each coordinate's high-frequency tail. We assign each term an additive cost over coordinates and levels: for $D\le d$ we penalize coordinates with small $r_i$ alongside frequency, whereas for $D>d$ we group the first $\lceil a_i\rceil$ levels per axis before charging higher modes. By the two bounds above, the squared-coefficient-weighted total cost is $O(T)$ in both regimes. Truncating at a sufficiently large multiple of $T$ therefore controls the discarded energy while retaining at most $e^{O(T)}$ Fourier modes (Appendix~\ref{app:frame}). Interpolating each mode by a ReLU spline yields a shallow network $g(u)=\sum_j c_j[v_j\cdot u+t_j]_+$ of width at most $e^{CT}$ satisfying $\|f(X)-f(0)-g(X/R)\|_2\le\eps/4$ and $\sum_j|c_j|(\|v_j\|+|t_j|)\le\eps e^{CT}$ (Proposition~\ref{pr:approx}).

\subsection{Matching Lower Bound}\label{sec:lower}

To match the upper bound, we construct a product grid inside the ball $B_2^d(R)$ whose grid points are separated by $\Omega(\eps/L)$. For sufficiently large $D$, when $D\le d$ we place a constant number of sites on each of $\Theta(D)$ coordinates, whereas when $D\gg d$ we place $\Theta(\sqrt{D/d})$ sites on all $d$ coordinates. Both regimes produce a grid of size
\[
 J=\exp(\Theta(T)),
\]
directly explaining the exponent $d\log(1+D/d)$. Thickening each grid point independently into equiprobable boxes yields an absolutely continuous product distribution. Every assignment of labels $\pm4\eps$ to the $J$ boxes extends to a globally $L$-Lipschitz function in $\cF_L$. Any network with MSE at most $\eps^2$ must recover at least a $15/16$ fraction of these signs on some common translate of the grid; counting the sign patterns realizable by a shallow ReLU network then forces $\log(2+\W)\gtrsim T$ (Appendix~\ref{app:packing}).

\subsection{Regression with Unknown Axes}

The approximation construction uses the independent coordinates $UX$, whereas the learner observes samples $(X,Y)$ without knowing the orthogonal matrix $U$. Because composing with $U$ replaces each input weight $v_j$ by $U^\top v_j$ while preserving $\|v_j\|$, the weighted coefficient bound
\[
 \sum_j |c_j|(\|v_j\|+|t_j|)\le B:=\eps e^{CT}
\]
from Proposition~\ref{pr:approx} holds identically in the observed coordinates. The resulting estimator uses $L$, $R$, and $\eps$, but requires neither the marginal distributions nor the independent coordinate system.

The factor $\eps$ in $B$ is essential when $T$ is bounded. Absorbing the unknown intercept $f(0)$ into the same norm budget could inflate $B$ to order one, forcing a direct uniform-deviation bound on squared loss to require $\eps^{-4}$ samples to control errors at scale $\eps^2$. Writing $u=X/R$, we eliminate any constant shift by pairing two independent observations $(X,Y)$ and $(X',Y')$ and minimizing the empirical average of the paired loss
\[
 \ell_g=\tfrac12\big(Y-Y'-g(u)+g(u')\big)^2.
\]
By the law of total variance, its population expectation satisfies
\[
 \E\ell_g=\E\Var(Y\mid X)+\Var\big(f(X)-g(u)\big),
\]
which is unaffected by adding a constant to $g$. Controlling the Rademacher complexity of the norm-bounded class via contraction and Euclidean duality \citep{ney} bounds the excess variance by $O(\eps^2)$ using $O(\eps^{-2}e^{CT})$ pairs, and a fresh sample mean of residuals recovers the intercept at the same sample order, giving $\N\le \eps^{-2}e^{O(T)}$ (Appendix~\ref{app:stats}).

For the matching lower bound, we reuse the $J=\exp(\Theta(T))$ product boxes from Section~\ref{sec:lower}, draw independent uniform signs $\theta_1,\ldots,\theta_J\in\{-1,1\}$, and draw binary responses $Y\in\{-1,1\}$ with conditional mean $4\eps\theta_j$ in box $j$. Flipping one sign $\theta_j$ changes the distribution only in that box, giving KL divergence $O(\eps^2/J)$ per observation. With fewer than $cJ/\eps^2$ samples, any learner incurs constant error probability averaged over the boxes and random signs, so some fixed labeling forces $\log(2+\eps^2\N)\gtrsim T$ (Appendix~\ref{app:testing}).

\section{Conclusion}\label{sec:conclusion}

Under uniform sampling on a cube, exponential depth separation first occurs at radius $\Theta(d)$, even against arbitrary square-integrable ridge sums. For shallow ReLU networks with unrestricted weights, allowing arbitrary independent marginals reduces the optimal radius to $\Theta(\sqrt d)$. With dependent coordinates, even $d^{o(1)}$ suffices. Our approximation and regression bounds quantify the effect of independence across dimensions, support radii, and accuracy levels.

The optimal radius for general distributions remains open. Consider a globally $1$-Lipschitz, $[0,1]$-valued depth-three ReLU network of polynomial width. Can approximating such a network to fixed accuracy under a distribution of constant support radius require exponential width for shallow ReLU networks with unrestricted weights? For product inputs, does the $\Theta(\sqrt d)$ separation extend to arbitrary square-integrable ridge sums? Can computationally efficient learners attain the minimax sample bounds without knowing the radius or Lipschitz constant?

\section*{Formal Verification}
\addcontentsline{toc}{section}{Formal Verification}
Using Lean~4 and Mathlib, we formalized Theorems~\ref{th:sep}, \ref{th:dependent}, and~\ref{th:curve}, including the fixed-marginal comparison following Theorem~\ref{th:dependent} and all supporting results in Appendices~\ref{app:lines}--\ref{app:dependent}.

\section*{Impact Statement}
\addcontentsline{toc}{section}{Impact Statement}
This paper studies how sampling distributions affect neural network approximation and the sample size required for regression. Its results concern worst-case mathematical models. We anticipate no direct societal impact specific to these results.

\section*{AI Disclosure Statement}
\addcontentsline{toc}{section}{AI Disclosure Statement}
The authors formulated the research questions and provided the mathematical intuition and initial constructions underlying this work. OpenAI's GPT models were used in developing the mathematical arguments and proofs, drafting the manuscript, refining its exposition and language through successive revisions, and producing the Lean formalization. AI tools also assisted with literature searches, typesetting, and figure preparation. The authors reviewed the mathematical arguments, revised and proofread the manuscript, and personally checked the correspondence between the formalized Lean statements and the mathematical claims in the paper. The mathematical results do not use model outputs as experimental data, and the authors take full responsibility for the work.

\phantomsection
\addcontentsline{toc}{section}{References}
\bibliography{references}
\bibliographystyle{icml2027}

\clearpage
\appendix
\section{Cancellation for ReLU sums}\label{app:lines}

Let $\mu,\omega$ be probability distributions and $\rho$ a finite signed measure integrating every affine function to zero. Write $\bx=(x,1)$ (and similarly $\by=(y,1)$ below), $p=(u,t)\in\R^{d+1}$, and denote its bias by $t_p=t$. We call $p$ normalized if $\|u\|=1$. Define $H(p)=\int[p\cdot\bx]_+\dd\rho(x)$. Put $m_p=\omega\{x:|p\cdot\bx|\le h\}$ and $J(H,q)=|H(q)|+\|\nabla H(q)\|+\|\nabla^2 H(q)\|_{\op}$. We differentiate with respect to all $d+1$ parameters, including the bias, before restricting to normalized parameters.

\begin{lemma}[Translated lines]\label{le:lines}
Suppose $\rho,\omega$ are supported in $B_2^d(B)$ with $B\ge2$, $H$ is $C^2$ for $u\ne0$, $0<h<1/10$, and $0<\ell\le h/(10(B+2))$. Suppose every translate of $\omega$ by a vector of length at most $100h$ is dominated by $K\mu$. For normalized $p,q$ with $|t_p|\le B$ and $\|q-p\|\le\ell$, assume
\begin{equation}\label{eq:jet}
 J(H,q)\le E\sqrt{m_p}.
\end{equation}
Then for every $g\in\cS_s$,
\begin{equation}\label{eq:cancel}
 \left|\int g\dd\rho\right|\le CP^C\sqrt K\, E\|g\|_{L^2(\mu)},
\end{equation}
where $P=10+d+s+B+h^{-1}+\ell^{-1}$.
\end{lemma}

Write $A\lesssim_P B'$ if $A\le CP^C B'$ with absolute constants. We multiply only a fixed number of such bounds, so the degree is independent of the number of hyperplanes.

We localize $H$ near one hyperplane at a time. For a slab of positive mass $m_p$, selecting lines that meet the slab costs a factor $m_p^{-1/2}$ in the $L^2$ estimate. We will keep the factor $\sqrt{m_p}$ from \eqref{eq:jet} until these two factors cancel.

\subsection{Parameter localization}

Normalize the hidden parameters of \eqref{eq:net} by positive homogeneity, absorbing constant units into the affine term. Merge coincident unoriented hyperplanes using $[-z]_+=[z]_+-z$. The remaining normalized parameters $p_j=(u_j,t_j)$ are pairwise distinct even up to sign. Since $\rho$ integrates affine functions to zero, $H(-p)=H(p)$ and $H(\alpha p)=\alpha H(p)$ for $\alpha>0$. If $|t_j|>B$, then $p_j\cdot\bx$ has constant sign on the support of $\rho$. Its positive part is affine there, so $H(p_j)=0$.

Use as centers the parameters with $H(p_i)\ne0$, in any order. If there are none the conclusion holds immediately. Each has $m_i=m_{p_i}>0$ by \eqref{eq:jet}. The same inequality then forces $E>0$, so \eqref{eq:cancel} holds trivially if $\|g\|_{L^2(\mu)}=\infty$. We may thus assume this norm is finite.

On the space of normalized parameters choose smooth even cutoffs $\psi_i$ with values in $[0,1]$, equal to one at $\pm p_i$ and supported within distance $\ell$ of these two points. Take the sum of two smooth bumps in the squared distances to $\pm p_i$ divided by $\ell^2$. Their supports are disjoint since $2\|p_i\|\ge2>2\ell$. Their first two derivative norms are $O(\ell^{-1})$ and $O(\ell^{-2})$. Define, for $u\ne0$,
\[
 \chi_i^0=\psi_i\prod_{k<i}(1-\psi_k),\qquad
 H_i(p)=\chi_i^0(p/\|u\|)\,H(p).
\]
At each center $\sum_i\chi_i^0=1-\prod_i(1-\psi_i)=1$. All remaining network parameters satisfy $H(p_j)=0$. Hence
\[
           \int g\dd\rho=\sum_i\sum_j c_j H_i(p_j).
\]
Each $H_i$ is even and positively homogeneous of degree one. Set $B_1=20d(s+1)(B+4)$. On $\|u\|\ge1/2$, $\|p\|\le B_1$,
\begin{equation}\label{eq:Hloc}
                J(H_i,p)\lesssim_P E\sqrt{m_i}.
\end{equation}
Indeed, a derivative of the cutoff product of order at most two has at most $O((s+1)^2)$ terms, with all undifferentiated factors bounded by one. The first two derivatives of normalization are bounded by $C(1+B_1)$ on this region. Every term still contains $\psi_i$ or one of its derivatives, even when another derivative falls on an earlier cutoff. Hence the normalized point $p/\|u\|$ must lie within $\ell$ of $\pm p_i$ for that term to contribute. By evenness we may apply \eqref{eq:jet} with center $p_i$ in either case. Differentiating $H(aq)=aH(q)$ in $q$ for fixed $a>0$ gives $\nabla H(aq)=\nabla H(q)$ and $\nabla^2 H(aq)=a^{-1}\nabla^2 H(q)$. Taking $a=\|u\|$ costs only a polynomial factor. This proves \eqref{eq:Hloc} without any separation assumption on the centers.

\subsection{Line selection}

Fix $i$. On $B_2^d(B+3)$ the units with $|t_j|>B+3$ are affine and may be absorbed into the affine part. They contribute zero to the localized sum. Choose a vector $v$ satisfying
\[
 \|v\|\le2,\qquad u_i\cdot v\ge1/2,\qquad
          |u_j\cdot v|\ge[20d(s+1)]^{-1}
\]
for every remaining unit. To see existence, add to $u_i$ a uniform vector in $[-1/(4\sqrt d),1/(4\sqrt d)]^d$. The first two conditions hold deterministically. Fix $j$ and choose a coordinate of $u_j$ of magnitude at least $1/\sqrt d$. Conditional on all other coordinates of the perturbation, $u_j\cdot v$ is uniform on an interval of length at least $1/(2d)$. Its density is at most $2d$, so the probability of violating the last condition is at most $2d\cdot 2/[20d(s+1)]=1/[5(s+1)]$. A union bound over the units gives the desired $v$.

Write
\[
 q_j=p_j/(u_j\cdot v)=(a_j,t'_j),\qquad \lambda_j=c_j|u_j\cdot v|.
\]
Then $a_j\cdot v=1$, $\|q_j\|\le B_1$, and $c_j H_i(p_j)=\lambda_j H_i(q_j)$ by positive homogeneity and evenness of $H_i$, the latter covering $u_j\cdot v<0$. On the ball of interest, $g$ is an affine function plus $\sum_j\lambda_j[q_j\cdot\bx]_+$, again by the identity for $[-z]_+$.

Take $Y\sim\omega$ and independently sample $Z$ uniformly in $[-h/(20\sqrt d),h/(20\sqrt d)]^d$. For $y=Y+Z$, set $r_j=-q_j\cdot\by$, the root on the line $y+tv$. Put
\[
 L_0=8h,\qquad \gamma=\frac{h}{10^5d(B+3)(s+1)^2},\qquad
 \sigma_0=\frac{\gamma}{10(B_1+1)} .
\]
Conditional on every $Y$ in the support, with probability at least $3/4$,
\begin{equation}\label{eq:gapevent}
 |r_j-r_k|\ge\gamma\|q_j-q_k\|\quad(j\ne k),\qquad
 \min\{|r_j-L_0|,|r_j+L_0|\}\ge\gamma\quad(\text{all }j).
\end{equation}
Write $\Delta=q_j-q_k=(w,\beta)$. If $\|w\|<\|\Delta\|/(4(B+3))$, then $|w\cdot y+\beta|\ge|\beta|-\|w\|(B+1)\ge\|\Delta\|/2$. Otherwise some coordinate of $w$ has magnitude at least $\|\Delta\|/(4\sqrt d(B+3))$. Conditioning on the other perturbations gives a density at most $40d(B+3)/(h\|\Delta\|)$ for $r_j-r_k$. Multiplying by the excluded length $2\gamma\|\Delta\|$ bounds the failure probability by $80d(B+3)\gamma/h$. For each endpoint, the same calculation uses $\|a_j\|\ge 1/\|v\|\ge1/2$ and gives $40d\gamma/h$. Summing proves \eqref{eq:gapevent}.

Let $e_0=0$ and $e_1,\ldots,e_d$ be the coordinate vectors. For $|t|\le L_0$ the displacement $Z+\sigma_0e_k+tv$ has norm at most $h/20+\sigma_0+16h<17h$. This is less than both $100h$ and $3$, so the translation is admissible and the entire segment stays inside $B_2^d(B+3)$, where the affine reduction is valid. The domination hypothesis, integrated over $Z$ and $t$, gives
\[
 \E_{Y,Z}\sum_{k=0}^d\int_{-L_0}^{L_0}|g(y+\sigma_0e_k+tv)|^2\dd t
              \le 2L_0(d+1)K\|g\|_{L^2(\mu)}^2 .
\]
The slab event $|p_i\cdot\bar Y|\le h$ and \eqref{eq:gapevent} hold jointly with probability at least $3m_i/4$. Set
\begin{equation}\label{eq:lineN}
                N_i^2=\frac{8L_0(d+1)K}{m_i}\|g\|_{L^2(\mu)}^2.
\end{equation}
By Markov's inequality the sum exceeds $N_i^2$ with probability at most $m_i/4$ (zero if $N_i=0$). Fix $(Y,Z)$ satisfying both conditions with sum at most $N_i^2$.

All roots with $H_i(q_j)$ or $\nabla H_i(q_j)$ nonzero satisfy $|r_j|\le L_0/2$. Indeed, $p_j$ lies within $\ell$ of $\pm p_i$. Using the slab event and $\|Z\|\le h/20$ in the numerator and transversality in the denominator gives
\[
 |r_j|=\frac{|p_j\cdot\by|}{|u_j\cdot v|}
 \le\frac{1.05h+(B+2)\ell}{1/2-2\ell}\le L_0/2 .
\]

Translation by $\sigma_0e_k$ moves root $j$ by $-\sigma_0(a_j)_k$ for $k>0$. The change of a pairwise gap is at most $\sigma_0\|q_j-q_l\|$, and the change of an endpoint gap at most $\sigma_0B_1$. By \eqref{eq:gapevent} and the choice of $\sigma_0$, each change is at most one tenth of the original gap. Thus all roots remain on the same side of each endpoint, their ordering is unchanged, and all the corresponding gap lengths lie within a factor two of the originals. This comparison uses the \emph{relative} displacement of two nearby roots.

\subsection{Affine coefficients and slope jumps}

Relabel the interior roots $r_1<\cdots<r_b$ and adjoin $r_0=-L_0$, $r_{b+1}=L_0$. For $0\le j\le b$, let $I_j=[r_j,r_{j+1}]$ and write $g(x)=A_j\cdot\bx$ along this segment. The active set is the same in the interiors of the corresponding segments on all translates. Thus the same $A_j$ works on each, including the endpoints by continuity. Since $a_j\cdot v=1$, we have $A_j-A_{j-1}=\lambda_jq_j$ at each interior root. Put $G_j=\nabla H_i(q_j)$ there and $G_0=G_{b+1}=0$. Only interior roots can contribute to the localized sum, since $H_i(q_j)$ vanishes for $|r_j|>L_0/2$. Euler's identity $q\cdot\nabla H_i(q)=H_i(q)$ and summation by parts give
\begin{equation}\label{eq:ibp}
 \sum_j c_jH_i(p_j)=\sum_{j=1}^b(A_j-A_{j-1})\cdot G_j
                 =\sum_{j=0}^b A_j\cdot(G_j-G_{j+1}).
\end{equation}

On a short interval the slope can be large even when the function values are small. We separate the slope from the coefficients that can be recovered by comparing endpoints on different lines. For a scalar affine function $a$ on an interval of length $\delta_0$, write $c_0$ for its midpoint value and $\lambda$ for its slope. Then $\int a^2=\delta_0 c_0^2+\delta_0^3\lambda^2/12$. At either endpoint, Cauchy--Schwarz gives
\[
 |c_0\pm \delta_0\lambda/2|
 \le\|(1,\pm\sqrt3)\|_2\,\|(c_0,\delta_0\lambda/\sqrt{12})\|_2
 =\frac{2}{\sqrt{\delta_0}}\left(\int a^2\right)^{1/2}.
\]

Now take $1\le j<b$ and $\delta_j=|I_j|$. With $\lambda=A_j\cdot(v,0)$ and $D_j=A_j-\lambda q_j$, we claim
\[
 |\lambda|\le \sqrt{12}N_i \delta_j^{-3/2},\qquad
                       \|D_j\|\lesssim_P N_i \delta_j^{-1/2}.
\]
The slope bound follows from the integral of $g^2$ on the central line. On line $k$ let $r_j^{(k)}$ be the left root of the corresponding interval and put $z_j^{(k)}=y+\sigma_0 e_k+r_j^{(k)}v$. This includes the central line $k=0$. Each interval has length at least $\delta_j/2$, and by \eqref{eq:lineN} the $L^2$ norm of $g$ on it is at most $N_i$. The endpoint estimate therefore gives $|g(z_j^{(k)})|\le 2\sqrt2\,N_i/\sqrt{\delta_j}$.

At these points $q_j\cdot\bar z_j^{(k)}=0$. Also $D_j\cdot(v,0)=0$, so the change in the root parameter along $v$ drops out. For $1\le k\le d$ we obtain
\[
 g(z_j^{(k)})=D_j\cdot\bar z_j^{(k)}
 =D_j\cdot\by+\sigma_0(D_j)_k
 =g(z_j^{(0)})+\sigma_0(D_j)_k .
\]
Subtracting the central value and dividing by $\sigma_0$ controls all spatial entries since $\sigma_0^{-1}\lesssim_P1$. The identity $g(z_j^{(0)})=D_j\cdot\by$ and $\|y\|\le B+1$ then control the intercept.

The segment from $q_j$ to $q_{j+1}$ has spatial part of norm at least $1/2$ throughout because its dot product with $v$ is one. Its length is at most $\delta_j/\gamma$. Applying \eqref{eq:Hloc} along the segment gives
\[
 \|G_j-G_{j+1}\|\lesssim_P E\sqrt{m_i}\,\delta_j,\qquad
 |q_j\cdot(G_j-G_{j+1})|\lesssim_P E\sqrt{m_i}\,\delta_j^2.
\]
Indeed, by Euler's identity the second quantity is the absolute Taylor remainder
$|H_i(q_j)-H_i(q_{j+1})-G_{j+1}\cdot(q_j-q_{j+1})|$. Thus
\[
 |A_j\cdot(G_j-G_{j+1})|
 \le \|D_j\|\,\|G_j-G_{j+1}\|+|\lambda|\,|q_j\cdot(G_j-G_{j+1})|
 \lesssim_P N_i E\sqrt{m_i \delta_j}.
\]
If there are no interior roots, the sum is zero. Otherwise, for each boundary interval $j\in\{0,b\}$, let $m=1$ if $j=0$ and $m=b$ if $j=b$. Since the artificial endpoint has zero gradient by convention, the term in \eqref{eq:ibp} is $\pm A_j\cdot G_m$. If it is nonzero, $G_m\ne0$, so $|r_m|\le L_0/2$ and $|I_j|\ge L_0/2$. As $h^{-1}\le P$, the slope estimate gives $|\lambda|\lesssim_P N_i$. Comparing values at the root $r_m$ on all lines gives $\|A_j-\lambda q_m\|\lesssim_P N_i$, even when the root is the right endpoint. Since $\|q_m\|\le B_1$, also $\|A_j\|\lesssim_P N_i$.

By \eqref{eq:Hloc}, the boundary terms are therefore bounded by $C P^C N_i E\sqrt{m_i}$. The same bound holds on interior intervals since $\delta_j\le2L_0$. The slab mass now cancels, since \eqref{eq:lineN} gives
\[
 N_i\sqrt{m_i}=\sqrt{8L_0(d+1)K}\,\|g\|_{L^2(\mu)} .
\]
Summing over at most $s+1$ intervals per center and at most $s$ centers proves \eqref{eq:cancel}. No inverse minimum gap occurs.

\paragraph{Activation functions.}
A continuous scalar piecewise affine activation with finitely many breakpoints $\tau_k$ equals an affine function plus $\sum_k\Delta_k[z-\tau_k]_+$, where $\Delta_k$ are slope jumps. Thus \eqref{eq:sep} holds with $s$ the total number of breakpoints across shallow units. This includes leaky ReLU and, by $\max(u,v)=v+[u-v]_+$, the maximum of two affine inputs. For a smooth activation the fixed jumps in \eqref{eq:ibp} are absent. Replacing each unit by an approximate spline would multiply approximation errors by unrestricted output coefficients.

\section{Signed projections and the shallow lower bound}\label{app:parity}

We combine a uniform Fourier bound with a local estimate in terms of the slab mass $m_p$. The constants and polynomial degrees below are independent of the trimming parameter $\zeta$.

\subsection{The test distribution}

Set $b=1/8$, $\mu=\mu_{d,1}$ and $0<\zeta\le1/64$. Take independent signs $\sigma_i$ equally likely to be $+1$ or $-1$. Independently in each coordinate, and independently of the signs, let $V_i$ be the sum of a uniform variable of half-width $b-2\zeta$ and four independent uniform variables of half-width $\zeta/4$, all centered. Put $Z=\sigma+V$, $\omega=\mathcal L(Z)$ and $\dd\rho=\chi\dd\omega$. Since $\chi(Z)=\prod_i\sigma_i$, this measure integrates every affine function to zero for $d\ge2$.

The density $\kappa$ of $V_i$ is supported on $[-b+\zeta,b-\zeta]$ and bounded by $(2b-4\zeta)^{-1}$. It is $C^2$ with derivatives through order two bounded by $C\zeta^{-2}$. Each small uniform density is $(2/\zeta)\one_{[-\zeta/4,\zeta/4]}$. Its distributional derivative is $(2/\zeta)(\delta_{-\zeta/4}-\delta_{\zeta/4})$, of total variation $4/\zeta$. For the second derivative of $\kappa$, differentiate two distinct small factors once each. The remaining convolution is continuous and bounded by $(2b-4\zeta)^{-1}$. The same argument handles one derivative. Set
\[
 B=2\sqrt d,\qquad h=\zeta/200,\qquad \ell=h/(100(B+2)),\qquad
 K=\left(\frac b{b-2\zeta}\right)^d.
\]
Each coordinate of the noise stays at least $\zeta$ from the ends of $[-b,b]$. A translation of norm at most $100h=\zeta/2$ therefore stays in the same sign boxes. On each axis the density ratio is at most $b/(b-2\zeta)$, so multiplication gives domination by $K\mu$. In particular $K\le\exp(Cd\zeta)$.

\subsection{A uniform exponential bound}

\begin{lemma}\label{le:signed}
For normalized $p=(u,t)$ with $|t|\le 3\sqrt d$, the function $H$ of Lemma~\ref{le:lines} satisfies
\[
             J(H,p)\le C(d/\zeta)^C e^{-c_0d}
\]
for an absolute $c_0>0$. It is $C^2$ wherever $u\ne0$.
\end{lemma}

\begin{proof}
For a weight $W(Z)$ equal to $1$, $Z_j$ or $Z_j Z_k$, consider the signed projection $u\cdot Z$ with weight $\chi(Z)W(Z)$. Its Fourier transform $\Phi_W(\xi)=\E[\chi(Z)W(Z)e^{\mathrm i\xi u\cdot Z}]$ factors over the coordinates. At all but at most two indices the factor has modulus
\[
 |\sin z|\,|\E e^{\mathrm i z V_i}|
     \le |\sin z|\,|\sinc((b-2\zeta)z)|,\qquad z=\xi u_i ,
\]
where $\sinc(w)=\sin(w)/w$ by continuous extension. Here we bounded the four small uniform factors by one in modulus. For $|z|\le1$ the sine factor is at most $\sin(1)<1$ in modulus. For $|z|>1$ we have $|(b-2\zeta)z|\ge3/32>1/16$, so we can use $\sup_{|w|\ge1/16}|\sinc(w)|<1$ by continuity, strict inequality and decay at infinity. Thus $|\Phi_W|\le C\theta^{d-2}$ for an absolute $\theta<1$.

Choose $l$ with $|u_l|\ge1/\sqrt d$. Fix all signs and all $V_i$ except $V_l$. Two integrations by parts in $V_l$ give $|\Phi_W(\xi)|\le C d\zeta^{-2}|\xi|^{-2}$ for $\xi\ne0$, since the density times the polynomial weight has compact support and second derivative of $L^1$ norm $O(\zeta^{-2})$. Integrating the minimum of the two bounds, using $\int_\R\min(A,B/\xi^2)\dd\xi=4\sqrt{AB}$, proves an exponentially small $L^1$ bound up to $C(d/\zeta)^C$. Fourier inversion gives the same uniform bound for the continuous signed projection density $p_{u,W}$.

Write $\bar Z=(Z,1)$. Differentiation gives
\[
 \partial_j H(u,t)=\E[\chi(Z)\bar Z_j\one_{\{u\cdot Z+t>0\}}],
 \qquad
 \partial^2_{jk} H(u,t)=p_{u,\bar Z_j\bar Z_k}(-t).
\]
For the first derivative, the projection has no atoms and the difference quotients are bounded by $|\bar Z_j|$. To differentiate once more, fix the signs and all noise coordinates except $V_l$. Write $Z(v)$ for the resulting point when $V_l=v$ and $\chi_\sigma=\prod_i\sigma_i$. The boundary $u\cdot Z(v_*)+t=0$ occurs at
\[
 v_*=-\frac{t+u\cdot\sigma+\sum_{i\ne l}u_i V_i}{u_l}.
\]
Implicit differentiation with respect to the $k$th parameter gives
$\bar Z_k(v_*)+u_l\partial_k v_*=0$. This includes $k=l$, when $\bar Z_l(v_*)=\sigma_l+v_*$, and the bias coordinate, when $\bar Z_{d+1}(v_*)=1$.

The conditional integral for $\partial_jH$ runs over $v>v_*$ if $u_l>0$ and over $v<v_*$ if $u_l<0$. In either case differentiating the endpoint gives
\[
 -\sgn(u_l)\,\partial_k v_*\,\chi_\sigma\bar Z_j(v_*)\,\kappa(v_*)
 =\frac{\chi_\sigma\bar Z_j(v_*)\bar Z_k(v_*)\,\kappa(v_*)}{|u_l|}.
\]
The change of variables $v\mapsto u\cdot Z(v)$ has absolute Jacobian $|u_l|$. Hence the average of the last expression over the signs and remaining noise is $p_{u,\bar Z_j\bar Z_k}(-t)$. Near any $u\ne0$ we can keep $l$ fixed with $|u_l|$ bounded away from zero. Continuity and compact support of $\kappa$ then give a uniform bound on the boundary term, justifying differentiation and continuity under the outer expectation.

Finally, $\partial_j H=\int_{-t}^{\infty}p_{u,\bar Z_j}(r)\dd r$. For unit $u$ the projection lies in $[-2\sqrt d,2\sqrt d]$, so the uniform density bound controls the gradient as well as the Hessian. Euler's identity then bounds $H$ for the stated range of $t$. Passing to norms costs only a polynomial in $d$.
\end{proof}

\subsection{Local mass estimates}

\begin{lemma}\label{le:unsigned}
Let $p,q$ be normalized with $|t_p|\le B$ and $\|q-p\|\le\ell$. Then
\[
                       J(H,q)\le C(d/\zeta)^C m_p^{2/3}
\]
for all sufficiently large $d$.
\end{lemma}

\begin{proof}
Write $q=(u,t)$ and let $g_u$ be the unsigned density of $u\cdot Z$. Fix the signs and all noise coordinates except $V_l$, with $|u_l|\ge1/\sqrt d$. The conditional density is a translate of $\kappa(r/u_l)/|u_l|$. Its second derivative scales by $|u_l|^{-3}\le d^{3/2}$, so averaging gives
$\|g_u\|_\infty+\|g_u''\|_\infty\le B_0=C d^{3/2}\zeta^{-2}$.
For $g=g_u(w)$ and $0\le v\le\min(h/2,\sqrt{g/B_0})$, Taylor's inequality gives
$g_u(w+v)+g_u(w-v)\ge 2g-B_0v^2\ge g$.
After integration,
\[
 g\min(h/2,\sqrt{g/B_0})\le\int_{w-h/2}^{w+h/2}g_u(r)\dd r.
\]
At $w=-t$ the integral is at most $m_p$ because $|(q-p)\cdot\bar Z|\le\ell(B+1)\le h/2$. In the first branch $g\le 2m_p/h$, and in the second $g\le B_0^{1/3}m_p^{2/3}$. Since $m_p\le1$, we have $m_p\le m_p^{2/3}$ in the first branch as well. This controls the Hessian since each weighted projection density is bounded in modulus by $C g_u$.

The gradient involves a whole halfspace, whereas the preceding estimate controls the density at its boundary. We use parity to reduce the halfspace to a short interval. For a gradient entry with multiplier $\bar Z_j$, choose $l\ne j$ with $|u_l|\le2/\sqrt d$, possible since at most $d/4$ indices violate this bound. The same choice works for the bias derivative. Keep $V$ and the other signs fixed and put
\[
 w_\pm=-t-\sum_{i\ne l}u_i\sigma_i\mp u_l .
\]
Flipping $\sigma_l$ reverses the parity and leaves $\bar Z_j$ unchanged. Averaging the gradient integrand over this sign gives
\[
 \E_{\sigma_l}\!\left[\chi(Z)\bar Z_j\one_{\{u\cdot Z+t>0\}}\right]
 =\frac{\bar Z_j}{2}\Big(\prod_{i\ne l}\sigma_i\Big)
 \left(\one_{\{u\cdot V>w_+\}}-\one_{\{u\cdot V>w_-\}}\right).
\]
The difference vanishes outside the interval between $w_+$ and $w_-$, regardless of their order. Its length is at most $4/\sqrt d$. We claim that for the density $k_u$ of $u\cdot V$ this interval has probability at most $C(k_u(w_-)+k_u(w_+))$.

Indeed, $k_u$ is even and nonincreasing on $[0,\infty)$. Each nonzero scaled uniform has these properties, and convolution preserves them by decomposing even decreasing densities into positive mixtures of indicators of centered intervals. Further, $k_u(w)\ge c_1$ on $|w|\le c_2$ for absolute $c_1,c_2>0$. To see this, $T_0=u\cdot V$ has second moment between absolute positive constants since $b-2\zeta\ge1/16$ and $\sum_i u_i^2=1$. Its fourth moment is bounded by a constant by expanding the fourth power and retaining only the even terms. Writing $m=\E T_0^2$, we have
\[
 m/2\le \E[T_0^2\one_{\{T_0^2\ge m/2\}}]
 \le \big(\E T_0^4\,\Prob(T_0^2\ge m/2)\big)^{1/2}.
\]
Hence $\Prob(|T_0|\ge c_2)\ge c_3>0$ for absolute constants. Choose $C_0$ large enough that $m/C_0^2\le c_3/2$. By symmetry and monotonicity,
\[
 c_3/2\le\Prob(c_2\le |T_0|\le C_0)
       =2\int_{c_2}^{C_0}k_u(r)\dd r
       \le 2(C_0-c_2)k_u(c_2).
\]
This gives the claimed lower bound throughout $[-c_2,c_2]$.

For an interval on one side of zero, its probability is at most its length times the larger endpoint density. For an interval crossing zero, both endpoint densities are at least $c_1$ once $4/\sqrt d\le c_2$, while the probability is at most one.

Bound $|\bar Z_j|$ by $9/8$ before averaging over $V$, since the multiplier may depend on the noise. Conditioning on the signs identifies the average of the endpoint densities with the unsigned projection density, since
\[
 \E_{\sigma_{-l}}\big[k_u(w_-)+k_u(w_+)\big]
 =2\E_\sigma k_u(-t-u\cdot\sigma)=2g_u(-t).
\]
The factor of two cancels the $1/2$ from the sign average. Thus $|\partial_jH(q)|\le C g_u(-t)$. Finally $H(q)=q\cdot\nabla H(q)$ controls the value. Combining all bounds proves the lemma.
\end{proof}

\subsection{The parity lower bound}

Since $|t_q|\le B+\ell\le3\sqrt d$, Lemmas~\ref{le:signed} and~\ref{le:unsigned} apply at $q$. We raise the local estimate to the power $3/4$ so that $(m_p^{2/3})^{3/4}=\sqrt{m_p}$. Multiplying by the fourth root of the uniform bound preserves exponential decay and gives \eqref{eq:jet} with $E=C(d/\zeta)^C e^{-c_0d/4}$. Lemma~\ref{le:lines} now yields, with fixed absolute $C_1,C_2,c_4>0$,
\[
 |\E_\omega\chi g|\le C_1(d+s+\zeta^{-1})^{C_2}\exp(C_1d\zeta-c_4d)\|g\|_{L^2(\mu)} .
\]
Here $\ell^{-1}=O(\sqrt d/\zeta)$, so it has been absorbed into the fixed power. Choose $0<\eta<c_4/(4(C_2+1))$, $\zeta=e^{-\eta d}$ and $s\le e^{\eta d}$. For large $d$ the displayed prefactor is at most $e^{-c_4d/2}$ and $K\le1+Ce^{-\eta d/2}$. Decreasing $c$ proves
\begin{equation}\label{eq:corr}
 |\E_\omega\chi g|\le e^{-cd}\|g\|_{L^2(\mu)}\qquad(s\le e^{cd}).
\end{equation}

For $F=(1+\chi)/2$ on the support, $\E_\omega\chi F=1/2$. The case $\risk_\mu(g,F)>1$ is immediate. Otherwise $\|g\|_{L^2(\mu)}\le2$. Since $\chi^2=1$ on the support, Cauchy--Schwarz and $\omega\le K\mu$ give $|\E_\omega\chi(F-g)|^2\le\E_\omega(F-g)^2\le K\risk_\mu(g,F)$. Hence
\[
 \risk_\mu(g,F)\ge K^{-1}\big|\E_\omega\chi(F-g)\big|^2
 \ge K^{-1}\big(1/2-2e^{-c_4d/2}\big)^2
 \ge 1/4-e^{-cd}
\]
for a sufficiently small absolute $c>0$ and all large $d$. Replacing $g(x)$ by $g(ax)$ proves the assertion for all $a>0$ with these sign labels. The constant $1/2$ has risk $1/4$.

\section{Exact parity on two intervals}\label{app:deep}

Both deep networks in Theorem~\ref{th:sep} and the shallow approximation in Appendix~\ref{app:frame} use the following spline representation. If a continuous piecewise affine function on $[l,r]$ has slopes $c_0,c_1,\ldots,c_k$ and interior knots $\tau_1,\ldots,\tau_k$, then
\begin{equation}\label{eq:spline}
       h(z)=h(l)+c_0[z-l]_++\sum_{j=1}^k(c_j-c_{j-1})[z-\tau_j]_+,\qquad l\le z\le r.
\end{equation}
Both sides agree at $l$ and have the same slope on each interval. A function on the line constant to the left of its first knot uses just the initial constant and all slope jumps.

Interpolate $p(j)=(-1)^j$ linearly between consecutive integers and set $\psi(t)=2([t+1/4]_+-[t-1/4]_+)$. Starting with $D=(1)$, iterate $D\mapsto\left(\begin{smallmatrix}D&D\\ D&-D\end{smallmatrix}\right)$ as in \citet{sylvester}. Each step doubles the squared column norms and preserves orthogonality. Take the first $d$ columns $D_0$ at order $n=2^{\lceil\log_2 d\rceil}<2d$. Thus $D_0^\top D_0=nI$. Applying $\psi$ coordinatewise, define
\[
 \Fpar_d(x)=\tfrac12+\frac{(-1)^d}{2n}\sum_{j=1}^n p\big((D_0 \psi(x/16))_j\big).
\]
The first layer uses $2d$ hinges. Since $0\le \psi\le1$, the phases lie in $[-d,d]$, so \eqref{eq:spline} uses at most $2d+1$ units per phase. The second layer therefore has width at most $n(2d+1)=O(d^2)$. All weights are $O(1)$ and all biases are $O(d)$. Since $|p|\le1$ the output lies in $[0,1]$.

A change $\Delta$ in the phase vector changes the sum of the waves by at most $2\|\Delta\|_1\le2\sqrt n\,\|\Delta\|_2$, since $p$ has slopes $\pm2$. The identity $D_0^\top D_0=nI$ gives $\|D_0\|_{\op}=\sqrt n$. Combining these bounds with $\Lip(\psi)=2$ gives
\[
 \Lip(\Fpar_d)\le\frac{2\sqrt n}{2n}\,\|D_0\|_{\op}\,\frac{2}{16}=\frac18 .
\]
On $\supp\mu_{d,16}$, $\psi(x_i/16)=\one_{\{x_i>0\}}$. Since $1$ and $-1$ are congruent modulo two, each row of $D_0$ gives the same phase modulo two, namely the number $k$ of positive signs. Thus $(-1)^d p(k)=(-1)^{d-k}=\chi$ in each summand, giving the labels of Appendix~\ref{app:parity}.

\section{Approximation on uniform cubes}\label{app:cube}

We work first on $[0,1]^d$ with uniform measure. A matrix test bounds correlations with a product of Laplacians. We choose the network so that the same test controls every odd harmonic of its output.

\subsection{The block test}

Let $\phi$ be real, smooth and compactly supported in $(0,1)^2$, invariant under exchanging the coordinates and reflecting either around $1/2$. Normalize $\|\Delta\phi\|_2=1$. Write
\[
 h=\Delta\phi,\quad b=(\partial_1+\mathrm i\partial_2)^2\phi,\qquad
 \mathcal K=\begin{pmatrix}h&b\\\overline b&h\end{pmatrix}.
\]
Expanding gives $b=(\phi_{11}-\phi_{22})+2\mathrm i\phi_{12}$. The real part of $b$ changes sign under exchange and the imaginary part under reflection, so $h\perp b,\overline b$. Integrating twice by parts yields $\int\phi_{11}\phi_{22}=\int\phi_{12}^2$. Thus
\[
 \|b\|_2^2
 =\int(\phi_{11}-\phi_{22})^2+4\int\phi_{12}^2
 =\int(\phi_{11}+\phi_{22})^2=1 .
\]

For complex $f$, put $c=\int fh$. Both diagonal entries equal $c$. In each off-diagonal entry we can replace $f$ by $f-ch$ since $h$ is orthogonal to both tests. Cauchy--Schwarz gives
\[
 \Big\|\int f\mathcal K\Big\|_{\mathrm F}^2
 \le 2|c|^2+2\|f-ch\|_2^2
 =2|c|^2+2(\|f\|_2^2-|c|^2)=2\|f\|_2^2 .
\]
No orthogonality between $b$ and $\overline b$ is needed.

For $n$ two-dimensional blocks $x_1,\ldots,x_n$, set
\[
 \mathcal M_n(f)=\int f(x)\bigotimes_{j=1}^n\mathcal K(x_j)\dd x .
\]
To iterate the bound, fix the last block $y$ and put $A(y)=\mathcal M_{n-1}(f(\cdot,y))$. Each entry $A_{ij}(y)$ gives a $2\times2$ block of $\mathcal M_n(f)$ after integration against $\mathcal K(y)$. Summing the one-block estimates and applying the induction hypothesis to $A(y)$ gives, for $n\ge2$,
\[
 \|\mathcal M_n(f)\|_{\mathrm F}^2
 =\sum_{i,j}\Big\|\int A_{ij}(y)\mathcal K(y)\dd y\Big\|_{\mathrm F}^2
 \le 2\int\|A(y)\|_{\mathrm F}^2\dd y
 \le 2^n\|f\|_2^2 .
\]
The trace equals $2^n\int f h^{\otimes n}$, since each block contributes $\tr\mathcal K=2h$.

For a smooth ridge $f(x)=\sigma(w^\top x+t)$, integrate all $2n$ derivatives by parts. In a block with coefficients $(u,v)$ the matrix factor is
\[
 \begin{pmatrix}u^2+v^2&(u+\mathrm i v)^2\\(u-\mathrm i v)^2&u^2+v^2\end{pmatrix}
 =\begin{pmatrix}u+\mathrm i v\\ u-\mathrm i v\end{pmatrix}
   \begin{pmatrix}u-\mathrm i v&u+\mathrm i v\end{pmatrix}.
\]
The scalar factor common to the tensor product is $\int \sigma^{(2n)}(w^\top x+t)\prod_j\phi(x_j)\dd x$. The matrix has rank at most one. An arbitrary square-integrable ridge is an $L^2$ limit of such ridges, by polynomial approximation under the compactly supported univariate projection distribution. The Frobenius bound gives convergence of the matrices, so all $2\times2$ minors still vanish in the limit.

Counting the affine term as one ridge, $M=\mathcal M_n(g)$ has rank at most $s+1$ for $g\in\cR_s$. In a singular value decomposition $M=\sum_k \sigma_k u_k v_k^*$, each $|v_k^*u_k|\le1$. Applying Cauchy--Schwarz to the nonzero singular values gives
\[
 2^n\left|\int g h^{\otimes n}\right|
 =|\tr M|\le\sum_k\sigma_k
 \le \sqrt{s+1}\,\|M\|_{\mathrm F}
 \le \sqrt{s+1}\,2^{n/2}\|g\|_2 .
\]
Dividing by $2^n$ gives
\begin{equation}\label{eq:cubetest}
 \left|\int g h^{\otimes n}\right|\le\sqrt{s+1}\,2^{-n/2}\|g\|_2\qquad(g\in\cR_s),
\end{equation}
where the gain $2^{-n/2}$ comes from comparing the trace with the Frobenius norm.

Each odd harmonic used below factors over the blocks, with each factor close to $h$. To avoid adding the errors over $n$ blocks, we apply \eqref{eq:cubetest} to subsets of them.
Let $v=\alpha h+w$ be any complex unit vector in block $L^2$, with $\int wh=0$ and $\beta=\|w\|_2$. In the expansion of $v^{\otimes n}$, fix a subset $I$ of $j$ blocks on which we choose $\alpha h$. Write $y=x_{I^c}$ and $g_y(x_I)=g(x_I,y)$. In each ridge the fixed coordinates contribute only an offset to the projection. By Fubini the restricted ridges are square-integrable for almost every $y$. For $j>0$, \eqref{eq:cubetest} on these $j$ blocks gives
\[
\begin{aligned}
 \left|\int g(x)\prod_{i\in I}h(x_i)\prod_{i\notin I}w(x_i)\dd x\right|
 &\le \sqrt{s+1}\,2^{-j/2}
      \int\|g_y\|_2\prod_{i\notin I}|w(x_i)|\dd y\\
 &\le \sqrt{s+1}\,2^{-j/2}\|g\|_2\,\beta^{n-j}.
\end{aligned}
\]
The last step uses Cauchy--Schwarz and the product measure. For $j=0$ the same bound follows directly from Cauchy--Schwarz. Multiplying by $|\alpha|^j$ and summing over the $\binom nj$ subsets of each size gives
\begin{equation}\label{eq:block}
 \left|\int g v^{\otimes n}\right|\le\sqrt{s+1}\,(|\alpha|/\sqrt2+\beta)^n\|g\|_2 .
\end{equation}
Since $|\alpha|\le1$, even a constant error $\beta<1-1/\sqrt2$ per block keeps the base below one.

\subsection{Odd harmonics}

Let $\tau(t)=\sgn(\cos(2\pi t))$. We first find an integer $N$ and an admissible $\phi$ for which
\[
 \|h-\tau(Nx)\tau(Ny)\|_{L^2([0,1]^2)}<1/40 .
\]
Take a real even trigonometric polynomial $a$ of mean zero and absolute value at most one approximating $\tau$ arbitrarily well in $L^2[0,1]$. Fej\'er means suffice since their kernels have mass one and vanishing mass outside each neighborhood of zero, giving convergence at continuity points and hence in $L^2$ by dominated convergence. Since $a$ has mean zero, $a(x)a(y)$ has no constant Fourier mode. We solve $\Delta\Psi=a(x)a(y)$ on the unit torus by dividing each nonconstant Fourier coefficient by $-4\pi^2(j^2+k^2)$. This gives a real symmetric trigonometric polynomial even in each variable. Choose $0\le\theta\le1$ smooth and compactly supported in $(0,1)$, symmetric about $1/2$, equal to one except near the endpoints. Set
\[
 \phi_0=N^{-2}\theta(x)\theta(y)\Psi(Nx,Ny).
\]
When both derivatives fall on $\Psi(Nx,Ny)$, the factor $N^2$ cancels the prefactor in $\phi_0$. All other terms contain at most one power of $N$. Hence
\[
 \Delta\phi_0=\theta(x)\theta(y)a(Nx)a(Ny)+R_N,\qquad
 \|R_N\|_\infty=O_{\theta,\Psi}(1/N).
\]
Write $w_N=\tau(Nx)\tau(Ny)$. Integer dilation preserves the symmetries and the one-dimensional $L^2$ errors. Changing one factor at a time and using $|a|,|\tau|\le1$ gives
\[
 \|\Delta\phi_0-w_N\|_2
 \le \|R_N\|_\infty+\|1-\theta(x)\theta(y)\|_2+2\|a-\tau\|_2 .
\]
Choose $a$, then $\theta$, then a positive integer $N$ so that each of the three norms on the right is below $1/400$. The error is then below $4/400$. As $\|w_N\|_2=1$, we have $\|\Delta\phi_0\|_2>0$. Set $\phi=\phi_0/\|\Delta\phi_0\|_2$. By the reverse triangle inequality,
\[
 \|\Delta\phi-w_N\|_2
 \le \big|1-\|\Delta\phi_0\|_2\big|+\|\Delta\phi_0-w_N\|_2
 \le 2\|\Delta\phi_0-w_N\|_2 < 1/40 .
\]

Define $B$ on $[0,1]$ to be zero where $\tau(Nx)=1$ and one where $\tau(Nx)=-1$, except on disjoint intervals of equal length centered at the jumps, on which we interpolate linearly. Choose their total length $\lambda>0$ so small that $2\sqrt{2\lambda}\le1/40$. Extend by constants at the endpoints. This fixed spline has a constant number of knots and Lipschitz constant $K$ independent of $d$. For a uniform coordinate, each plateau value has mass $(1-\lambda)/2$ and the remaining mass is uniform on $[0,1]$. For every odd integer $a$, simultaneously,
\[
 v_a(x,y)=\exp(\mathrm i\pi a(B(x)+B(y))),\qquad \|v_a-h\|_2\le1/20 .
\]
Off both transition sets the exponential equals the product of the signs. On their union, of measure at most $2\lambda$, the pointwise error is at most two. Thus $\|v_a-h\|_2\le 2\sqrt{2\lambda}+1/40\le1/20$ independently of the frequency. In \eqref{eq:block}, the projection $\alpha h$ is the closest multiple of $h$ to $v_a$. In particular, $|\alpha|\le1$ and $\beta=\|v_a-\alpha h\|_2\le\|v_a-h\|_2$. Thus the base is at most $\theta_0=1/\sqrt2+1/20<1$ uniformly in $a$.

\subsection{Network, variance and error}

Let $n=\lfloor d/2\rfloor$ and $S=\sum_{i=1}^{2n}B(u_i)$ on $[0,1]^d$. Define a period-two continuous spline $p_\gamma$ equal to $(-1)^j$ within distance $(1-\gamma)/2$ of each integer $j$, with linear interpolation across the gaps. Since $p_\gamma(t+1)=-p_\gamma(t)$, all even Fourier coefficients vanish. The odd coefficients have absolute sum $C_\gamma'<\infty$ by integration by parts on the affine pieces, giving decay $O_\gamma((1+|a|)^{-2})$ from the finite total variation of the slopes per period. The absolutely convergent series equals the function by uniqueness of Fourier coefficients. For every odd frequency, the exponential of the sum factors into $n$ copies of $v_a$. Summing \eqref{eq:block} yields
\begin{equation}\label{eq:cubecorr}
 |\E[g\,p_\gamma(S)]|\le C_\gamma'\sqrt{s+1}\,\theta_0^n\|g\|_2.
\end{equation}
For odd $d$, first condition on the unused coordinate and then apply Cauchy--Schwarz. Taking $g=1$ bounds the mean exponentially.

To bound the second moment, condition on which coordinates lie in transition intervals. If none do, then $S$ is an integer and $p_\gamma(S)^2=1$. Otherwise one summand is conditionally uniform on $[0,1]$ and independent of the rest, so $S\bmod 1$ is uniform. The square of the wave has period one and equals one on a fraction $1-\gamma$ of each period. Its conditional mean is therefore at least $1-\gamma$ in both cases, giving $\E p_\gamma(S)^2\ge1-\gamma$.

For $x\in\R^d$ put $u_i=1/2+x_i/(2C_\gamma\sqrt d)$ and
\[
 \Fcube_d(x)=\tfrac12(1+p_\gamma(S)).
\]
The constant extension of $B$ ensures $0\le S\le2n$ on all of $\R^d$. The first layer uses a fixed number of hinges per coordinate for $B$. The second implements $p_\gamma$ on $[0,2n]$ by \eqref{eq:spline}. Both widths and all parameters are $O_\gamma(d)$ and the output lies in $[0,1]$. As $\Lip(p_\gamma)=2/\gamma$ and $\Lip_x(S)\le K\sqrt{2n}/(2C_\gamma\sqrt d)$, taking $C_\gamma\ge K/(2\gamma)$ gives $\Lip(\Fcube_d)\le1$. The uniform cube of radius $C_\gamma d$ maps to the unit cube, and affine changes preserve the ridge class. Write $r=\|g-1/2\|_2$ on the cube. Applying \eqref{eq:cubecorr} to $g-1/2$ and completing the square gives
\[
 \begin{aligned}
 \E(g-\Fcube_d)^2
 &\ge \tfrac14\E p_\gamma(S)^2 + r^2-C_\gamma'\sqrt{s+1}\,\theta_0^n r\\
 &\ge \tfrac14\E p_\gamma(S)^2-\tfrac14(C_\gamma')^2(s+1)\theta_0^{2n}.
 \end{aligned}
\]
The first term exceeds the variance by $(\E p_\gamma(S))^2/4=O_\gamma(\theta_0^{2n})$. Since $(1-\gamma)/4$ exceeds $1/4-\gamma$ by $3\gamma/4$, this correction leaves the variance at least $1/4-\gamma$ for all sufficiently large $d$ at fixed $\gamma$. Since $2n\ge d-1$, any $0<c<-\tfrac12\log\theta_0$ makes the subtracted term at most $e^{-cd}$ for $s\le e^{cd}$ and all sufficiently large $d$ at fixed $\gamma$.

\subsection{Cosine approximation}\label{app:cosine}

For $R>0$ the upper bound also follows from \citet[Fact~3 and Theorem~6]{hsu}. On their cube $[-1,1]^d$, subtract the mean and use $\max\{LR/\sqrt d,2\eps\}$ as the Lipschitz bound to meet their accuracy condition. Restore the mean with the free affine term.

For a direct proof, map the same cube of radius $R$ to $[0,1]^d$, giving a Lipschitz bound $A=2LR/\sqrt d$. In the orthonormal product cosine basis (constant one and $\sqrt2\cos(\pi jx)$, $j\ge1$), the coefficients satisfy
\[
 \sum_{\alpha\in\mathbb Z_{\ge0}^d}\pi^2\|\alpha\|^2|c_\alpha|^2
   =\int_{[0,1]^d}\|\nabla f\|^2\le A^2 .
\]
For an absolutely continuous slice $F$ along coordinate $i$ and $j\ge1$, integration by parts gives
\[
 \int_0^1 F'(x)\sqrt2\sin(\pi jx)\dd x
 =-\pi j\int_0^1 F(x)\sqrt2\cos(\pi jx)\dd x.
\]
The sine vanishes at both endpoints. Using cosines on the remaining axes, the corresponding coefficient of $\partial_i f$ is $-\pi\alpha_i c_\alpha$ for $\alpha_i>0$. Apply Parseval in this mixed basis and sum over $i$ to get the equality. The Euclidean gradient bound holds almost everywhere by Lipschitz continuity.

Keep $\|\alpha\|^2\le M_0=\lfloor4A^2/(\pi^2\eps^2)\rfloor$, leaving squared error at most $\eps^2/4$. If $M_0=0$ the constant suffices. Otherwise $\sum_i\alpha_i\le M_0$, giving at most $\binom{d+M_0}{M_0}$ indices. If $k$ entries of $\alpha$ are nonzero, expanding $\sqrt2\cos t=(e^{it}+e^{-it})/\sqrt2$ in these entries and taking real parts gives $2^k$ cosine terms, each with coefficient $2^{-k/2}c_\alpha$. Since $k\le M_0$ and $|c_\alpha|\le1$, the full expansion has at most $H=2^{M_0}\binom{d+M_0}{M_0}$ terms, counting repetitions, with coefficients of magnitude at most one. Each phase has magnitude at most $\pi\sum_i\alpha_i\le\pi M_0$. On $[-\pi M_0,\pi M_0]$ use $\lceil4\pi M_0H/\eps\rceil$ equal intervals per cosine. The mesh is at most $\eps/(2H)$, so the total error added is at most $\eps/2$ at width $O(H(1+M_0H/\eps))$.

If $R=o(d)$ then $M_0=o(d)$ and, whenever $M_0>0$, $\log H\le M_0\log(2e(d+M_0)/M_0)=o(d)$. For $R=O(\sqrt d)$ we have $M_0=O(1)$ at fixed $L,\eps$ and the width is polynomial. In particular $R=18\sqrt d$ gives $A=36L$ for the very same network $\Fpar_d$ that is hard on the two intervals. At $R=0$ use a constant.

\section{Controlled approximation under product laws}\label{app:frame}

Let $0<\eps\le1/8$, $D=(LR/\eps)^2$ and $T=1+d\log(1+D/d)$. We bound both the width in Theorem~\ref{th:curve} and the coefficient norm needed in Appendix~\ref{app:stats}. The bounds are uniform over all marginals, including those with atoms.

\begin{proposition}[Controlled approximation]\label{pr:approx}
Let $LR>0$, let $X$ have a product law supported in $B_2^d(R)$, and let $f:\R^d\to[-1,1]$ be globally $L$-Lipschitz. There exists a depth-two ReLU network $g(u)=\sum_j c_j[v_j\cdot u+t_j]_+$ of width at most $e^{CT}$ satisfying
\begin{align}
 \|f(X)-f(0)-g(X/R)\|_2&\le\eps/4,\label{eq:app}\\
 \sum_j |c_j|(\|v_j\|+|t_j|)&\le\eps e^{CT}.\label{eq:path}
\end{align}
\end{proposition}

\subsection{Normalization and conditional variance}

The numbers $r_i=\operatorname{ess\,sup}|X_i|$ satisfy $\sum_i r_i^2\le R^2$. Indeed, for every $\delta>0$ the events $|X_i|>r_i-\delta$ hold simultaneously with positive probability by independence. On this event $\sum_i(r_i-\delta)_+^2\le\|X\|^2\le R^2$ almost surely. Let $\delta$ decrease to zero. The proof also works with any supplied upper bounds satisfying the same sum constraint. A coordinate with $r_i=0$ may be set to zero everywhere and omitted. We keep the original $d$ for counting purposes.

Set $\eps_0=\eps/4$, $D_0=(LR/\eps_0)^2$, $T_0=1+d\log(1+D_0/d)$, $a_i=Lr_i/\eps_0$, and
\[
 Z=LX/\eps_0,\qquad f_0(z)=\big(f(\eps_0 z/L)-f(0)\big)/\eps_0 .
\]
Then $T_0\le16T$ by $(1+x)^{16}\ge1+16x$, $\sum_i a_i^2\le D_0$, $f_0(0)=0$ and $\Lip(f_0)\le1$. We seek error at most one in these variables. If no coordinates remain, use the zero function. For $t=1/4$ take the Moreau envelope \citep[Definition~1.22]{rw}
\[
                    h(z)=\min_y\left(f_0(y)+\frac{\|z-y\|^2}{2t}\right).
\]
The minimum exists by continuity and quadratic growth at infinity. Writing $y=z+w$ shows that $h$ is $1$-Lipschitz. Minimizing the lower bound $f_0(z)-\|w\|+\|w\|^2/(2t)$ and taking $w=0$ for the upper bound give $f_0-t/2\le h\le f_0$. For any minimizer $y$ at $z$, comparison with $z$ yields $\|z-y\|\le2t$. Keep this $y$ fixed as the displacement $w$ varies. Using $y$ as a candidate at $z+w$ leaves only the difference of the quadratic penalties,
$\big(\|z+w-y\|^2-\|z-y\|^2\big)/(2t)$. Expanding and writing $v=(z-y)/t$ gives
\begin{equation}\label{eq:quad}
           h(z+w)-h(z)\le v\cdot w+\|w\|^2/(2t),\qquad \|v\|\le2.
\end{equation}

Let $Z^{(i)}$ replace coordinate $i$ by an independent copy. Conditioning on $Z_{-i}$ and using symmetry of the difference gives
\[
 V_i=\E\Var(h(Z)\mid Z_{-i})=\tfrac12\E(h(Z^{(i)})-h(Z))^2
                =\E\big([h(Z^{(i)})-h(Z)]_+^2\big) .
\]
Write $\Delta_i=h(Z^{(i)})-h(Z)$. Given $Z=z$, each replacement moves at most $2a_i$ along axis $i$. Using the same $v$ in \eqref{eq:quad} for all replacements gives $[\Delta_i]_+\le2a_i|v_i|+2a_i^2/t$. Squaring with $(x+y)^2\le2x^2+2y^2$ and summing before taking expectations yields
\[
 \sum_i\frac{[\Delta_i]_+^2}{a_i^2}
 \le 8\sum_i v_i^2+\frac{8}{t^2}\sum_i a_i^2
 \le 32+\frac{8D_0}{t^2}.
\]
Averaging the left side gives the required bound
\begin{equation}\label{eq:aggregate}
              \sum_i V_i/a_i^2\le32+8D_0/t^2.
\end{equation}
The pointwise bound on the conditional sum holds for every minimizer, so no measurable selection is required. Lipschitz continuity also implies $V_i\le4a_i^2$.

\subsection{Stable marginal expansions}

We need a one-dimensional expansion that controls both the approximation error and the coefficients used to realize each term. A marginal may be supported on just a few points, so even a short list of trigonometric functions can be linearly dependent in its $L^2$ space.

Fix one coordinate and let $\lambda$ be the law of $Z_i/a_i$ on $[-1,1]$. We work on the real Hilbert space $\mathcal H=L^2_0(\lambda)$ of mean-zero functions. Let $\Psi_j:\R^{2j}\to\mathcal H$ synthesize the first $j$ sine and cosine pairs $\sin(\pi k x/2),\cos(\pi k x/2)$, $1\le k\le j$, each centered under $\lambda$. Define
\[
      A_j=j^4\Psi_j\Psi_j^*,\quad B_j=I-(I+A_j)^{-1}\quad (j\ge1),\qquad A_0=B_0=0.
\]
Here $^*$ denotes the Hilbert adjoint. The added columns and the increasing prefactor give $A_{j-1}\preceq A_j$. Inversion reverses order on positive invertible operators, as is seen by conjugating by the inverse square root of the smaller one. Hence
$0\preceq B_{j-1}\preceq B_j\preceq I$.
Also $B_j=A_j(I+A_j)^{-1}\preceq A_j$, since on an eigenspace of $A_j$ with eigenvalue $x\ge0$ it acts by $x/(1+x)$.

The identity $B_j=A_j(I+A_j)^{-1}$ gives $\operatorname{ran} B_j\subseteq\operatorname{ran}\Psi_j$. The column spaces are nested, so $\operatorname{ran}(B_j-B_{j-1})$ also lies in this space. By spectral decomposition we can write
\[
                 B_j-B_{j-1}=\sum_{l=1}^{n_j}\xi_{jl}\xi_{jl}^*,\qquad n_j\le2j,
\]
where $\xi\xi^*$ maps $u$ to $\langle u,\xi\rangle\xi$. The vectors incorporate the square roots of the eigenvalues. Each summand is positive semidefinite, so $\xi\xi^*\preceq B_j-B_{j-1}\preceq j^4\Psi_j\Psi_j^*$.

This inequality controls the cost of representing $\xi$ even in directions where $\Psi_j$ is nearly singular. Let $s_k>0$ be the nonzero singular values of $\Psi_j$ with left and right singular vectors $u_k,\tilde u_k$. Write $\xi=\sum_k x_k u_k$. The coefficient vector $b=\sum_k(x_k/s_k)\tilde u_k$ satisfies $\Psi_j b=\xi$. To bound $S=\|b\|^2=\sum_k x_k^2/s_k^2$, test the operator inequality on $w=\sum_k x_k s_k^{-2}u_k$. Since $\Psi_j\Psi_j^*u_k=s_k^2u_k$, we obtain
\[
 S^2=|\langle w,\xi\rangle|^2
 \le j^4\langle w,\Psi_j\Psi_j^* w\rangle=j^4 S .
\]
Thus $S\le j^4$, including when $S=0$. Each sine or cosine has two complex Fourier coefficients of modulus $1/2$. Subtracting its $\lambda$-mean adds a constant of modulus at most one. The sum of absolute Fourier coefficients of $\xi$ is therefore at most $2\|b\|_1\le 2\sqrt{2j}\,\|b\|\le Cj^{5/2}$. This bound holds without a lower bound on any $s_k$.

\begin{lemma}\label{le:residual}
If $r$ is mean zero and $a$-Lipschitz on $[-1,1]$, then for all $j\ge0$,
\[
                  \langle r,(I-B_j)r\rangle\le C a^2/(j+1)^2 .
\]
\end{lemma}
\begin{proof}
For $j=0$ use $|r|\le2a$. For $j\ge1$, solving the normal equations gives
\[
 \langle r,(I-B_j)r\rangle
     =\min_b\big\{\|r-\Psi_j b\|_{L^2(\lambda)}^2+j^{-4}\|b\|^2\big\}.
\]
To see the identity, put $w=(I+A_j)^{-1}r$ and $b_*=j^4\Psi_j^*w$. Then $r-\Psi_j b_*=w$ and $\Psi_j^*w=j^{-4}b_*$, the normal equation. At this minimizer the objective equals $\|w\|^2+\langle\Psi_j b_*,w\rangle=\langle r,w\rangle$.

It remains to exhibit one vector $b$ for which both terms in the objective are small. Reflect $r$ at the endpoints to a period-four function. It remains $a$-Lipschitz for circular distance and bounded by $2a$. For $n=\lfloor j/2\rfloor+1$ use the Jackson kernel \citep{jackson}, the normalized square of the Fej\'er kernel
\[
   K_n(v)=\frac1n\left(\frac{\sin(n\pi v/4)}{\sin(\pi v/4)}\right)^2,\qquad
   J_n(v)=K_n(v)^2\bigg/\int_{-2}^2 K_n(w)^2\frac{\dd w}{4}.
\]
The finite geometric series expression $K_n(v)=n^{-1}|\sum_{k=0}^{n-1}e^{\mathrm i\pi kv/2}|^2$ shows that $J_n$ has degree $2n-2\le j$. It also gives $K_n(v)\le n$, including at zero. For $0<|v|\le2$, the denominator in the sine ratio has modulus at least $|v|/2$. Thus
\[
 K_n(v)\le\min\{n,4/(nv^2)\}\le Cn(1+n|v|)^{-2}.
\]
For $|v|\le1/n$, the ratio has modulus at least $2n/\pi$ by the elementary sine bounds, with its value at zero understood by continuity. Hence $\int_{-2}^2 K_n^2\dd v/4\asymp n$. In particular $J_n(v)\le Cn(1+n|v|)^{-4}$ and the substitution $u=n|v|$ gives $\int_{-2}^2 |v|J_n(v)\dd v/4\le C/n$.

Convolve the reflected function with $J_n$ using normalized uniform measure. The resulting polynomial $P$ has $\|P-r\|_\infty\le Ca/n$ by the first moment bound and $\|P\|_\infty\le2a$. For its nonconstant real sine and cosine coefficients $b$, Parseval gives $\|b\|^2/2\le\int_{-2}^2|P|^2\dd v/4\le4a^2$. We now return to the actual marginal. Since $r$ has $\lambda$-mean zero, $\Psi_jb=P-\int P\dd\lambda$ has uniform error at most $2\|P-r\|_\infty$ on $[-1,1]$. Substitution in the minimum gives
\[
 \langle r,(I-B_j)r\rangle
 \le C a^2/n^2 + 8a^2j^{-4}
 \le C'a^2/(j+1)^2 ,
\]
where $n\ge(j+1)/2$.
\end{proof}

Lipschitz functions are dense in $L^2(\lambda)$ on this compact interval by density of continuous functions and piecewise linear approximation. Subtracting means gives density in $\mathcal H$. The lemma and $0\preceq I-B_j\preceq I$ imply $B_j\to I$ strongly, since $\|(I-B_j)r\|^2\le\langle r,(I-B_j)r\rangle$. Adjoin the constant one as level zero. The sum of the rank-one operators over all levels now equals the identity on $L^2(\lambda)$ in the strong sense.

\subsection{Tensor products and truncation}

Let $\xi_\alpha$ range over tensor products of the marginal frame elements evaluated at $Z_i/a_i$. Independence lets us apply the one-dimensional sum of squares identity successively, using Fubini and monotone convergence. Thus the map $U:h\mapsto(c_\alpha)_\alpha$, where $c_\alpha=\langle h,\xi_\alpha\rangle$, is an isometry. Its adjoint satisfies $U^*z=\sum_\alpha z_\alpha\xi_\alpha$ for $z\in\ell^2$, with convergence in $L^2$. Since $U^*U=I$, retaining only a finite set $I_0$ leaves the error $U^*((c_\alpha\one_{\{\alpha\notin I_0\}})_\alpha)$. The contraction $\|U^*\|\le1$ gives
\begin{equation}\label{eq:drop}
 \left\|h-\sum_{\alpha\in I_0}c_\alpha\xi_\alpha\right\|_2^2
                 \le\sum_{\alpha\notin I_0}|c_\alpha|^2 .
\end{equation}
Let $j_i(\alpha)$ be the level of the $i$th factor. Parseval in the other variables gives
\begin{equation}\label{eq:tails}
 \sum_{\alpha:j_i(\alpha)>0}|c_\alpha|^2=V_i,\qquad
 \sum_{\alpha:j_i(\alpha)>j}|c_\alpha|^2\le C a_i^2/(j+1)^2\quad(j\ge0).
\end{equation}
Indeed, fix the other coordinates and let $r$ be the resulting slice of $h$ with its marginal mean subtracted. On the mean-zero space,
\[
 \sum_{m>j}(B_m-B_{m-1})=I-B_j
\]
in the strong operator topology. Thus the squared coefficient mass above level $j$ on this slice is $\langle r,(I-B_j)r\rangle$. Parseval on the remaining coordinates averages this quantity over the slices. For $j=0$ it averages their variances, giving $V_i$. For general $j$ use Lemma~\ref{le:residual}, since each slice is $a_i$-Lipschitz in $Z_i/a_i$.

\subsection{Counting at two resolutions}\label{app:counting}

We retain the terms whose total cost is at most a chosen threshold. To control the width, we count these terms. To control the error in \eqref{eq:drop}, we bound the sum of the costs weighted by the squared coefficients. Write $w(\alpha)=\sum_i w_i(j_i(\alpha))$, always taking $w_i(0)=0$. For any budget $B_*$ the number of admissible terms is bounded by
\begin{equation}\label{eq:count}
  \#\{\alpha:w(\alpha)\le B_*\}\le e^{4B_*}
             \prod_i\left(1+\sum_{j\ge1}(2j+1)e^{-4w_i(j)}\right).
\end{equation}
Indeed, each retained term contributes at least one to the sum of $\exp(4B_*-4w(\alpha))$. A positive level $j$ has at most $2j$ frame elements and permits $2j+1$ frequencies $-j,\ldots,j$. Thus the right side bounds the number of retained tensors. The same bound applies separately to the number of distinct frequency vectors they can use.

\paragraph{Case $D_0\le d$.}
For positive $j$ let $w_i(j)=\log(1+a_i^{-2})+\log(1+j)$. By \eqref{eq:tails}, the first term contributes $\sum_i V_i\log(1+a_i^{-2})\le\sum_i V_i/a_i^2$ to the weighted sum. For the second, telescoping gives
\[
 \sum_\alpha |c_\alpha|^2\log(1+j_i(\alpha))
 =\sum_{k\ge0}\log\left(\frac{k+2}{k+1}\right)
       \sum_{\alpha:j_i(\alpha)>k}|c_\alpha|^2
 \le C a_i^2\sum_{k\ge0}(k+1)^{-3}.
\]
Together with \eqref{eq:aggregate} this gives $\sum_\alpha |c_\alpha|^2 w(\alpha)\le C(1+D_0)$. Here $T_0\asymp1+D_0$ by the elementary bounds $x/2\le\log(1+x)\le x$ for $0\le x\le1$. For $B_*=C_1(1+D_0)$, the discarded mass $\sum_{w(\alpha)>B_*}|c_\alpha|^2$ is at most $C(1+D_0)/B_*\le1/16$ for large $C_1$. The factors in \eqref{eq:count} are bounded by $1+C(1+a_i^{-2})^{-4}$. Since $(1+a_i^{-2})^{-4}\le (1+a_i^{-2})^{-1}=a_i^2/(1+a_i^2)\le a_i^2$, their product is at most $e^{CD_0}$. In particular the count is at most $e^{CT_0}$. For each retained term, $\sum_i\log(1+j_i)\le B_*$.

\paragraph{Case $D_0>d$.}
For large $a_i$, the preceding bound on the frequency contribution grows like $a_i^2$. We keep this contribution bounded by assigning zero frequency cost to the first $K_i=\max(1,\lceil a_i\rceil)$ levels. For $j>0$ set
\[
                   w_i(j)=\log(1+a_i^{-2})+\log\max(1,j/K_i).
\]
As before, the first term contributes at most $\sum_i V_i/a_i^2\le4d$. For the second term, sum $\log((k+1)/k)\le1/k$ from $K_i$ up to $j_i-1$ whenever $j_i>K_i$. By \eqref{eq:tails} and $K_i\ge a_i$, the contribution per coordinate is bounded by a constant, since
\[
 \sum_\alpha |c_\alpha|^2\log\max(1,j_i(\alpha)/K_i)
 \le \sum_{k\ge K_i}\frac{1}{k}\sum_{\alpha:j_i(\alpha)>k}|c_\alpha|^2
 \le C a_i^2/K_i^2.
\]
Taking $B_*=C_2 d$ for large $C_2$ again discards mass at most $1/16$. Each factor in \eqref{eq:count} is at most $C(K_i^2+K_i^4\sum_{j>K_i}j^{-3})\le C'K_i^2$. Since $(1+K_i)^2\le C(1+a_i^2)$, Jensen's inequality gives
\[
          \sum_i\log(1+K_i)\le Cd+\tfrac d2\log(1+D_0/d)\le C'T_0 .
\]
Omitted coordinates may be padded by zeros in the concavity estimate. The last inequality uses $D_0>d$, which gives $d\le T_0/\log 2$. Thus both the product and the factor $e^{4B_*}$ in \eqref{eq:count} are bounded by $e^{CT_0}$. Finally,
\[
 1+j_i\le(1+K_i)\max(1,j_i/K_i)
 \quad\Longrightarrow\quad
 \sum_i\log(1+j_i)\le\sum_i\log(1+K_i)+B_*\le CT_0
\]
for every retained tensor.

\subsection{Spline interpolation and norm control}\label{app:dictionary}

For either case the retained expansion has error at most $1/4$ by \eqref{eq:drop}. Since $f_0(0)=0$ and the envelope changes $f_0$ by at most $t/2$, we have $|h(Z)|\le\|Z\|+t/2\le\sqrt{D_0}+1$. Thus $|c_\alpha|\le\|h\|_2\le e^{CT_0}$ by Parseval and $(1+D_0/d)^d\ge1+D_0$. For a retained tensor, the absolute Fourier coefficient sum is at most
\[
            \prod_{i:j_i>0}Cj_i^{5/2}
                   \le\exp\left(C'\sum_i\log(1+j_i)\right)\le e^{CT_0}.
\]
Likewise $\sum_i j_i\le\prod_i(1+j_i)\le e^{CT_0}$. Every active coordinate has $\log(1+a_i^{-2})\le B_*$, hence $a_i^{-1}\le e^{CT_0}$. This explains why both cases include the cost $\log(1+a_i^{-2})$.

To realize the expansion on the unit ball, write $u=X/R$. Each frequency vector $k$ gives a sine or cosine of $\pi(v_k\cdot u)/2$, where
\[
 v_k\cdot u=\sum_{i:k_i\ne0} k_i\frac{R}{r_i}u_i,\qquad
 |k_i|\le j_i,\qquad \frac R{r_i}=\frac{\sqrt{D_0}}{a_i}.
\]
Only active axes enter this sum, so $\|v_k\|\le\sqrt{D_0}\sum_{i:k_i\ne0}|k_i|/a_i\le e^{CT_0}$. On the range box $|u_i|\le r_i/R$, we also have $|v_k\cdot u|\le\sum_i|k_i|\le e^{CT_0}$. Sum the absolute coefficient bounds over the retained tensors and combine any repeated frequencies. Taking real parts replaces a complex coefficient $z$ by two real coefficients with absolute sum $|\Re z|+|\Im z|\le\sqrt2|z|$. Both the number of modes and the absolute coefficient sum remain at most $e^{CT_0}$ after increasing $C$. The list of possible frequencies from \eqref{eq:count} depends only on the ranges and problem parameters.

Choose $H\ge2$, $H\le e^{C'T_0}$, bounding the number of modes, the absolute coefficient sum, and these norms and ranges. Divide $[-H,H]$ into $\lceil32H^2\rceil$ equal intervals of length at most $1/(16H)$. The sine and cosine functions of $\pi z/2$ are $2$-Lipschitz, so linear interpolation costs at most $1/(8H)$ per mode in sup norm. The overall additional error is at most $1/8$. By \eqref{eq:spline} each mode uses $O(H^2)$ ReLU units, with input weights of norm at most $H$, biases bounded by $H$, and slopes and slope changes bounded by four. Constants use $[1]_+$. With at most $H$ modes this gives at most $CH^3$ units. Before output rescaling, each mode costs $O(H^2)\cdot O(H)$ in \eqref{eq:path}, because each hinge has a bounded coefficient and its input norm plus absolute bias is at most $2H$. Weighting by the mode coefficients, whose absolute sum is at most $H$, gives the bound $CH^4$. Given the ranges, one can list these hinges without knowing the marginal laws. Only the choice of output coefficients depends on the expansion of the target.

The normalized error is at most $1/8+1/4+1/8<1$, accounting for the quadratic envelope, truncation and interpolation. Multiplication of the output by $\eps_0=\eps/4$ gives \eqref{eq:app} and \eqref{eq:path}, proving Proposition~\ref{pr:approx}. Adding $f(0)$ and absorbing $1/R$ into the input weights proves the width upper bound in Theorem~\ref{th:curve}. If $LR=0$ a constant attains zero error.

\section{Matching lower bound for approximation}\label{app:packing}

We label a grid of disjoint boxes. For any $L$-Lipschitz assignment $f_0:A\to[-1,1]$ on their union, we use the extension of \citet{mcshane}, clipping
\[
                     x\longmapsto\inf_{z\in A}\{f_0(z)+L\|x-z\|\}
\]
to $[-1,1]$. The infimum preserves the common Lipschitz bound. On $A$ every term is at least $f_0(x)$, with equality for $z=x$.

\subsection{A continuous product grid}\label{app:grid}

Write $D=(LR/\eps)^2$ and $T=1+d\log(1+D/d)$. For $D\ge8192$ let
\[
         q=\min(d,\lfloor D/4096\rfloor),\qquad
         p=\left\lfloor\frac{\sqrt{D/q}}{12}\right\rfloor,\qquad J=p^q.
\]
Since $q\le D/4096$, we have $\sqrt{D/q}\ge64$ and $p\ge5$. In each of the first $q$ coordinates put $p$ equispaced sites including both endpoints of $[-R/(2\sqrt q),R/(2\sqrt q)]$, and use the single site zero elsewhere. Every grid center $z_j$ has norm at most $R/2$. Distinct centers are at distance at least $R/(\sqrt q(p-1))\ge12\eps/L$. Draw a uniform grid center and add independent noise uniform on $[-b,b]^d$ for $b=\min(R/4,\eps/L)/\sqrt d$. The uniform law on the grid factors over the axes, and adding independent noise on every axis gives an absolutely continuous product law, even if $q<d$. Each box has probability $1/J$ and lies within distance $\sqrt d\,b$ of its center. Thus its points have norm at most $R/2+R/4$, and the distance between two boxes is at least $12\eps/L-2\sqrt d\,b\ge10\eps/L$. For any signs $\theta_j$ use $4\eps\theta_j$ throughout box $j$ and the extension above. Across boxes the labels differ by at most $8\eps$, less than $L$ times their separation. Since $4\eps\le1/2$, each extension belongs to $\cF_L$.

We have $\log J\asymp T$. If $q<d$, then $q=\lfloor D/4096\rfloor\ge D/8192$, so $5\le p\le7$ and $\log J=q\log p\asymp D$. Also $D/d<4096$. On this last bounded interval $\log(1+x)$ is comparable with $x$. If $q=d$, then $D/d\ge4096$ and $\log p\asymp\log(1+D/d)$ since $\sqrt{D/d}/24\le p\le\sqrt{D/d}/12$. All comparison constants are absolute.

\subsection{Sign patterns}

Suppose every labeling admits squared error at most $\eps^2$ with width $s$. Fix a labeling and its network. The risk equals the expected loss averaged over all centers translated by a common offset uniform in $[-b,b]^d$. Thus some offset gives at most $J/16$ sign errors, since each costs at least $16\eps^2$ (count zero as positive). The offset may depend on the labeling. For an offset $v$, the network $x\mapsto g(x+v)$ absorbs $v$ into the hidden biases and the affine intercept. Evaluating it at the original centers sets the last $d-q$ coordinates to zero. We can therefore count signs on one fixed grid in $\R^q$ for every labeling.

For clarity, $J$ affine hyperplanes in an $h$-dimensional real parameter space cut it into at most $\sum_{k=0}^h\binom Jk\le(2J)^h$ open regions for $h\ge1$. Adding the last hyperplane creates at most the number of regions on that hyperplane, giving the binomial recurrence with initial value one. For $h\le J$ the sum is at most $\sum_{k=0}^h J^k\le (h+1)J^h$, and for $h>J$ use $2^J$.

The region count concerns strict signs. To handle our convention at zero, note that a hidden unit has a free bias. Increasing it by a positive amount smaller than every nonzero absolute preactivation on the finite grid makes all ties positive and preserves the strict signs. If all preactivations vanish, any positive shift works. This perturbation is used only to count masks.

Each hidden unit thus has at most $(2J)^{q+1}$ possible active sets on the grid. For fixed active sets the vector of network outputs lies in the linear span of the $q+1$ affine coordinate columns and copies of these columns multiplied by each unit's activation mask. Its dimension is at most $(s+1)(q+1)$. This space contains the constant column, so the same shift handles ties in the output. Multiplying the number of mask choices by the bound for each fixed choice gives at most
\[
 \big((2J)^{q+1}\big)^s(2J)^{(s+1)(q+1)}
      =(2J)^{(2s+1)(q+1)}
\]
output sign strings.

Writing $\mathfrak h(x)=-x\log x-(1-x)\log(1-x)$, a Hamming ball of radius $J/16$ contains at most $\exp(J\mathfrak h(1/16))$ strings. Indeed, for $p_0=1/16$ the weights $p_0^k(1-p_0)^{J-k}$ decrease with $k$. For $k\le Jp_0$ they are at least $p_0^{Jp_0}(1-p_0)^{J(1-p_0)}=e^{-J\mathfrak h(p_0)}$, so
\[
 1=\sum_{k=0}^J\binom Jk p_0^k(1-p_0)^{J-k}
 \ge e^{-J\mathfrak h(p_0)}\sum_{k\le Jp_0}\binom Jk .
\] Covering all $2^J$ labelings therefore requires
\begin{equation}\label{eq:signcount}
       (2s+1)(q+1)\log(2J)\ge J\big(\log2-\mathfrak h(1/16)\big).
\end{equation}
Since $q\le\log_2 J$, we get $2s+1\ge cJ/\log^2(2J)$ and hence $\log(2+s)\ge c'\log J$ for large $J$. For bounded $J$ in the grid regime, $T\asymp\log J$ is bounded. For $D<8192$, $T\le1+D$. In both cases $\log(2+\W)\ge\log2$ suffices, and for $R>0$ we may use a small uniform cube.

\section{Minimax regression}\label{app:stats}

Use the regression model and notation of Theorem~\ref{th:curve}. If $LR>0$ and $UX$ has independent coordinates, apply Proposition~\ref{pr:approx} to $UX$ and $f\circ U^\top$. In the observed coordinates each input weight $v$ becomes $U^\top v$ with unchanged norm. The learner can thus use the same norm bound without knowing $U$.

\subsection{Unknown axes and a paired loss}

Assume $LR>0$. For a unit-ball input $u=X/R$ write
\[
 \mathcal H_B=\left\{\sum_{j=1}^k c_j[v_j\cdot u+t_j]_+:
      k<\infty,\ \sum_j|c_j|\le B,\ \|v_j\|+|t_j|\le1\right\},\qquad B=\eps e^{C_0T}.
\]
Every member has absolute value bounded by $B$. By positive homogeneity, \eqref{eq:app}--\eqref{eq:path} supply $g_*\in\mathcal H_B$ with $\|f(X)-f(0)-g_*(u)\|_2\le\eps/4$ for a fixed absolute $C_0$.

Split $2n$ i.i.d.\ observations into $n$ disjoint pairs. For $g\in\mathcal H_B$ write $\ell_g=\frac12(Y-Y'-g(u)+g(u'))^2$ and $\widetilde\ell_g=\ell_g-\ell_0$. Write $\mathbb P_n$ and $\mathbb P$ for empirical and population means on pairs. The loss removes any constant shift of $g$. Put $W=Y-g(u)$ and let $W'$ be its independent copy. Then $\mathbb P\ell_g=\tfrac12\E(W-W')^2=\Var W$. Given $X$, the conditional mean of $W$ is $f(X)-g(u)$ and its conditional variance is $\Var(Y\mid X)$. The law of total variance gives
\begin{equation}\label{eq:pair}
          \mathbb P\ell_g=\E\Var(Y\mid X)+\Var(f(X)-g(u)).
\end{equation}
Choose $\widehat g$ with empirical loss within $\eps^2/16$ of the infimum. For measurability one may enumerate finite networks with rational parameters satisfying the displayed constraints and take the first within the tolerance of their countable infimum. This subclass is dense for uniform convergence on the unit ball, by first shrinking the coefficients and normalized parameters slightly and then approximating them by rationals. Thus the infima agree. The same reduction makes suprema below measurable.

We include the deviation calculation to track the scale of $B$. Given a sample and independent fair signs $\sigma_i$, the following contraction inequality holds for a nonempty bounded set $\mathcal A\subset\R^n$ and functions $\phi_i$ with Lipschitz constants at most $K$ on the coordinate ranges,
\[
       \E_\sigma\sup_{a\in\mathcal A}\sum_i\sigma_i\phi_i(a_i)
                  \le K\E_\sigma\sup_{a\in\mathcal A}\sum_i\sigma_i a_i .
\]
Indeed, conditional on all signs but one, the left-hand step is
$\frac12\sup_{a,b}\{c_a+c_b+\phi_i(a_i)-\phi_i(b_i)\}$, where $c_a$ collects the other coordinates. Replacing the difference by $K|a_i-b_i|$ and interchanging $a,b$ as needed yields the step for the linear function of slope $K$. Iterate over coordinates.

For the absolute supremum, let $U_+$ and $U_-$ be the suprema of the signed sum and its negative. If $0\in\mathcal A$ and $\phi_i(0)=0$, both are nonnegative. Their expectations agree by symmetry, so $\E_\sigma\max(U_+,U_-)\le\E_\sigma(U_++U_-)=2\E_\sigma U_+$. This accounts for the factor of two in the absolute version of contraction.

For fixed unit-ball inputs, duality and Cauchy--Schwarz give
\[
 \E_\sigma\sup_{\|v\|+|t|\le1}\left|\sum_i\sigma_i(v\cdot u_i+t)\right|
          \le \E_\sigma\left\|\sum_i\sigma_i u_i\right\|+\E_\sigma\left|\sum_i\sigma_i\right|
          \le2\sqrt n .
\]
The absolute contraction bound for ReLU changes $2\sqrt n$ to $4\sqrt n$. For each realization of the signs, taking a linear combination with $\sum_j|c_j|\le B$ costs at most a factor $B$. Thus the two samples in each pair give
\[
 \E_\sigma\sup_{g\in\mathcal H_B}
 \left|\frac1n\sum_{i=1}^n\sigma_i\big(g(u_i)-g(u'_i)\big)\right|
 \le \frac{4B\sqrt n+4B\sqrt n}{n}
 =\frac{8B}{\sqrt n}
\]
by the triangle inequality \citep{ney}.

To pass to the loss, fix $a=Y_i-Y'_i$. The map $z\mapsto((a-z)^2-a^2)/2$ vanishes at zero and has derivative $z-a$, bounded in modulus by $2B+2$ on $[-2B,2B]$. A second application of absolute contraction therefore gives
\[
 \E_\sigma\sup_{g\in\mathcal H_B}
 \left|\frac1n\sum_i\sigma_i\widetilde\ell_g^{(i)}\right|
 \le 2(2+2B)\frac{8B}{\sqrt n}=\frac{32B(1+B)}{\sqrt n},
\]
where $\widetilde\ell_g^{(i)}$ is the loss difference on pair $i$. Symmetrization gives
\[
 \E\sup_g|(\mathbb P_n-\mathbb P)\widetilde\ell_g|
             \le C B(1+B)/\sqrt n .
\]
For the symmetrization, replace the population mean by the conditional expectation of a second empirical mean. Move the supremum outside that expectation, randomly swap the two samples in each position, and bound the resulting signed difference by the sum of the two absolute suprema. This gives a factor of two.

Write $\Delta_n=\sup_g|(\mathbb P_n-\mathbb P)\widetilde\ell_g|$. The common baseline cancels when we compare the fitted function with $g_*$. Hence
\[
 \mathbb P\ell_{\widehat g}-\mathbb P\ell_{g_*}
 \le \mathbb P_n\ell_{\widehat g}-\mathbb P_n\ell_{g_*}+2\Delta_n
 \le \eps^2/16+2\Delta_n .
\]
By \eqref{eq:app}, $\Var(f(X)-g_*(u))\le\E(f(X)-f(0)-g_*(u))^2\le\eps^2/16$. Taking expectations and using \eqref{eq:pair} gives
\[
 \E_{\rm train}\Var_X(f(X)-\widehat g(u))
     \le\eps^2/16+\eps^2/16+ C B(1+B)/\sqrt n .
\]
Choose $n=\lceil C_1\eps^{-2} e^{C_1T}\rceil$. One power of $\eps$ comes from $B=\eps e^{C_0T}$ and the other from $n^{-1/2}$. Since $\eps\le1$,
\[
 \frac{B(1+B)}{\sqrt n}
 \le\frac{2\eps e^{2C_0T}}{\sqrt n}
 \le\frac{2\eps^2}{\sqrt{C_1}}e^{(2C_0-C_1/2)T}.
\]
Taking $C_1$ sufficiently large makes the expected residual variance at most $\eps^2/2$.

Estimate the intercept by the average $\widehat b$ of $Y-\widehat g(u)$ on $n$ fresh observations. Conditional on $\widehat g$, this is unbiased for $\E_X(f(X)-\widehat g(u))$ with variance at most $(1+B)^2/n$. Given $\widehat g$, the new intercept is independent of the test residual and has the same mean. Thus for $\widehat f(x)=\widehat g(x/R)+\widehat b$,
\[
 \E\!\left[(\widehat f(X)-f(X))^2\mid\widehat g\right]
 =\Var_X(f(X)-\widehat g(u))+\Var(\widehat b\mid\widehat g).
\]
Since $1+B\le2e^{C_0T}$, increasing $C_1$ if needed makes the second term at most $\eps^2/2$. The expected risk is at most $\eps^2$ using $3n$ observations. When $LR=0$, the sample mean of $Y$ alone has risk at most $1/n$.

\subsection{Minimax lower bound}\label{app:testing}

Use the product boxes from Appendix~\ref{app:grid}. Assign independent uniform signs $\theta_1,\ldots,\theta_J$ and draw a binary response in $\{-1,1\}$ with conditional mean $a\theta_j$ in box $j$, $a=4\eps\le1/2$. Conditional on all signs but $\theta_j$, the two one-sample distributions differ only in that box. The distribution of $X$ is the same under both hypotheses. In box $j$ the response probabilities $(1+a)/2$ and $(1-a)/2$ are interchanged, so the conditional Kullback--Leibler divergence is
\[
 \frac{1+a}{2}\log\frac{1+a}{1-a}
 +\frac{1-a}{2}\log\frac{1-a}{1+a}
 =a\log\frac{1+a}{1-a}.
\]
Multiplying by the box probability $1/J$ and using $\log(1+2a/(1-a))\le2a/(1-a)\le4a$ gives the one-sample divergence bound
\[
                \frac{a}{J}\log\frac{1+a}{1-a}\le \frac{4a^2}{J}.
\]
For $n$ observations it is multiplied by $n$. Pinsker's inequality \citep[Lemma~2.5]{tsybakov} bounds total variation by $\sqrt{2na^2/J}\le1/2$ when $n\le J/(128\eps^2)$. If a test chooses $+$ on an event $A$, its error under equal priors is
\[
 \tfrac12\big(P_+(A^c)+P_-(A)\big)
 =\tfrac12\big(1-P_+(A)+P_-(A)\big)
 \ge\tfrac12\big(1-\operatorname{TV}(P_+,P_-)\big)\ge\tfrac14,
\]
where $P_\pm$ are the two training laws with the other signs fixed. The test can use those signs.

Conditional on test box $j$, the fresh input and the learner's independent random seed have the same joint law under either sign. Once both are fixed, the sign of the prediction defines a test on the training data. A mistake costs at least $a^2$ in squared error. Averaging over these auxiliary variables, the boxes and the sign prior gives risk at least $a^2/4=4\eps^2$. Consequently one fixed labeling violates the desired guarantee, with the learner's randomness included in its risk.

For $D<8192$ use $J=1$ and the constant targets $\pm a$ on any admissible law, for example a small uniform cube if $R>0$. Thus $\eps^2\N\ge J/128$. Since $T$ is bounded in this case and $\log J\asymp T$ in the grid regime, $\log(2+\eps^2\N)\ge cT$ throughout.

\paragraph{Support versus second moments.}
An almost sure radius bound is important. Suppose instead that each coordinate independently equals one with probability $1/d$ and zero otherwise. Then $\E\|X\|^2=1$. Each coordinate unit vector has probability $p_d=d^{-1}(1-1/d)^{d-1}$. Give these vectors independent, equiprobable labels $\pm1/2$ and all other Boolean inputs label zero. Distinct inputs are at least one apart, so these labels extend to a $1$-Lipschitz function. A unit vector absent from $n$ noiseless training observations still has conditional label variance $1/4$. The average test risk is at least $dp_d(1-p_d)^n/4$, bounded away from zero for $n\le d$ and large $d$. Thus a second moment bound alone loses dimension independence.

\clearpage
\section{Exponential Separation at Subpolynomial Radius}\label{app:dependent}

We specify the unscaled distribution and parity queries in Section~\ref{app:centers}. We construct a multiplicity code and a two-hidden-layer ReLU network in Sections~\ref{app:directions}--\ref{app:realization} and verify the hypotheses of Lemma~\ref{le:lines} in Section~\ref{app:dep-projections}. In Section~\ref{app:dep-finish} we combine the bounds, dilate the inputs and prove that taking the product of the marginals preserves the joint distribution of coordinate magnitudes.

\subsection{Messages, centers and labels}\label{app:centers}

Reserve a fixed number $r_0\ge2$ of coordinates for independent signs. We choose $r_0$ in Section~\ref{app:dep-projections}. Let $\mathsf{Enc}:\{0,1\}^k\to\{0,1\}^n$ be injective, with $2n+r_0\le d$. For each $i\le k$, we require a random subset $S_i$ of $\{1,\ldots,n\}$ whose distribution is independent of the message, such that
\begin{equation}\label{eq:recovery}
 a_i=\sum_{j\in S_i}\mathsf{Enc}(a)_j\pmod 2
 \quad\text{for every }a,\qquad
 \max_{i,j}\Prob(j\in S_i)\le Q/n .
\end{equation}
We require the identity to hold for every set in the support of $S_i$. We will have $k=\Theta(d)$ and $1\le Q\le n$.

For independent uniform messages $a,b\in\{0,1\}^k$ and an independent uniform $\sigma\in\{-1,1\}^{r_0}$, put
\[
 v(a)=\frac{2\mathsf{Enc}(a)-\one}{\sqrt n},\qquad
 Z_0=(v(a),v(b),\sigma,0),\qquad
 \chi=(-1)^{\sum_{i=1}^k a_i b_i}\prod_{j=1}^{r_0}\sigma_j .
\]
Here $\one$ denotes the all-ones vector, and the last block fills the remaining coordinates with zeros. Let $\mu$ be the distribution obtained by adding independent centered uniform noise to $Z_0$, independent of the messages and signs. The half-width $\beta_j$ is $1/4$ in the $r_0$ auxiliary coordinates and $\delta/\sqrt{Qd}$ elsewhere, for a sufficiently small absolute $0<\delta<1/4$. The boxes are disjoint since distinct centers differ by $2/\sqrt n$ or $2$ in some coordinate. Each has positive volume, so $\mu$ is absolutely continuous. The two encoded blocks have combined norm $\sqrt2$ before adding noise, and the nonauxiliary noise has norm at most $\delta/\sqrt Q$. Thus the boxes lie in the ball of radius $B=4+2r_0$. We assign each box the sign $\chi$ of its center, balanced by the independent signs.

The shallow lower bound needs only separate encodings and $k=\Theta(d)$. For the deep network, \eqref{eq:recovery} will give a global Lipschitz bound of $O(\sqrt Q)$ before dilation.

\subsection{Encoding and directional interpolation}\label{app:directions}

\begin{lemma}\label{le:directions}
For any fixed $r_0$ and all sufficiently large $d$, there is an encoding as above with
\[
 k=\Theta(d),\qquad Q\le\exp\!\left(C\sqrt{\log d\,\log\log d}\right).
\]
\end{lemma}

\begin{proof}
We use the multiplicity codes and interpolation along lines of \citet{ksy}, with a growing number of variables as in \citet{kmrs}. We need exact linear recovery on codewords and a bound on the probability of querying each binary position. We derive both properties below, including the choice of block length for each $d$.

\paragraph{Stored coefficients.}
Take $m=\lfloor\sqrt{\log d/\log\log d}\rfloor$ variables and multiplicity $r=m^2$. Over the field $\mathbb F_q$ with $q=2^\ell$ elements, store at each $z\in\mathbb F_q^m$ all coefficients of order less than $r$ in the formal expansion
\[
 f(z+w)=\sum_\alpha f^{(\alpha)}(z)w^\alpha,\qquad
 |\alpha|=\alpha_1+\cdots+\alpha_m .
\]
These coefficients are the Hasse derivatives, defined without dividing by factorials. There are $D=\binom{m+r-1}{m}$ stored field elements per point. A fixed basis over $\mathbb F_2$ represents each by $\ell$ bits. One copy thus has length $n_\ell=\ell D q^m$. Choose the largest positive $\ell$ with $2n_\ell+r_0\le d$ and put $n_*=n_\ell$. Since $\log D=O(m\log m)=o(\log d)$, such a choice exists and $\ell=\Theta((\log d)/m)$. Indeed, $\ell=\lfloor(\log_2 d)/(2m)\rfloor$ already fits, while $2^{m\ell}\le d$. In particular $q>4r$ for large $d$.

Allow all polynomials of total degree at most $u=(q-1)r-1$. We check that the $M=\binom{m+u}{m}$ coefficients are determined by the stored data. For nonzero $f$, write $\mathrm{mult}_z f$ for the lowest order of a nonzero coefficient at $z$. The multiplicity version of the Schwartz--Zippel bound \citep[Lemma~2.7]{dkss} on $\mathbb F_q^m$ gives
\[
 \sum_{z\in\mathbb F_q^m}\mathrm{mult}_z f\le(\deg f)q^{m-1}.
\]
To see this directly, count roots with multiplicity when $m=1$. For the induction, let the leading term in the last variable be $a_*(X')X_m^j$. Fix $z'$ and take a nonzero coefficient of order $l=\mathrm{mult}_{z'} a_*$ in the expansion of $a_*$ there. The corresponding coefficient of $f(z'+w',X_m)$ as a polynomial in $w'$ is a univariate polynomial $h(X_m)$ of degree $j$. Hence $\mathrm{mult}_{(z',t)} f\le l+\mathrm{mult}_t h$. Summing first over $t$ gives at most $ql+j$, and applying induction to $a_*$ proves the bound. All stored coefficients cannot vanish for a nonzero $f$, since $u<rq$.

The storage map is injective on the $M$-dimensional polynomial space. Choose $M$ linearly independent rows. Their values can be prescribed freely and determine $f$ linearly. Their $\ell M$ bits form the message, with rate
\[
 \frac{M}{Dq^m}=\prod_{j=0}^{m-1}\frac{(q-1)r+j}{q(r+j)}
 \ge (1-1/q)^m\exp\!\left(-\frac{m(m-1)}{2r}\right)\ge c_1>0.
\]
Here we used $\log(1+j/r)\le j/r$ and $r=m^2$.

\paragraph{Recovering a stored bit.}
Fix its point $z$ and a direction $v\ne0$. The polynomial $f(z+Tv)$ in $T$ has degree at most $u$. At each $t\in\mathbb F_q\setminus\{0\}$ we can compute its first $r$ expansion coefficients from the data at $z+tv$. Indeed, the coefficient of $(T-t)^j$ is $\sum_{|\alpha|=j} f^{(\alpha)}(z+tv)v^\alpha$. These data determine the univariate polynomial linearly. The difference between two solutions would be divisible by $\prod_{t\ne0}(T-t)^r$, of degree $u+1$. In particular, we recover
\[
                  \sum_{|\alpha|=j} f^{(\alpha)}(z)v^\alpha,\qquad 0\le j<r .
\]

Each expression is a polynomial of degree less than $r$ in $v$. Evaluation on all nonzero directions is injective on this space. A polynomial vanishing there also vanishes at zero by restricting to any line through zero, since $q-1\ge r$. It then vanishes identically by the univariate root bound applied in each variable. Thus we can choose $D$ nonzero directions on which evaluation is invertible. Applying one uniformly random invertible $\mathbb F_q$-linear map to the whole list preserves invertibility by change of variables and makes each direction marginally uniform by transitivity on the nonzero vectors. Interpolation in $v$ now recovers every stored coefficient at $z$.

For a fixed list, the recovery map is linear over $\mathbb F_q$, hence over $\mathbb F_2$. Each desired bit is therefore a parity of a subset of the bits read. We never read the point $z$. For any other point $z'$, exactly $q-1$ of the $q^m-1$ nonzero directions yield a line through $z$ and $z'$. A union bound over $D$ directions gives probability at most $D(q-1)/(q^m-1)$ of reading any given bit at $z'$.

\paragraph{Filling the ambient dimension.}
Concatenate $J_*=\lfloor(d-r_0)/(2n_*)\rfloor$ copies on disjoint message blocks. Then
\[
 n=J_* n_*>(d-r_0)/4,\qquad k=J_*\ell M=\Theta(d).
\]
Maximality of $\ell$ gives $J_*<n_{\ell+1}/n_\ell=(1+1/\ell)2^m\le2^{m+1}$. Each query stays in one copy, so multiplying the probability bound by $n$ gives \eqref{eq:recovery} with
\[
 Q=\min\{n,\,2J_*\ell D^2q\},\qquad
 \log Q=O\!\left(m\log m+\frac{\log d}{m}\right)
       =O\!\left(\sqrt{\log d\,\log\log d}\right).
\]
\end{proof}

For large $d$, $Q/n<1$. If two codewords differed only at one position, every query set omitting it would see identical bits. Recovering a bit on which the messages differ would thus require querying that position with probability one. Thresholding the first $n$ coordinates at zero recovers the codeword. If these coordinates were independent, the codeword support would be a Cartesian product with at least one varying position. It would then contain two words differing only there, a contradiction.

\subsection{Continuous recovery of the message bits}\label{app:continuous}

Write the input as $z=(x,y,w,z')$, with $x,y\in\R^n$ and $w\in\R^{r_0}$. We denote the inner product estimate $u$ and uncertainty $v$ of Section~\ref{sec:dependent} by $A_0,B_0$. In Section~\ref{app:realization} we obtain $A,B_*$ by approximating $A_0,B_0$ in the first layer and adding the auxiliary sign count and the boundary penalty, respectively.

For a subset $S$ and an index $i\le k$ put
\[
 h_j(x)=\cos\!\left(\frac{\pi}{2}(1+\sqrt n\,x_j)\right),\qquad
 f_S(x)=\prod_{j\in S}h_j(x),\qquad P_i(x)=\E f_{S_i}(x).
\]
By \eqref{eq:recovery}, $P_i(v(a))=(-1)^{a_i}$. To bound the gradient, observe that
\[
 \|\nabla f_S(x)\|^2
 =\frac{\pi^2 n}{4}\sum_{j\in S}(1-h_j(x)^2)
                      \prod_{l\in S\setminus\{j\}}h_l(x)^2
 \le\frac{\pi^2 n}{4}.
\]
The sum is the probability of exactly one failure in independent trials with success probabilities $h_l(x)^2$. Since $\partial_j f_{S_i}=0$ unless $j\in S_i$, Cauchy--Schwarz yields
\begin{equation}\label{eq:bitgrad}
 \|\nabla P_i\|^2
 \le \sum_j\Prob(j\in S_i)\,\E|\partial_j f_{S_i}|^2
 \le \frac Qn\,\E\|\nabla f_{S_i}\|^2\le \frac{\pi^2 Q}{4}.
\end{equation}
The factor $Q/n$ comes from the largest inclusion probability. We did not assume that the different queries were independent.

\paragraph{Controlling the sum over the message.}
Simply summing $k$ readouts could lose a factor $k$ in the gradient bound. Put $t=\lceil\log d\rceil$ and define
\[
 U(p)=\frac{\int_p^1(1-v^2)^t\dd v}{\int_{-1}^1(1-v^2)^t\dd v},\qquad
 T_i(x)=1-P_i(x)^2 .
\]
The polynomial $U$ maps $1$ to zero and $-1$ to one. Its derivative on $[-1,1]$ satisfies $|U'(p)|\le C\sqrt t(1-p^2)^t$, since the denominator is at least $c/\sqrt t$ by integration over $|v|\le1/(2\sqrt t)$. Use the same power to measure uncertainty in the two blocks,
\[
 A_0=\sum_{i=1}^k U(P_i(x))U(P_i(y)),\qquad
 B_0=\sum_{i=1}^k\big[(2T_i(x))^t+(2T_i(y))^t\big].
\]
At the centers $A_0=\sum_i a_i b_i$ and $B_0=0$. Everywhere $0\le A_0\le k$ and $B_0\ge0$. Using $|U|\le1$ on $[-1,1]$, the derivative bound for $U$ and $\Lip(T_i)\le\pi\sqrt Q$ from \eqref{eq:bitgrad}, we obtain
\begin{equation}\label{eq:twograd}
 \|\nabla A_0\|\le C\sqrt{tQ}\,2^{-t}B_0,\qquad
 \|\nabla B_0\|\le C t\sqrt Q\, B_0^{1-1/t}.
\end{equation}
For the first bound, summing the factors $(1-P_i^2)^t$ over both blocks gives exactly $2^{-t}B_0$. For the second, H\"older's inequality bounds the sum of the $(t-1)$st powers of the $2T_i$ by $(2k)^{1/t}B_0^{1-1/t}$, and $(2k)^{1/t}\le e$ (since $2k\le 2n\le d$). Thus $A_0$ has gradient $O(\sqrt Q)$ wherever $B_0\le2$. We next arrange for the network to be constant when $B_0$ is large.

\subsection{Realization with two hidden layers}\label{app:realization}

\paragraph{First hidden layer.}
For a finite trigonometric sum $\sum_\xi c_\xi e^{\mathrm i\xi\cdot z}$, we use that the coefficient sum $\sum_\xi|c_\xi|$ is submultiplicative under products, and the maximum frequency norm is subadditive. Every $f_S$ has coefficient sum at most one and maximum frequency norm at most $\pi n/2$. Hence $P_i$ has the same bounds and $T_i$ has coefficient sum at most two. Expanding $(1-v^2)^t$ and integrating each power from $P_i$ to one bounds the coefficient sum of $U(P_i)$ by $C\sqrt t\sum_{j=0}^t\binom tj=C\sqrt t\,2^t$. Both $A_0$ and $B_0$ therefore have coefficient sums at most $Ckt4^t\le d^4$ and maximum frequency norms at most $Cnt\le d^2$ for large $d$.

We approximate these two sums on $[-d^{12},d^{12}]^d$ to error $\epsilon_0=d^{-8}$ in value and, almost everywhere, in gradient norm. For either sum with coefficient sum $V>0$, draw $\xi$ with probability $|c_\xi|/V$. The real-valued sum is the expectation of $V\cos(\xi\cdot z+\arg c_\xi)$. Each draw has value, gradient norm and Hessian norm bounded by $d^4,d^6,d^8$, respectively. A Euclidean $d^{-20}$-net of the cube has log cardinality $O(d\log d)$. Hoeffding's inequality at tolerance $\epsilon_0/(10\sqrt d)$ for the value and each partial derivative, followed by a union bound, gives a simultaneous approximation with polynomially many draws. Indeed the failure probability for any single quantity at a net point is at most $2\exp(-cN\epsilon_0^2/d^{13})$ for $N$ draws. For example, $N=d^{32}$ suffices. The derivative bounds extend the estimates from the net to the cube with total errors below $\epsilon_0/2$.

Each sampled phase lies in $[-d^{16},d^{16}]$ on the cube for large $d$. Interpolate the cosine there on a uniform mesh of step $d^{-16}$ and extend by constants at the two ends. The value error is at most the squared mesh and the slope error is at most the mesh away from the knots. Multiplication by $V$ and, for gradients, by the frequency norm keeps both errors below $\epsilon_0/2$. Constant phases cause no gradient error. By the spline representation \eqref{eq:spline}, the resulting $\widehat A_0,\widehat B_0$ are affine readouts of one hidden layer of polynomial width. Their absolute values are at most $d^4$ and their Lipschitz constants at most $d^6$ on all of $\R^d$, since the extended interpolants have amplitude and slopes at most one.

For the auxiliary signs let $\psi$ be the ramp of Appendix~\ref{app:deep}. Using $[|u|-2]_+=[u-2]_++[-u-2]_+$, add $O(d)$ hinges to the same layer and put
\[
 A=\widehat A_0+\sum_{j=1}^{r_0}(1-\psi(w_j)),\qquad
 B_*=\widehat B_0+\frac{d^{-4}}{\sqrt d}\sum_{j=1}^d[|z_j|-2]_+ .
\]
The added sum in $A$ counts negative signs on their boxes. The penalty in $B_*$ vanishes on the boxes, has Lipschitz constant at most $d^{-4}$, and exceeds $d^7$ outside the interpolation cube. There $B_*\ge d^7-d^4$ and $|A|\le d^4+r_0$. Inside the cube $|A|\le k+r_0+1$. Wherever $|B_*|<1$ we are inside the cube and $B_0\le |B_*|+\epsilon_0<2$. By \eqref{eq:twograd}, almost everywhere in this region,
\begin{equation}\label{eq:near}
 \|\nabla A\|\le C\sqrt Q,\qquad
 \|\nabla B_*\|\le Ct\sqrt Q (|B_*|+\epsilon_0)^{1-1/t}+d^{-4}+\epsilon_0 .
\end{equation}

\paragraph{Second hidden layer.}
We need to compute parity and turn off the output variation away from the region in \eqref{eq:near}. Let $\phi$ be the continuous piecewise linear function equal to $(-1)^j$ on $[j-1/4,j+1/4]$ for integers $|j|\le k+r_0$. Interpolate linearly in each gap, join each outermost plateau linearly to zero over length one, and set $\phi=0$ beyond. Then $|\phi|\le1$, $\Lip(\phi)\le4$ and $\phi$ has $O(d)$ knots. For every $\tau\in[d^2,d^3]$,
\[
                 |B_*|\ge1\quad\Longrightarrow\quad \phi(A+\tau B_*)=0.
\]
Indeed, inside the cube $|A+\tau B_*|\ge d^2-k-r_0-1>k+r_0+2$. Outside it the penalty gives the same conclusion.

A single choice of $\tau$ could amplify the derivative of $B_*$ by as much as $d^3$. We therefore average with density $1/(\tau\log d)$ on $[d^2,d^3]$. Let $\phi'$ denote the right slope. For $v\ne0$ the coefficient of $\nabla B_*$ in the averaged derivative at $(A,B_*)=(u,v)$ is
\[
 \frac{1}{\log d}\int_{d^2}^{d^3} \phi'(u+\tau v)\dd\tau
 =\frac{\phi(u+d^3v)-\phi(u+d^2v)}{v\log d}.
\]
Its magnitude is bounded by $C\min(d^3,1/|v|)/\log d$, including at $v=0$ where the integral on the left has constant integrand and we use the first branch. The coefficient of $\nabla A$ is at most four in modulus. For $|v|<1$,
\[
 \min(d^3,1/|v|)(|v|+\epsilon_0)^{1-1/t}
 \le 2d^{3/t}\le 2e^3 ,
\]
by splitting at $|v|=d^{-3}$. Thus the factor $1/\log d$ offsets the $t$ in \eqref{eq:near}, and the averaged gradient is $O(\sqrt Q)$.

To realize a finite average, split $[d^2,d^3]$ into $N_0=d^{16}$ equal intervals with midpoints $\tau_l$ and probability masses $w_l$ under this density. Define
\begin{equation}\label{eq:finiteavg}
                 F_0(z)=\tfrac12+\tfrac12\sum_{l=1}^{N_0} w_l\phi(A+\tau_lB_*).
\end{equation}
Each interval has mass at most $d/N_0$. For any $u,v$, $\tau\mapsto\phi'(u+\tau v)$ has $O(d)$ jumps. On intervals meeting a jump the two derivative coefficients have integrands bounded by $4$ and $4d^3$, respectively. On each remaining interval the first integrand is constant and the second varies by at most $4d^3/N_0$. The errors in both coefficients are therefore $O(d^5/N_0)$ uniformly. Multiplying by the global gradient bounds $O(d^6)$ costs $o(1)$.

Inside each full-dimensional affine region of the first layer, a phase that is identically a knot has zero input gradient, so the right-slope convention is valid there as well. All other knot preimages in that region have measure zero. The continuous piecewise affine function $F_0$ thus has global Lipschitz constant at most $C\sqrt Q$ by integrating along generic segments and using continuity. Its range is contained in $[0,1]$ by convexity. Every phase is an affine readout of the first layer. Applying \eqref{eq:spline} to each $\phi$ uses $O(N_0d)$ second-layer units, and \eqref{eq:finiteavg} requires only an affine output.

\paragraph{Exact values near the support.}
Choose the absolute constant $\delta$ in Section~\ref{app:centers} small enough that $4\pi\delta\le e^{-10}$. Suppose $(x,y)$ lies within $2\delta/\sqrt Q$ of $(v(a),v(b))$, every $|w_j-\sigma_j|\le1/3$ and the padding coordinates have modulus at most one. The penalty vanishes. Along the segment from the encoded center, each $2T_i$ is at most $4\pi\delta$ by \eqref{eq:bitgrad}. Consequently $B_0\le 2k e^{-10t}\le d^{-9}$. Integrating the first bound in \eqref{eq:twograd} along this segment shows that $A_0$ differs from the integer inner product by $o(1)$. Since $d^3|B_*|\le d^3(d^{-9}+\epsilon_0)=o(1)$ and the auxiliary ramps are exact, every phase in \eqref{eq:finiteavg} lies within $1/4$ of the same integer,
\[
                    \sum_i a_i b_i+\#\{j:\sigma_j=-1\}.
\]
Thus $F_0$ equals the label $(1+\chi)/2$ of the center throughout this region. In particular the label is exact on each box and within distance $\delta/\sqrt Q$ of every point of that box, taking $\delta\le1/12$. This follows from the bound $\delta/\sqrt Q$ on the nonauxiliary noise and $1/4+\delta\le1/3$. The plateaus ensure that no interpolation error enters the MSE lower bound.

\subsection{Signed projections for the encoded inputs}\label{app:dep-projections}

We verify the hypotheses of Lemma~\ref{le:lines} for $\mu$ from Section~\ref{app:centers}. We use its notation $p,q,H,J,m_p$ and $K$ for the translation bound. The message length is $k$.

\paragraph{Smoothing inside the boxes.}
Set $\zeta=e^{-\eta d}$, where $\eta>0$ is a small absolute constant to be chosen. Since $Q\le n\le d$, $\min_j \beta_j\ge\delta/d$ and $\zeta\le\min_j \beta_j/4$ for large $d$. As in Appendix~\ref{app:parity}, replace the noise in coordinate $j$ by the sum $V_j$ of a centered uniform of half-width $\beta_j-2\zeta$ and four centered uniforms of half-width $\zeta/4$, all independent across terms and coordinates and independent of $Z_0$. Write
\[
 Z=Z_0+V,\qquad \omega=\mathcal L(Z),\qquad \dd\rho=\chi\dd\omega,\qquad
 h=\zeta/200,\qquad \ell=h/(100(B+2)).
\]
Both $\rho$ and $\omega$ are supported in $B_2^d(B)$. The measure $\rho$ integrates every affine function to zero since each coordinate depends on at most one of the $r_0\ge2$ auxiliary signs. Every translate of $\omega$ by a vector of length at most $100h$ stays inside the original boxes. Conditional on each center, the density ratio is bounded by
\[
                 K=\prod_j\frac{\beta_j}{\beta_j-2\zeta}
                   \le\exp(Cd^2\zeta),
\]
since $\beta_j\ge\delta/d$ bounds each log density ratio by $Cd\zeta$ instead of $C\zeta$ for the fixed half-width in Appendix~\ref{app:parity}. Averaging over centers gives domination by $K\mu$.

\paragraph{Uniform bound.}
For normalized $q=(u,t)$ with $|t|\le B+1$ and $W(Z)$ equal to $1$, $Z_j$ or $Z_jZ_l$, consider $\Phi_W(\xi)=\E_\omega[\chi W(Z)e^{\mathrm i\xi u\cdot Z}]$. Given $V,\sigma$, each coordinate depends on at most one of $a,b$. Since $W(Z)$ is a product of at most two coordinates, $W(Z)e^{\mathrm i\xi u\cdot Z}=f(a)h_*(b)$ with both factors bounded by an absolute constant. The rows of $M_{ab}=(-1)^{\sum_i a_i b_i}$ are orthogonal by summation over $b$. Hence
\[
        |\Phi_W(\xi)|\le 2^{-2k}\sup_{V,\sigma}\|f\|_2\|M\|_{\op}\|h_*\|_2
                 \le C2^{-k/2},
\]
where the norms of the two vectors use counting measure. This replaces the product of one-coordinate Fourier bounds in Lemma~\ref{le:signed}.

Write $P_*=(d/\zeta)^{O(1)}$ for polynomial factors whose degrees are absolute and may increase below. The density $\kappa_j$ of $V_j$ is $C^2$ and its derivatives of orders $a=0,1,2$ have supremum norm at most $C \beta_j^{-1}\zeta^{-a}$ and $L^1$ norm at most $C\zeta^{-a}$. These follow by differentiating $a$ distinct small uniform factors as in Appendix~\ref{app:parity}. Fixing the center and all noise coordinates except one with $|u_j|\ge1/\sqrt d$, two integrations by parts give $|\Phi_W(\xi)|\le P_*/\xi^2$. Integrating the minimum of the two estimates and using Fourier inversion bounds every signed weighted projection density $p_{u,W}$ by $P_*2^{-k/4}$.

The conditional differentiation in the proof of Lemma~\ref{le:signed} applies with the center $Z_0$ fixed in place of the sign vector. In particular, $\chi$ is constant over the noise box and the change of variables from $V_j$ to the projection contributes the density factor $1/|u_j|$. This gives $H\in C^2$ for $u\ne0$ and, with $\bar Z=(Z,1)$,
\[
 \partial_l H(q)=\int_{-t}^\infty p_{u,\bar Z_l}(v)\dd v,\qquad
 \partial^2_{li}H(q)=p_{u,\bar Z_l\bar Z_i}(-t).
\]
Since $|u\cdot Z|\le B$, Euler's identity and the bounds on these entries yield
\begin{equation}\label{eq:depglobal}
                       J(H,q)\le P_*2^{-k/4}.
\end{equation}

\paragraph{Local bound.}
Let $p,q$ be normalized, $|t_p|\le B$ and $\|q-p\|\le\ell$. Write $q=(u,t)$ and let $g_u$ be the unsigned density of $u\cdot Z$. As in Lemma~\ref{le:unsigned}, choose $j$ with $|u_j|\ge1/\sqrt d$ and condition on $Z_0$ and all noise coordinates except $V_j$. Averaging the conditional densities gives $\|g_u''\|_\infty\le d^{3/2}\max_j\|\kappa_j''\|_\infty\le P_*$. For $v=g_u(-t)$ the symmetric Taylor estimate there gives
\[
 v\min(h/2,\sqrt{v/P_*})
 \le\int_{-t-h/2}^{-t+h/2}g_u(w)\dd w\le m_p ,
\]
where the last inequality uses $\ell(B+1)\le h/2$. Hence $v\le P_*m_p^{2/3}$, which bounds every Hessian entry up to an absolute factor.

To control the gradient we must flip a sign without changing a codeword. Let $k_u$ be the density of $u\cdot V$ and put $s_u^2=\sum_j \beta_j^2u_j^2$. Then $k_u$ is even and nonincreasing on $[0,\infty)$ by convolution of centered uniforms. There are absolute $c_2,c_3>0$ such that
\[
              k_u(w)\ge c_3/s_u\qquad (|w|\le c_2s_u).
\]
Indeed $\beta_j-2\zeta\ge \beta_j/2$, so the second moment of $(u\cdot V)/s_u$ is bounded above and below by positive constants. Expanding the fourth moment and retaining the even terms bounds it by $C(\sum_j u_j^2 \beta_j^2)^2/s_u^4=C$. The moment argument of Lemma~\ref{le:unsigned} now places a constant probability between two positive absolute bounds on $|u\cdot V|/s_u$, giving the density bound by monotonicity. In particular the constants are independent of $r_0$.

For the derivative with multiplier $\bar Z_l$, choose the auxiliary position $i\ne l$ with smallest $|u_i|$. Holding the other center coordinates fixed, the two choices of that sign give thresholds $w_\pm=-t-\sum_{j\ne i}u_j(Z_0)_j\mp u_i$ for the noise projection. The $r_0-1$ or more eligible coordinates have half-width $1/4$, so $s_u^2\ge(r_0-1)|u_i|^2/16$ and
\[
                   |w_+-w_-|=2|u_i|\le\frac{8s_u}{\sqrt{r_0-1}}.
\]
Fix $r_0$ large enough that this is at most $c_2s_u$. For an interval on one side of zero, its probability is bounded by its length times the larger endpoint density. For an interval crossing zero, use the density lower bound at both endpoints. Thus the probability between the thresholds is at most
$Cs_u(k_u(w_+)+k_u(w_-))$.

With the same noise at both endpoints, flipping the sign reverses $\chi$ and leaves $\bar Z_l$ unchanged. The difference of the halfspace indicators is supported on this interval. Bounding the multiplier in absolute value before averaging over the noise, and then averaging the two endpoint densities over the other center coordinates, gives
\[
 |\partial_l H(q)|\le Cs_u g_u(-t),
 \qquad \E[k_u(w_+)+k_u(w_-)]=2g_u(-t).
\]
This includes the bias derivative. Since $s_u\le1$ and $H(q)=q\cdot\nabla H(q)$, the local bound is $J(H,q)\le P_*m_p^{2/3}$.

\subsection{Proof of Theorem~\ref{th:dependent}}\label{app:dep-finish}

Combining the fourth root of \eqref{eq:depglobal} with the three-quarter power of the local bound gives \eqref{eq:jet} with $E=P_*2^{-k/16}$. We have $0<h<1/10$ and $\ell\le h/(10(B+2))$. Lemma~\ref{le:lines} therefore gives, for $g\in\cS_s$,
\[
 |\E_\omega\chi g|
 \le C(d+s+\zeta^{-1})^{C_4}\exp(Cd^2\zeta)\,2^{-k/16}\|g\|_{L^2(\mu)} .
\]
Let $k\ge c_5d$ as in Lemma~\ref{le:directions}. Choose $\eta>0$ with $(C_4+1)\eta<c_5(\log 2)/32$. For $\zeta=e^{-\eta d}$ and $s\le e^{\eta d}$ the prefactor is at most $e^{-c_6d}$ for an absolute $c_6>0$, while $K\le1+O(e^{-\eta d/2})$.

Since $F_0=(1+\chi)/2$ on the boxes, $\E_\omega\chi F_0=1/2$. If $\risk_\mu(g,F_0)\le1$ then $\|g\|_{L^2(\mu)}\le2$. Cauchy--Schwarz and $\omega\le K\mu$ give
\[
 \risk_\mu(g,F_0)\ge K^{-1}|\E_\omega\chi(F_0-g)|^2
          \ge K^{-1}(1/2-2e^{-c_6d})^2\ge1/4-e^{-cd}.
\]
The remaining case is immediate. Taking $c>0$ sufficiently small compared with $\eta$ and $c_6$ gives the same constant in the error bound and the width restriction.

Finally take $D_*=C_*\sqrt Q$ with an absolute $C_*\ge1$ large enough that $\Lip(F_0)\le D_*$. Set $F_d(z)=F_0(z/D_*)$ and let $\mu_d$ be the distribution of $D_*X$ for $X\sim\mu$. This preserves absolute continuity and coordinate dependence. Since $g(D_*\,\cdot)\in\cS_s$ whenever $g\in\cS_s$, the risk bound is unchanged. The dilation is absorbed into the first affine map. The network is globally $1$-Lipschitz and $[0,1]$-valued. Its values on the support are balanced by the auxiliary signs. It is constant within distance $\delta$ of each support point, so we may decrease $c$ to be at most $\delta$. The two first-layer approximations use $O(d^{32})$ sampled phases each, with $O(d^{32})$ knots per phase. Together with the ramps and the $O(d^{17})$ units in the second layer, this gives width at most $d^A$ for a fixed absolute $A$. By Lemma~\ref{le:directions} the support radius is at most
\[
                  BD_*\le\exp\!\left(C\sqrt{\log d\,\log\log d}\right).
\]
To compare $\mu_d$ with the product $\widetilde\mu_d$ of its marginals, condition on the center $Z_0$ before dilation. The noise coordinates are independent and symmetric, so the conditional distribution of $(|X_1|,\ldots,|X_d|)$ is a product whose $j$th factor depends on $Z_0$ only through $|(Z_0)_j|$. At every center this magnitude is $1/\sqrt n$ on the two encoded blocks, one on the auxiliary coordinates and zero on the padding. The conditional product distribution is therefore the same at every center. Averaging over $Z_0$ and dilating by $D_*$ preserve independence of the absolute values. Since $\widetilde\mu_d$ has the same one-dimensional marginals as $\mu_d$, the two distributions agree on the full vector of absolute values and hence on the Euclidean norm.
\hfill$\square$

\end{document}